\documentclass[preprint, times, authoryear, nopreprintline]{elsarticle}
\usepackage[utf8]{inputenc}
\usepackage{amsmath,amsfonts}
\usepackage{natbib}
\usepackage{multirow}
\usepackage{makecell}
\usepackage{subfig}
\usepackage{tabularx}
\usepackage{amssymb}
\usepackage{float}
\usepackage{booktabs}
\usepackage{xcolor}
\usepackage{enumitem} 
\usepackage{geometry}
\usepackage{pgfplots}
\usepackage{booktabs}
\usepackage{xurl} 
\usepackage[most]{tcolorbox}
\usepackage{seqsplit}
\usepackage{graphicx}
\usepackage{threeparttable}
\usepackage[final]{microtype} 
\usepackage{ulem}
\usepackage{tikz}
\usepackage{array}
\usetikzlibrary{arrows.meta,positioning,shapes.geometric}
\usepackage{hyperref}
\hypersetup{
    colorlinks=true,
    linkcolor=blue,
    filecolor=magenta,      
    urlcolor=cyan,
}

\newcounter{refcount}
\let\oldbibitem\bibitem
\renewcommand{\bibitem}{%
    \stepcounter{refcount}\oldbibitem}

\graphicspath{ {./experiment-figs/} }

\begin{document}

\begin{frontmatter}
\title{A Multilayer Network Analytics Framework for Assessing Structural Vulnerability in Supply Chains}

\author[inst1]{Ge Zheng}
\author[inst1]{Guangya Hao}
\author[inst1,inst2]{Alexandra Brintrup\corref{cor1}}
\affiliation[inst1]{organization={Institute for Manufacturing, University of Cambridge},country={United Kingdom}}
\affiliation[inst2]{organization={Alan Turing Institute, British Library, London},country={United Kingdom}}
\cortext[cor1]{Corresponding author: ab702@cam.ac.uk}

\begin{abstract}
Supply network analysis usually represents a supply chain as a network of firms linked by buyer--supplier relationships. 
This view leaves out the products that firms trade and locations where they operate, and thus underestimates risk. 
We propose a multilayer network representation in which products, firms and locations form the core layers, and a layer design rule decides when a further entity, such as a manufacturing facility, should become a layer of its own. 
We then define five structural vulnerability measures along dependency pathways that cross network layers, that relate to exposure and concentration, and combine them into system-level indicators. 
We apply the framework to the global COVID-19 vaccine supply chain, built from institutional datasets and public documents with large language model-assisted extraction. We show that the framework is able to expose  supplier and  manufacturer concentration with different patterns emerging across countries. Our findings highlight that firm-level network analysis is too simplistic and does not capture upstream exposure, and especially among countries with distinct vaccine portfolios. 
We conclude that firm-centric analysis is incomplete for assessing structural vulnerability and can be misleading, and show how the framework can be configured for analysing other sectors.
\end{abstract}

\begin{keyword}
Multilayer networks \sep Network analytics \sep Supply chain resilience \sep Structural vulnerability \sep Dependency pathways \sep Supplier concentration
\end{keyword}

\end{frontmatter}

\section{Introduction}

A complex adaptive supply network has usually described as an emergent set of firms connected by buyer--supplier relationships , leading to structural patterns that affect their resilience and function \citep{pathak2007complexity, surana2005supply, choi2001supply}. These earlier theorisations have later been empirically tested and expanded by researchers leading to an established field of complex adaptive supply network studies that use a combination of network science and complex system theory.
Supply network research has examined the structure of buyer--supplier networks, the positions of firms within them \citep{kim2011structural, brintrup2018supply}, and developed methods to identify critical firms to trace how disruptions spread from one firm to another \citep{ledwoch2016systemic, li2021ripple, habibi2023evaluating}.
In economics, the term firm-level production networks have been used to explain how shocks to individual firms propagate to the wider economy \citep{carvalho2014micro, diem2022quantifying}.
In most of this work, the node is a firm and the edge is a supply relationship.
Firms are, however, tied together through more than their contractual relationships \citep{kim2011structural}.
They make and use products that share inputs, they operate facilities in particular geolocations, and they reach their markets through particular channels.
A product cannot be made without its inputs, a facility is exposed to the geopolitical environment in which it operates, and a channel that serves many markets passes on the constraints of the producers behind it. Whilst these dependencies have been long acknowledged in literature, network and complexity science based approaches to supply chains have nonetheless concentrated on the firm layer. Products, when represented, are typically encoded as edge labels or sector codes, while locations are represented as node level attributes.

This focus makes firm-centric analysis incomplete as a basis for assessing structural vulnerability, and it can result in an underestimation of risk \citep{diem2022quantifying}. 
Consider a manufacturer that sources a component from two suppliers in order to reduce its exposure to either.
In a firm-to-firm network the two suppliers are represented as separate nodes, and the manufacturer appears diversified.
If both suppliers depend on the same specialised material, or operate plants in the same region, a single disruption can still stop both supplies at once.

Diversification at the firm level can therefore coexist with concentration at the product or geographic level, meaning that assessments based on the number of firms may overestimate resilience.
This issue is often compounded by available data.
Transactions between firms beyond the first tier are rarely disclosed \citep{maccarthy2022mapping}, so the firm network is often the least observable part of the structure, while products and locations are more often documented.

This motivates our research question: \textit{How does extending supply network analysis beyond the firm layer, using a multilayer representation in which products, firms and locations form the core layers, change the assessment of structural vulnerability?}

To address this question, we develop a general multilayer framework for the assessment of vulnerability in supply networks.
Product, firm and location form core layer types and further layers can be added as required by the use case under study according to a layer design rule. 
On this representation, we define five measures of structural vulnerability, each computed along a chain of relations that runs across layers, for example from a country to the vaccines it uses, their ingredients and the suppliers of those ingredients. 
We then combine the five measures into a system-level index.

We apply the framework to the global supply chain of COVID-19 vaccines. The case study is selected due to its complexity, wherein inputs are tightly regulated, with a few qualified suppliers, procurement is partly pooled across countries.

Using the case study we show that conventional firm-level indicators provide an unreliable proxy for upstream exposure. For example, we find that supplier- and manufacturer-concentration exposure produce distinct patterns across national vaccine portfolios, so that diversification in one part of the supply chain does not imply diversification in another.

Our study makes three contributions.
First, we propose a multilayer representation of supply networks in which products, firms and locations form the core, together with a layer design rule that tells an analyst when additional layers should be considered.
Second, we define structural vulnerability measures that can be flexibly applied to other use cases.
Third, we demonstrate, that firm-centric analysis is incomplete and can be misleading, calling for further studies that integrate a layered approach to the study of complex supply networks.

The remainder of the paper is organised as follows.
\autoref{sec:literature review} reviews firm-centric supply network analysis, work that looks beyond the firm layer, and measures of structural vulnerability.
\autoref{sec:representation} introduces the general framework, and \autoref{sec:measures} defines the corresponding dependency pathway-based measures.
\autoref{sec:case} introduces the vaccine use case, its layer configuration and the data, and \autoref{sec:analysis} reports the results, including the comparison with conventional indicators.
\autoref{sec:discussion} discusses the findings, their implications and limitations, and \autoref{sec:conclusion} concludes.

\section{Literature Review} \label{sec:literature review}

In this section, we review three strands of work related to our study: supply network analysis centred on firms, approaches that extend beyond the firm layer, and measures of structural vulnerability.

\subsection{Firm-Centric Supply Network Analysis and Resilience}
\label{sec:lit-firm-centric}

Supply network research treats supply chains as networks of interconnected firms rather than as linear sequences of buyers and sellers.
\citet{kim2011structural} applied social network analysis to supply networks and showed how measures such as degree, closeness and betweenness centrality identify firms that occupy influential structural positions.
Subsequent work has developed this view into a broader supply network science \citep{brintrup2018supply, perera2017network}, and empirical studies have mapped large-scale firm level networks, ranging from industrial networks such as automotive \citep{kito2014structure}, aerospace \citep{brintrup2015supply}, food \citep{diem2025supply} sectors to country / regional networks \citep{pichler2023building}.

In the extant literature, firms are depicted as nodes and supply relationships as edges.
Supply chain risk research has used the same representation to study disruptions. For example, \citet{ledwoch2016systemic} used network centralities to identify the firms and relations most critical for the spread of risk, and studies of the ripple effect examine how a disruption at one firm propagates forwards and backwards to others \citep{li2021ripple, habibi2023evaluating}.
Reviews of supply chain risk modelling studies show that such network models have hitherto become the standard tool for analysing disruption cascades \citep{golan2020trends}.
\citet{ivanov2020viability} extended the perspective from single chains to intertwined supply networks, in which firms take different roles across several chains, but the entities connected remain as firms.

A parallel literature in economics studies production networks, in which firms or sectors are linked by input--output relations.
This work shows that idiosyncratic shocks to individual firms can propagate along supply relations and generate aggregate fluctuations \citep{carvalho2014micro}, and that firm-level disruptions, such as those following a major earthquake, spread to customers and suppliers several tiers away \citep{carvalho2021supply}.
\citet{diem2022quantifying} quantify the systemic risk of individual firms from a nation-wide firm-level supply network.

These approaches have greatly improved our understanding of how structure shapes vulnerability.
They share, however, a representation in which products appear at most as labels on edges or as sector codes, and locations as attributes of firms.
Shared inputs, common facilities and co-location thus remain outside the structure being analysed, even though they can be a source of disruption.

\subsection{Beyond the Firm Layer: Products, Locations and Multilayer Networks}
\label{sec:multilayer-networks}

Some work \citep{inomata2024measuring,baldwin2023hidden,yan2015nexus} has begun to look beyond direct firm relations.
Measures of hidden or indirect exposure trace dependencies through input--output linkages \citep{inomata2024measuring} and show that reliance on a supplier country can be considerably larger than direct trade suggests \citep{baldwin2023hidden}.
These measures capture product and location dependence, but at the level of sectors and countries, without the firms through which supply is organised.
Within supply network research, work on nexus suppliers shows that a firm deep in the network can matter to several buyers at once, because they rely on it as a sub-tier source without trading with it directly \citep{yan2015nexus}.
Risk exposure models in operations research literature combine bills of materials with supplier sites to estimate how long a firm can keep operating when one of its supply nodes fails e.g.\citep{simchilevi2015identifying}.
These approaches bring products and locations into the analysis of a focal firm, but not into a network representation in which the same products and places connect many firms. 
The lack of formal representation means dependencies between firms and products, products and locations, and firms and locations are missed from analyses, as metrics that help evaluate criticality in a unipartite network where each node represents the same type of entity, i.e. a firm, do not capture these nuances.

\begin{figure*}[htbp]
    \centering\input{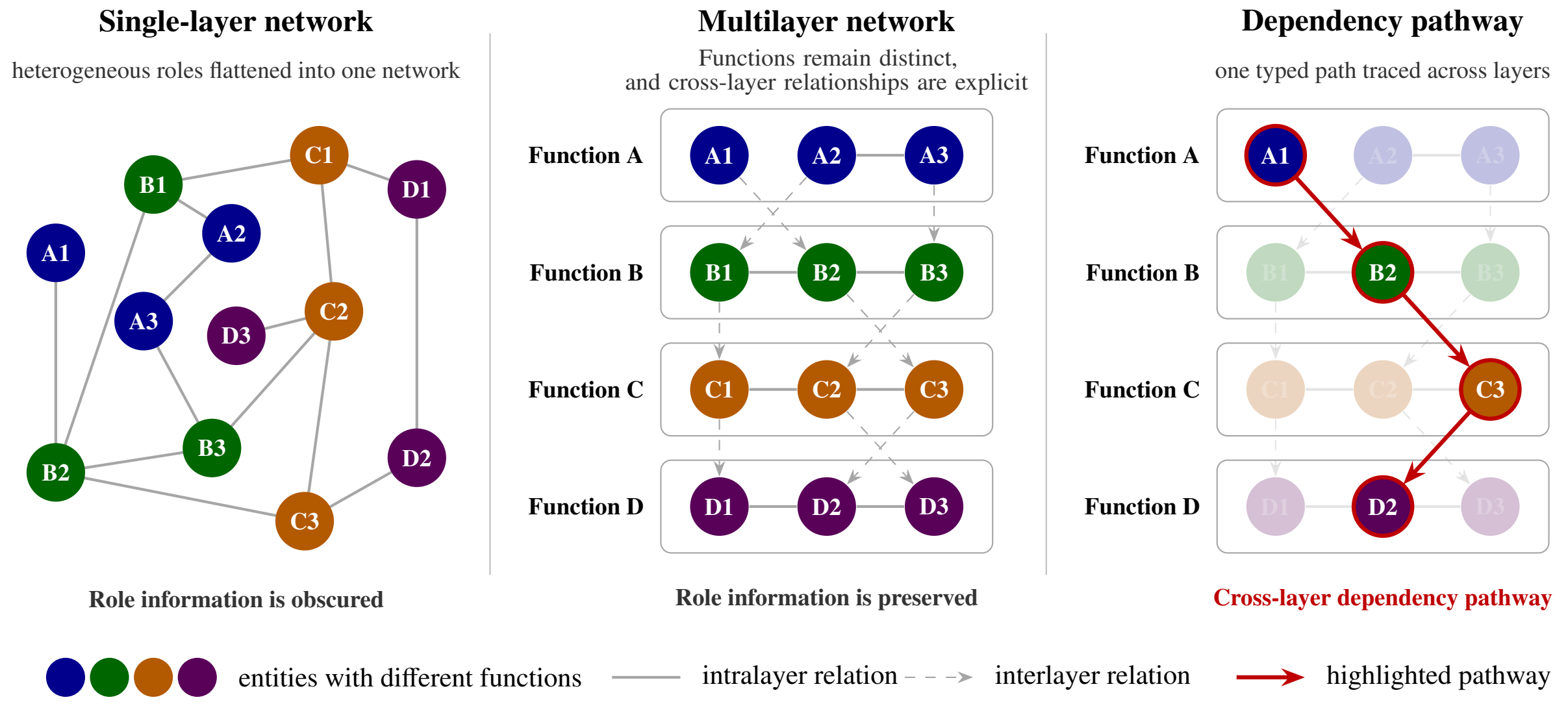}
    \caption{Conceptual comparison of single-layer and multilayer network representations.
    The single-layer network flattens heterogeneous entities into a common structure, whereas the multilayer network preserves their functional roles and explicitly distinguishes intralayer and interlayer relationships.
    The multilayer structure further enables functionally defined dependency pathways to be traced across layers.}
    \label{fig:single-vs-multilayer}
\end{figure*}

Multilayer network theory provides a formal framework for representing systems composed of heterogeneous entities and relationships organised across interconnected layers \citep{kivela2014multilayer}.
Unlike single-layer i.e. unipartite, representations, which may project functionally distinct entities and relationships onto a common network, multilayer representations preserve these distinctions whilst explicitly capturing relationships within and across layers.
\autoref{fig:single-vs-multilayer} illustrates this distinction.
When heterogeneous entities are represented within a single network, their functional roles become obscured.
A multilayer representation instead retains these roles and distinguishes intralayer relationships (relationships within a layer) from interlayer relationships (relationships across layers).
This structure also allows dependency pathways to be defined across multiple layers, making it possible to examine how a sequence of functionally distinct relationships connects different parts of a system.

Research on multilayer networks \citep{kivela2014multilayer, boccaletti2014structure, buldyrev2010catastrophic} has demonstrated that interlayer relationships can substantially influence system behaviour.
For example, \citet{buldyrev2010catastrophic} showed that failures originating in one infrastructure network can generate cascading effects in connected networks, producing system-level consequences that cannot be inferred from analysing each network independently.
More generally, the structural importance of an entity may depend not only on its position within a particular layer but also on how it participates in relationships connecting different layers \citep{kivela2014multilayer}.
Multilayer approaches have been applied to transportation networks \citep{aleta2017multilayer} and economic systems \citep{zhang2026multilayer}.

Multilayer representations have rarely been applied to supply chains, and we are aware of two related studies.
Commodity-specific analyses of the world trade network treat each product as a layer \citep{barigozzi2010multinetwork}, but their nodes are countries rather than firms. 
Among supply chain studies, \citet{gomez2020fragility} represent supply chains as a multilayer network and show how interactions across economic sectors influence systemic vulnerability.
In that representation, however, layers correspond to economic sectors rather than to functionally distinct entities such as products, firms and locations, so the approach cannot trace dependencies along pathways that cross them.

\subsection{Measures of Structural Vulnerability}
\label{sec:supply-networks}

Supply chain vulnerability refers to the extent to which a supply chain is susceptible to disruption and its negative effects \citep{wagner2006empirical}.
It arises from structural and operational weaknesses that reduce the supply chain's ability to maintain the flow of goods, services and information when disruptive events occur.
Research has shown that vulnerability is shaped not only by the characteristics of individual firms but also by the structure of relationships connecting them \citep{habibi2023evaluating, brintrup2018supply}, which has made network measures of concentration, criticality and exposure central to its assessment.

Three families of measures are commonly used to analyse vulnerability.
Concentration indices, such as the Herfindahl--Hirschman index, quantify the extent to which supply or production is concentrated among a small number of firms or locations \citep{rhoades1993herfindahl, de2023firms}.
Network centrality measures identify the firms and relations most critical for the spread of risk \citep{ledwoch2016systemic}.
Exposure measures based on input--output and production networks capture indirect dependencies and assess how disruptions in one part of a production system may affect others \citep{inomata2024measuring}.
Studies of disruption propagation analyse the consequences of a disruption, which are dependent on the pathways through which interconnected actors and production activities are linked \citep{li2021ripple, valenzuela2018network}.

Existing measures are, however, predominantly defined on single-layer or projected networks, and they treat concentration, centrality and exposure as separate properties.
This limits their ability to characterise vulnerabilities whose significance depends on combinations of functionally distinct relationships.
An input, for example, may be critical not because it has few suppliers or because many products use it, but because both hold at the same supplier or all its suppliers share the same geolocation.

Overall, the literature reviewed in this section reveals two related gaps.
First, supply network representations centred only on firms provide limited means of preserving products and locations and the dependencies that run through them, resulting in a \textit{representation gap}.
Second, established structural measures predominantly characterise concentration, centrality or exposure within single-layer or projected networks and provide limited means of measuring dependence along functionally defined dependency pathways and their interactions at the system level, resulting in a \textit{measurement gap}.
The framework developed in the following sections addresses these gaps by representing products, firms and locations as layers and defining measures along the pathways that connect them.

\section{General Framework}
\label{sec:representation}

In this section, we introduce a framework that represents a supply network as a directed, heterogeneous multilayer network.
We first explain what a firm-to-firm network leaves out, and then introduce the core layers that every application contains, the rule for adding further layers, the formal definition, and the dependency pathways on which the measures of \autoref{sec:measures} are defined.

\subsection{Core Layers}
\label{sec:core-layers}

We distinguish three core layers relevant to supply networks: product, firm and location.
The \textit{product} layer represents inputs that flow through the network, such as components, materials or ingredients.
The \textit{firm} layer represents the organisations that produce, supply, buy or distribute  products.
The \textit{location} layer represents the places in which firms and facilities operate and in which products are used. Although the granularity of location information is dependent upon the use case, this may typically be countries or regions.

Each type carries a different source of dependence.
Products carry dependence through composition, since a product cannot be made without its inputs.
Firms carry dependence through their supply and trading relationships.
Locations carry dependence through geographically correlated disruptions, such as natural hazards, export restrictions or regional capacity shortages, which affect every firm and facility within them.
All three are needed because concentration in one can be hidden by diversification in another.
A product made by many firms may still rely on a single input, many firms may still be located in one country, and a country with access to many products may find that they share one supplier base.
Omitting any of the three types removes a class of dependency from view.

\begin{figure}[htbp]
    \centering\includegraphics[width=0.94\textwidth]{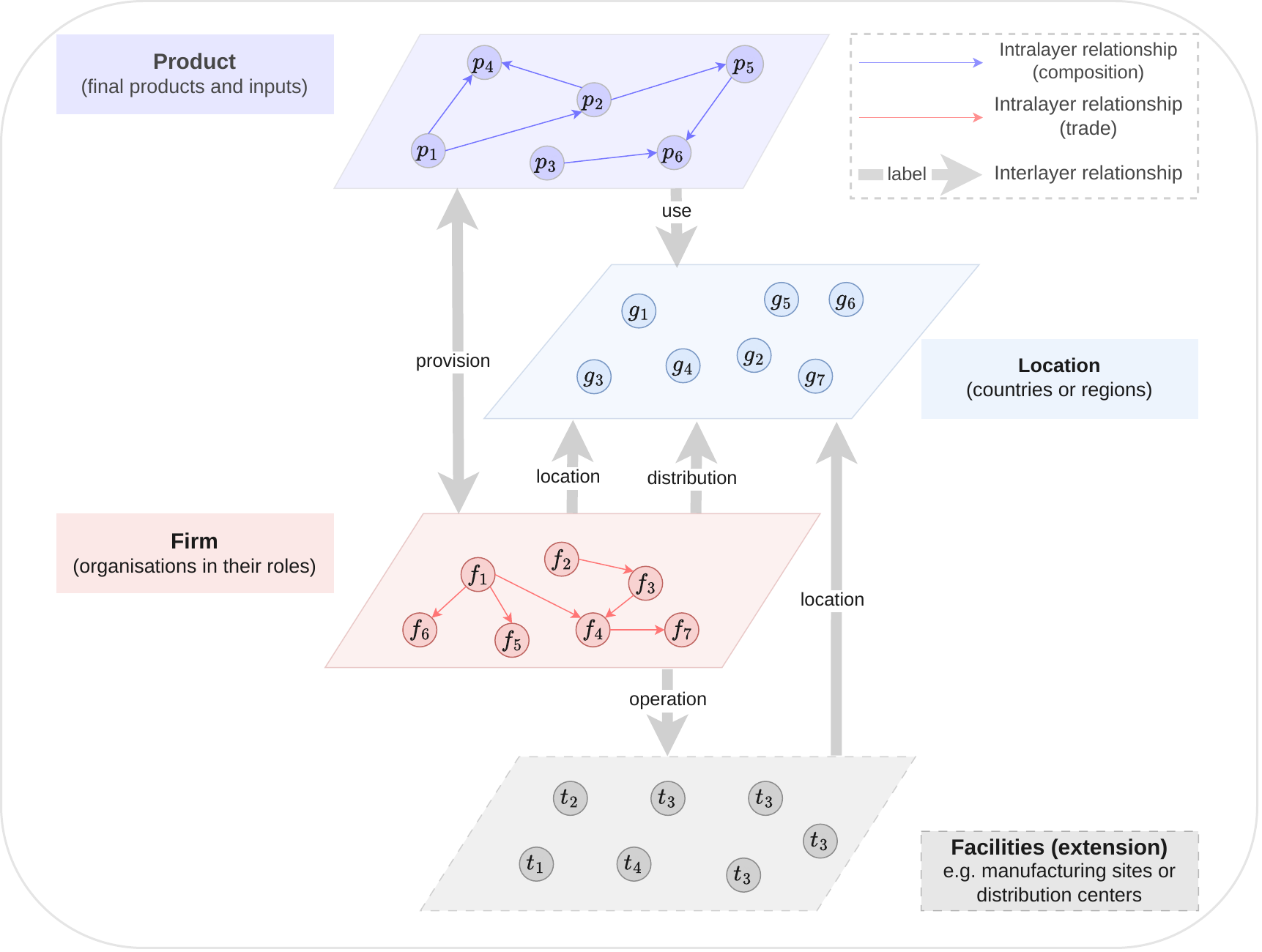}
    \caption{Architecture of the multilayer framework. Product, firm and location are the core layer types, and extension layers, such as facilities (dashed), are added when they bring relation types of their own. Arrows show the generic relation types of \autoref{tab:core-relations} in the direction in which they are recorded.}
    \label{fig:multilayer-network}
\end{figure}

The core layers are connected through a small set of generic relation layers, summarised in \autoref{tab:core-relations} as illustrated in \autoref{fig:multilayer-network}.
\textit{Composition} links a product to its inputs, and \textit{provision} links a firm to the products it makes or supplies.
\textit{Trade} links firms to one another.
\textit{Location} links a firm or facility to the place where it is based, while \textit{distribution} links a firm to the places it supplies and \textit{use} links a product to the places where it is consumed.

In the vaccine case of \autoref{sec:case}, for example, trade between specific ingredient suppliers and vaccine manufacturers is not observable, so upstream dependence is represented through the product layer instead.

\begin{table}[htbp]
\centering
\small
\caption{Generic relation types of the framework, with the corresponding relations in the vaccine case.}
\label{tab:core-relations}
\begin{tabular}{@{}lll@{}}
\toprule
\textbf{Relation type} & \textbf{Between layer types} & \textbf{Vaccine instance (\autoref{sec:case})} \\
\midrule
Composition & product $\rightarrow$ product & vaccine \textit{contains} ingredient \\
Provision & firm $\leftrightarrow$ product & manufacturer \textit{produces} vaccine; ingredient \textit{supplied\_by} supplier \\
Trade & firm $\rightarrow$ firm & manufacturer \textit{sells\_to} procurement organisation \\
Location & firm $\rightarrow$ location & supplier or manufacturer \textit{headquartered\_in} country \\
Distribution & firm $\rightarrow$ location & procurement organisation \textit{allocates\_to} country \\
Use & product $\rightarrow$ location & vaccine \textit{used\_in} country \\
\midrule
Operation (extension) & firm $\rightarrow$ facility & manufacturer \textit{operates} manufacturing site \\
Facility location (extension) & facility $\rightarrow$ location & manufacturing site \textit{located\_in} country \\
\bottomrule
\end{tabular}
\end{table}

\subsection{Extension Layers and the Layer Design Rule}
\label{sec:layer-rule}

Many use case applications of the multi-layer framework need more detail than the three core layers provide.
This raises a design question: when should a distinction become a layer of its own, and when should it be recorded as an attribute of an existing node?
We adopt the following rule.
\begin{quote}
\textit{A group of entities forms its own layer when it enters relations that other groups do not, and hence brings its own dependency pathways. Otherwise, it is represented as a node attribute.}
\end{quote}

This role requires two definitions: ``\textit{a layer type}'' and ``\textit{role}''. 
A \textit{layer type} is one of product, firm, location or extension.
A \textit{role} is what a group of entities plays within a layer type, such as supplying inputs or manufacturing final products.
To apply the rule, we describe each role by the relations it enters and the entity each relation connects it to. 
Two roles form separate layers when these descriptions differ.

The rule refines the core in two ways.
First, a layer type can split by role.
Suppliers, manufacturers and procurement organisations are all firms, but they enter different relations.
For example, in our vaccine case study, suppliers provide inputs, manufacturers produce final products and operate facilities, and procurement organisations buy from manufacturers and distribute products to locations.
Each role therefore forms a firm layer of its own.
A distinction that leaves the relations unchanged is recorded as an attribute.
A procurement organisation enters the same relations whether it buys for one country or pools purchases for several, so procurement type is an attribute of the procurement layer.
The same applies to the category of an input, such as lipid or buffer.

We make one deliberate exception for locations.
Countries appear both as the places where firms and facilities are based and as the places where products are used, so the rule would split them into two layers.
However, we keep a single location layer because many dependencies of interest arise when the same place plays both parts, for instance when production and use are concentrated in one country, and two layers would represent that place twice.

Splitting firms by role means that one organisation can appear in more than one layer.
For example, in our case study, an organisation that manufactures a vaccine and also supplies one of its ingredients appears once in the manufacturer layer and once in the supplier layer, and each node carries only the relations of that role.
Both nodes share an organisation identifier in the data, so organisations can still be counted when an analysis requires it.

Second, the rule identifies new layers.
Our example here is a manufacturing facility.
A manufacturing facility is not a legally independent firm , but it is operated by one, and it is not a location, since several facilities can share a country and one firm can operate many facilities in several countries.
This brings about two relations, operation (firm--facility) and facility location (facility--location), and with them a pathway from firm through facility to location that differs from the firm's own location relation.
Representing facilities as a layer therefore separates two properties that a single firm--location link cannot distinguish, including how dispersed the organisations are, and how concentrated the physical production capacity is.
A firm headquartered in one country may produce in several, and firms headquartered in different countries may produce at sites clustered in one.
Treating facilities as locations at a finer resolution would lose this distinction.
Other use cases may call for other extension layers, such as ports or warehouses in logistics networks.

\subsection{Formal Definition}
\label{sec:formal-definition}
Formally, an application of the framework is a directed, heterogeneous multilayer network
\[
M=
\Big(
L,\
\{V^{[\alpha]}\}_{\alpha\in L},\
\{E^{[\alpha,\beta]}_r\}_{\alpha,\beta\in L,\;r\in R_{\alpha\beta}}
\Big)
\]
where \(V^{[\alpha]}\) denotes the node set associated with layer \(\alpha\), \(R_{\alpha\beta}\) is the set of relation types between layers \(\alpha\) and \(\beta\), and \(E^{[\alpha,\beta]}_r \subseteq V^{[\alpha]}\times V^{[\beta]}\) denotes the directed edge set associated with relation type \(r\). 
When \(\alpha=\beta\), \(E^{[\alpha,\beta]}_r\) represents an intralayer relation, otherwise, it represents an interlayer relation.

Each layer $\alpha\in L$ has a type $\kappa(\alpha)\in\{\text{product},\text{firm},\text{location},\text{extension}\}$.
A specific application chooses its set of layers $L$, and this choice refines the core when every core type is represented by at least one layer, that is, when $\kappa^{-1}(t)\neq\emptyset$ for each $t\in\{\text{product},\text{firm},\text{location}\}$.
Each node belongs to exactly one layer, so the network can be represented through layer-specific node sets and typed edge sets without introducing node--layer tuples.
In the terminology of \citet{kivela2014multilayer}, this is a layer-disjoint multilayer network, in which each node appears in exactly one layer.
Distinctions that do not justify a layer under the rule of \autoref{sec:layer-rule} are recorded as node attributes, $\lambda_\alpha: V^{[\alpha]}\rightarrow\Lambda_\alpha$.
Each relation retains its natural semantic direction. Edge direction therefore indicates the direction in which the relation is defined rather than a universal direction of dependency or material flow.

\subsection{Dependency Pathways}
\label{sec:pathways}

The measures of \autoref{sec:measures} are defined not on the network as a whole but on dependency pathways over the network. We define a dependency pathway as a sequence of layers connected by relationship types,
\(
\mathcal{P}=(\alpha_0, r_1, \alpha_1, r_2, \ldots, r_k, \alpha_k),
\qquad
r_j\in R_{\alpha_{j-1}\alpha_j}\cup R_{\alpha_j\alpha_{j-1}}
\),
so that each relation may be traversed with or against its edge direction.
The direction of a pathway follows the dependency being traced, not the direction in which a relation is recorded.
One layer of the pathway is its scored layer, whose entities receive the measure.
An instance of $\mathcal{P}$ is a sequence of nodes $(u_0,\ldots,u_k)$ with $u_j\in V^{[\alpha_j]}$, in which each consecutive pair is linked by $r_j$ in either direction.
A pathway-specific measure aggregates, for each entity of the scored layer, over the instances that contain it.
A similar idea appears in heterogeneous information networks, where typed sequences of relations, called meta-paths, are used to measure how related two nodes are \citep{sun2011pathsim}.
Our dependency pathways are also typed sequences of relations, but we use them to measure how far one entity depends on others rather than how similar two entities are.

We define a pathway as a chain of layers in which each arrow shows the direction of the recorded relation and is labelled with its type, and we underline the scored layer.
For example, the pathway
\[
\underline{L_{\mathrm{loc}}}
\xleftarrow{\;\text{use}\;} L_{\mathrm{prod}}
\xrightarrow{\;\text{composition}\;} L_{\mathrm{input}}
\xleftarrow{\;\text{provision}\;} L_{\mathrm{firm}}
\xrightarrow{\;\text{location}\;} L_{\mathrm{loc}}
\]
shows how far the products used in a place depend on inputs whose suppliers are concentrated in other places.
The arrows pointing in both directions record how each relation is stored. 
Where a measure combines several pathways that share a scored layer, as geographic concentration does across organisational and facility layers, we treat it as a set of pathways $\{\mathcal{P}_1,\ldots,\mathcal{P}_m\}$ whose measures are combined explicitly.

\section{Pathway-Based Measures of Structural Vulnerability} \label{sec:measures}

In this section, we define measures of structural vulnerability on the dependency pathways of \autoref{sec:pathways}.
The approach consists of decomposition and recomposition.
Structural vulnerability can arise from different configurations of dependencies, and these may not be apparent when the network is examined as a whole.
We therefore decompose the network into five scenarios, each addressing a distinct question about criticality, concentration or exposure (\autoref{tab:vulnerability analysis scenarios}).
Each scenario retains the layers and relations its question requires, traces the dependency of interest along a pathway, and defines a pathway-specific measure.
The measures are then recomposed at the system level in \autoref{sec:system-level}.

\begin{table}[htbp]
\centering
\small
\caption{Pathway-based measures of structural vulnerability. Pathways are written as in \autoref{sec:pathways}. Each arrow shows the direction in which a relation is recorded, and the scored layer is underlined. Relation types include comp (composition), prov (provision), trade, dist (distribution), use, loc (location), and floc (facility location). The vaccine pathways are given in \autoref{tab:vaccine-scenarios}.}
\label{tab:vulnerability analysis scenarios}
\begin{tabularx}{\textwidth}{@{}>{\raggedright\arraybackslash}p{2.7cm}>{\raggedright\arraybackslash}p{4.6cm}>{\raggedright\arraybackslash}p{2.5cm}>{\raggedright\arraybackslash}X@{}}
\toprule
\textbf{Measure} & \textbf{Generic pathway} & \textbf{Entity scored} \newline (vaccine case) & \textbf{Question} \\
\midrule
\multicolumn{4}{@{}l}{\textbf{Structural criticality}} \\
\addlinespace[2pt]
Input criticality \newline $R_{\mathrm{in}}(i)$ &
$L_{\mathrm{prod}}\xrightarrow{\text{comp}}\underline{L_{\mathrm{input}}}\xleftarrow{\text{prov}}L_{\mathrm{sup}}\xrightarrow{\text{loc}}L_{\mathrm{loc}}$ &
Input \newline (ingredient) &
Which inputs are critical because many products use them while few, geographically clustered suppliers provide them? \\
\addlinespace
Procurement concentration \newline $C_{\mathrm{proc}}(c)$ &
$L_{\mathrm{mfr}}\xrightarrow{\text{trade}}\underline{L_{\mathrm{chan}}}\xrightarrow{\text{dist}}L_{\mathrm{loc}}$ &
Channel \newline (procurement organisation) &
Which channels concentrate downstream access because they reach many locations from a narrow producer base? \\
\midrule
\multicolumn{4}{@{}l}{\textbf{Concentration exposure}} \\
\addlinespace[2pt]
Supplier-concentration exposure \newline $E_{\mathrm{sup}}(g)$ &
$\underline{L_{\mathrm{loc}}}\xleftarrow{\text{use}}L_{\mathrm{prod}}\xrightarrow{\text{comp}}L_{\mathrm{input}}\xleftarrow{\text{prov}}L_{\mathrm{sup}}$ &
Location \newline (country) &
How far is each location exposed, through the products it uses, to inputs with few suppliers? \\
\addlinespace
Manufacturer-concentration exposure \newline $E_{\mathrm{manu}}(g)$ &
$\underline{L_{\mathrm{loc}}}\xleftarrow{\text{use}}L_{\mathrm{prod}}\xleftarrow{\text{prov}}L_{\mathrm{mfr}}$ &
Location \newline (country) &
How far is each location exposed, through the products it uses, to a concentrated producer base? \\
\midrule
\multicolumn{4}{@{}l}{\textbf{Spatial concentration}} \\
\addlinespace[2pt]
Geographic concentration \newline $G$ &
$L_{\mathrm{sup}}\xrightarrow{\text{loc}}L_{\mathrm{loc}}$ \newline
$L_{\mathrm{mfr}}\xrightarrow{\text{loc}}L_{\mathrm{loc}}$ \newline
$L_{\mathrm{fac}}\xrightarrow{\text{floc}}L_{\mathrm{loc}}$ &
System \newline (suppliers, manufacturers, sites) &
How concentrated are supplier, producer and facility capabilities across locations? \\
\bottomrule
\end{tabularx}
\end{table}

The five scenarios provide complementary analytical views of the same multilayer network.
The decomposition retains the functionally distinct layers and interlayer relations required for each scenario, thereby preserving the multilayer structure relevant to the question being examined.
It therefore differs from a single-layer projection, in which heterogeneous entities or relations are collapsed into a common network.

The five scenarios capture three dimensions of structural vulnerability as follows:
\textit{Structural criticality} identifies entities whose positions within dependency structures may create potential bottlenecks.
It comprises input criticality (\autoref{sec:input-dependency}), which examines inputs through their use across products and their supplier structures, and procurement concentration (\autoref{sec:purchaser-dependency}), which examines concentration within downstream distribution channels.
\textit{Concentration exposure} considers locations and examines the extent to which the product portfolios used in them depend on concentrated upstream structures.
It comprises supplier-concentration exposure (\autoref{sec:supply-failure-dependency}) and manufacturer-concentration exposure (\autoref{sec:production-failure-dependency}).
\textit{Spatial concentration} (\autoref{sec:geographic-concentration}) examines the geographic distribution of suppliers, producers and facilities, capturing the extent to which supply-chain capabilities are concentrated within a limited number of locations.

\paragraph{Notation}
The measures are written over generic layers: products $L_{\mathrm{prod}}$, inputs $L_{\mathrm{input}}$, suppliers $L_{\mathrm{sup}}$ and producers $L_{\mathrm{mfr}}$, distribution channels $L_{\mathrm{chan}}$, facilities $L_{\mathrm{fac}}$ and locations $L_{\mathrm{loc}}$.
Products and inputs are of product type, suppliers, producers and channels are firm layers in different roles, and facilities form an extension layer (\autoref{sec:layer-rule}).
In an application where inputs and final products are not distinguished, $L_{\mathrm{prod}}$ and $L_{\mathrm{input}}$ refer to the same layer.
Throughout, $p$ denotes a product, $i$ an input, $s$ a supplier, $m$ a producer, $c$ a channel and $g$ a location.
We use the following sets, each defined through one relation type of \autoref{tab:core-relations}:
$P(i)$, the products that contain input $i$ (composition);
$I(p)$, the inputs of product $p$ (composition);
$S(i)$, the observed suppliers of input $i$ (provision);
$M(p)$, the observed producers of product $p$ (provision);
$P(g)$, the portfolio of products used in location $g$ (use);
$G(c)$, the locations served by channel $c$ (distribution);
$M(c)$, the producers that supply channel $c$ (trade);
and $G(x)$, the location of a firm or facility $x$ (location or facility location).
We write $G_P=\{g\in V^{[L_{\mathrm{loc}}]}:|P(g)|>0\}$ for the locations with an observed product portfolio.
\autoref{sec:case-measures} gives the corresponding relations in the vaccine case.

\paragraph{Normalisation}
The proposed measures characterise structural conditions rather than the probability or realised consequences of disruption.
They are derived from the topology and attributes of the observed network and identify where concentration, limited redundancy and interconnected dependencies may create vulnerability.
They do not directly incorporate production capacity, transaction volumes, inventories, substitution times or disruption probabilities.
Where a measure exhibits strong positive skew, we apply the transformation
\(
\tilde{D}=\log(1+D),
\label{eq:log}
\)
followed by min--max normalisation to the interval $[0,1]$.
Where a measure is naturally bounded or requires a different transformation, the corresponding normalisation is specified with its definition.
Normalised values rank entities within the network for which they are computed.

\subsection{Input Criticality}
\label{sec:input-dependency}

The first scenario examines which inputs represent critical points in the network because they are used across many products while depending on a limited and geographically concentrated supplier base.
Input criticality is characterised by two structural properties: the extent to which products depend on an input relative to the number of suppliers providing it, and the geographic concentration of those suppliers.
An input is considered more critical when both properties are high.
The dependency pathway is
\[
L_{\mathrm{prod}}\xrightarrow{\;\text{comp}\;}\underline{L_{\mathrm{input}}}\xleftarrow{\;\text{prov}\;}L_{\mathrm{sup}}\xrightarrow{\;\text{loc}\;}L_{\mathrm{loc}}
\]
linking the products that use an input to its supplier base and to the locations of those suppliers.
The input criticality measure $R_{\mathrm{in}}(i)$ is constructed from two components.

\paragraph{Structural input dependency}
For input $i$, structural input dependency is defined as
\begin{equation}
D_{\mathrm{in}}(i)
=
\frac{|P(i)|}{|S(i)|}
\label{eq:input-dependency}
\end{equation}
The measure relates the breadth of downstream dependence on an input to the redundancy of its upstream supply base.
A larger value indicates that the input is used by more products relative to the number of suppliers from which it can be sourced.
It therefore identifies inputs for which a comparatively narrow supplier base supports a comparatively broad set of products.
The transformation and normalisation procedure introduced above is applied to obtain $D_{\mathrm{in}}^{\mathrm{norm}}(i)\in[0,1]$.
Inputs with no observed supplier cannot be evaluated, and they are assigned $D_{\mathrm{in}}(i)=G_{\mathrm{sup}}(i)=0$ and hence $R_{\mathrm{in}}(i)=0$.

\paragraph{Supplier geographic concentration}
The number of suppliers does not capture how those suppliers are distributed geographically.
Multiple suppliers may be located within the same country and therefore remain exposed to common geographically correlated disruptions.
For each supplier $s\in S(i)$, let $G(s)$ denote its location, and define
\begin{equation}
q_{ig}
=
\frac{
\left|\{s\in S(i):G(s)=g\}\right|
}{
|S(i)|
}
\label{eq:ingredient-country-share}
\end{equation}
where $q_{ig}$ is the proportion of suppliers of input $i$ located in $g$.
The geographic concentration of the supplier base is measured using the Herfindahl index \citep{rhoades1993herfindahl}:
\begin{equation}
G_{\mathrm{sup}}(i)
=
\sum_{g\in G}q_{ig}^{2}
\label{eq:supplier-geographic-concentration}
\end{equation}
where $G$ denotes the set of locations represented in the supplier layer.
Higher values indicate that the suppliers of input $i$ are concentrated in fewer locations, whereas lower values indicate a more geographically distributed supplier base.
Since the Herfindahl index is already bounded, $G_{\mathrm{sup}}$ is min--max rescaled across inputs without a logarithmic transformation, giving $G_{\mathrm{sup}}^{\mathrm{norm}}(i)\in[0,1]$.

\paragraph{Input criticality}
The two components are combined to define the input criticality measure:
\begin{equation}
R_{\mathrm{in}}(i)
=
D_{\mathrm{in}}^{\mathrm{norm}}(i)
\times
G_{\mathrm{sup}}^{\mathrm{norm}}(i)
\label{eq:input-criticality}
\end{equation}
The multiplicative formulation treats structural dependency and geographic concentration as complementary conditions of input criticality.
A high score therefore requires both a broad dependence on the input relative to its supplier base and a geographic concentration of those suppliers.
If either component is low, the overall score is correspondingly reduced.
$R_{\mathrm{in}}(i)$ thus identifies inputs for which broad use across products coincides with limited supplier redundancy and geographic concentration, indicating potential upstream bottlenecks within the observed supply-chain structure.
In the vaccine case, the inputs are vaccine ingredients and suppliers are located by their headquarters country.

\subsection{Procurement Concentration}
\label{sec:purchaser-dependency}

The second scenario examines which distribution channels represent points of downstream concentration because they serve multiple locations while relying on a limited producer base.
A channel is any organisation that connects producers to the locations in which products are used, such as a procurement organisation, a distributor or a wholesaler.
Such organisations occupy an important structural position by connecting upstream production with downstream access across locations.
Procurement concentration therefore reflects the balance between the downstream reach of a channel and the redundancy of the producers from which it obtains supply.
The dependency pathway is
\[
L_{\mathrm{mfr}}\xrightarrow{\;\text{trade}\;}\underline{L_{\mathrm{chan}}}\xrightarrow{\;\text{dist}\;}L_{\mathrm{loc}}
\]
linking the producer base of a channel to the locations it serves.
For channel $c$, procurement concentration is defined as
\begin{equation}
C_{\mathrm{proc}}(c)
=
\frac{|G(c)|}{|M(c)|}
\label{eq:procurement-concentration}
\end{equation}
The numerator captures the downstream reach of channel $c$, while the denominator captures the redundancy of its upstream producer base.
A higher value indicates that a channel serves many locations while relying on relatively few producers.
It therefore identifies structures in which broad downstream access depends on a limited upstream producer base.
The transformation and normalisation procedure introduced above is applied to obtain $C_{\mathrm{proc}}^{\mathrm{norm}}(c)\in[0,1]$.
In the vaccine case, the channels are procurement organisations, which allocate vaccines to countries.

\subsection{Supplier-Concentration Exposure}
\label{sec:supply-failure-dependency}

The third scenario examines the extent to which locations are exposed to concentration within the upstream supplier base through the products in their portfolios.
A location may have access to multiple products while the inputs required by those products remain dependent on a limited number of observed suppliers.
Supplier-concentration exposure therefore captures the degree of supplier redundancy embedded within a location's observed product portfolio.
The dependency pathway is
\[
\underline{L_{\mathrm{loc}}}\xleftarrow{\;\text{use}\;}L_{\mathrm{prod}}\xrightarrow{\;\text{comp}\;}L_{\mathrm{input}}\xleftarrow{\;\text{prov}\;}L_{\mathrm{sup}}
\]
a single chain read from the scored location through the products it uses to the suppliers of their inputs.
For product $p$, let $I_S(p) = \{i\in I(p):|S(i)|>0\}$ denote the subset of inputs for which at least one supplier is observed.
The supplier-concentration exposure associated with product $p$ is defined as
\begin{equation}
e_{\mathrm{sup}}(p)
=
\frac{1}{|I_S(p)|}
\sum_{i\in I_S(p)}
\frac{1}{|S(i)|}
\label{eq:vaccine-supplier-exposure}
\end{equation}
For each input, the inverse supplier count $1/|S(i)|$ captures limited supplier redundancy.
It equals one for an input with a single observed supplier and decreases as additional suppliers are observed.
Averaging across $I_S(p)$ ensures that the measure reflects the concentration of the observed supplier base rather than the number of inputs recorded for a product.

Let $P_S(g) = \{p\in P(g):|I_S(p)|>0\}$ denote the products in location $g$'s portfolio for which supplier exposure can be evaluated.
Location-level supplier-concentration exposure is then defined as
\begin{equation}
E_{\mathrm{sup}}(g)
=
\frac{1}{|P_S(g)|}
\sum_{p\in P_S(g)}
e_{\mathrm{sup}}(p),
\qquad g\in G_P
\label{eq:supplier-concentration-exposure}
\end{equation}
A higher $E_{\mathrm{sup}}(g)$ indicates that the products available to location $g$ depend, on average, on inputs with fewer observed alternative suppliers.
The measure therefore provides a portfolio-level view of upstream supplier concentration without treating differences in recorded input counts as additional exposure.
$E_{\mathrm{sup}}(g)$ lies in $[0,1]$.
For comparing locations, we also report $E_{\mathrm{sup}}^{\mathrm{norm}}(g)$, obtained with the transformation and normalisation procedure introduced above.
In the vaccine case, locations are countries and their portfolios are the vaccines used in them.

\subsection{Manufacturer-Concentration Exposure}
\label{sec:production-failure-dependency}

The fourth scenario examines the extent to which locations depend on a concentrated producer base through the products in their portfolios.
A location may have access to several products while those products remain associated with a small number of producers.
Manufacturer-concentration exposure therefore measures the concentration of the observed producer base underlying a location's product portfolio.
The dependency pathway is
\[
\underline{L_{\mathrm{loc}}}\xleftarrow{\;\text{use}\;}L_{\mathrm{prod}}\xleftarrow{\;\text{prov}\;}L_{\mathrm{mfr}}
\]
connecting producers to the locations in which their products are used.
Since producer information is required to evaluate concentration, we define $P_M(g) = \{p\in P(g):|M(p)|>0\}$ as the subset of location $g$'s portfolio for which at least one producer is observed.
The producer composition of this portfolio is first expressed as a set of producer shares.
Each product contributes equally to the portfolio.
Where a product is associated with more than one producer, its contribution is divided equally among those producers.
The share attributable to producer $m$ is therefore
\begin{equation}
w_{mg}
=
\frac{1}{|P_M(g)|}
\sum_{p\in P_M(g)}
\frac{\mathbb{I}[m\in M(p)]}{|M(p)|}
\label{eq:manufacturer-share}
\end{equation}
where $\mathbb{I}[m\in M(p)]$ equals one when producer $m$ is associated with product $p$ and zero otherwise.
The resulting $w_{mg}$ represents the share of location $g$'s observed portfolio associated with producer $m$, such that $\sum_{m\in V^{[L_{\mathrm{mfr}}]}} w_{mg}=1$.

Manufacturer-concentration exposure is then calculated using the Herfindahl index:
\begin{equation}
E_{\mathrm{manu}}(g)
=
\sum_{m\in V^{[L_{\mathrm{mfr}}]}}
w_{mg}^{2},
\qquad g\in G_P
\label{eq:manufacturer-concentration-exposure}
\end{equation}
It measures measures how concentrated a location’s product portfolio is among producers. 
It equals one when a single producer supports the entire observed portfolio and decreases as producer shares become more evenly distributed. 
Diversification can therefore arise across products. 
For example, even if each product has only one producer, the portfolio can still be diversified if different producers supply different products. In the vaccine case, these producers are vaccine manufacturers. 
To compare locations, we also report $E_{\mathrm{manu}}^{\mathrm{norm}}(g)$, calculated using same normalisation procedure as $E_{\mathrm{sup}}^{\mathrm{norm}}(g)$.

The two exposure measures capture different forms of dependence. 
$E_{\mathrm{manu}}(g)$ aggregates each producer’s contribution across products, so it captures dependence on a producer. 
$E_{\mathrm{sup}}(g)$ captures dependence on limited sourcing options for individual inputs by averaging the reciprocal supplier count, \(1/|S(i)|\), first across the inputs of each product and then across products in the location’s portfolio. 
Two inputs with one supplier each thus make the same contribution to supplier-concentration exposure.

\subsection{Geographic Concentration}
\label{sec:geographic-concentration}

The fifth scenario examines the extent to which key supply-chain capabilities are geographically concentrated.
Supplier and producer redundancy may provide limited protection against geographically correlated disruptions when multiple organisations or production facilities are located within the same country or region.
Geographic concentration therefore captures a spatial dimension of structural vulnerability that is distinct from the structural criticality and concentration exposure examined in the preceding scenarios.
It combines a set of pathways that share the location layer,
\[
\{\,L_{\mathrm{sup}}\xrightarrow{\;\text{loc}\;}L_{\mathrm{loc}},\;\;
L_{\mathrm{mfr}}\xrightarrow{\;\text{loc}\;}L_{\mathrm{loc}},\;\;
L_{\mathrm{fac}}\xrightarrow{\;\text{floc}\;}L_{\mathrm{loc}}\,\}
\]
and is scored at the level of the system.
The supplier and producer layers capture the geographic distribution of organisations performing these functions, while the facility layer captures the distribution of physical production capacity.
Considering the layers separately allows organisational and facility concentration to be distinguished before they are combined at the system level.

Let $X\in\mathcal{X}$ index these layers, with $\mathcal{X}=\{S,M,T\}$ for suppliers, producers and facilities.
For each type $X$, let $n_{X,g}$ denote the number of nodes associated with location $g \in V^{[L_{\mathrm{loc}}]}$, and let $n_X$ denote the total number of nodes of that type.
The geographic share of type $X$ associated with location $g$ is defined as
\begin{equation}
q_{X,g}
=
\frac{n_{X,g}}{n_X}
\label{eq:geographic-share}
\end{equation}
Geographic concentration within each layer is measured using the Herfindahl index,
\begin{equation}
G_X
=
\sum_{g\in V^{[L_{\mathrm{loc}}]}}q_{X,g}^{2},
\qquad X\in\mathcal{X}
\label{eq:geographic-concentration}
\end{equation}
Higher values indicate greater geographic concentration.
The index reaches one when all nodes of a given type are associated with a single location and decreases as they are distributed more broadly and evenly across locations.
The measure therefore captures both the geographic breadth of a supply-chain capability and the distribution of that capability across locations.

The layer-specific measures are then combined to obtain the overall geographic concentration of the supply-chain system:
\begin{equation}
G
=
\frac{1}{|\mathcal{X}|}
\sum_{X\in\mathcal{X}}G_X
\label{eq:overall-geographic-concentration}
\end{equation}
Equal weighting gives each layer the same contribution to the overall measure.
As the layer-specific Herfindahl indices are calculated using the same bounded scale, no additional normalisation or logarithmic transformation is applied.
An application without a facility layer uses $\mathcal{X}=\{S,M\}$.

The resulting measure provides a system-level view of the spatial distribution of supply-chain capabilities.
A higher $G$ indicates that suppliers, producers and facilities are collectively more concentrated within a limited set of locations, whereas a lower value indicates a more geographically distributed structure.
Geographic concentration therefore complements the preceding pathway-specific measures by identifying structural vulnerability associated with the spatial configuration of the supply-chain system.
In the vaccine case, locations are countries, and the facilities are manufacturing sites.

\subsection{System-Level Integration}
\label{sec:system-level}

The five preceding scenarios isolate different structural dimensions of the multilayer network.
While this decomposition makes each source of structural vulnerability analytically distinguishable, the scenarios remain embedded within the same interconnected system.
We therefore complement the scenario-specific analysis with two system-level measures: interlayer connectivity and composite structural vulnerability.
Interlayer connectivity characterises the structural coupling between functional layers, while composite structural vulnerability integrates the five scenario-specific dimensions to provide an overall summary of structural vulnerability.

\paragraph{Interlayer connectivity}
Interlayer connectivity measures the density of observed dependency relations between pairs of functional layers.
For two connected layers $L_a$ and $L_b$, it is defined as
\begin{equation}
\rho_{ab}
=
\frac{
\left|E^{[L_a,L_b]}\right|
}{
\left|V^{[L_a]}\right|
\left|V^{[L_b]}\right|
}
\label{eq:interlayer-connectivity}
\end{equation}
where $E^{[L_a,L_b]}$ denotes the observed edge set connecting the two layers, counted as distinct node pairs, and $V^{[L_a]}$ and $V^{[L_b]}$ denote their respective node sets.
When more than one relation type connects the same pair of layers, $E^{[L_a,L_b]}$ denotes the union of the corresponding typed edge sets.
The denominator represents the maximum number of possible connections between the two layers, so $\rho_{ab}$ measures the proportion of potential interlayer relationships that are observed.
Higher values indicate denser structural coupling between the corresponding functional domains, whereas lower values indicate sparser coupling.
The collection of pairwise connectivity values therefore characterises how strongly the functional layers of the multilayer network are structurally connected.

\paragraph{Composite structural vulnerability}
The five scenarios quantify structural vulnerability at different levels of analysis.
Input criticality and procurement concentration are defined for inputs and channels, respectively, supplier- and manufacturer-concentration exposure are defined for locations, and geographic concentration is defined directly at the system level.
Recomposition therefore first summarises the four entity-level measures and then places the five structural dimensions on a common scale for integration.

Let $Z_{\mathrm{in}} = \frac{1}{|V^{[L_{\mathrm{input}}]}|} \sum_{i\in V^{[L_{\mathrm{input}}]}} R_{\mathrm{in}}(i)$, $Z_{\mathrm{proc}} = \frac{1}{|V^{[L_{\mathrm{chan}}]}|} \sum_{c\in V^{[L_{\mathrm{chan}}]}} C_{\mathrm{proc}}^{\mathrm{norm}}(c)$, $Z_{\mathrm{sup}} = \frac{1}{|G_P|} \sum_{g\in G_P} E_{\mathrm{sup}}(g)$, and $Z_{\mathrm{manu}} = \frac{1}{|G_P|} \sum_{g\in G_P} E_{\mathrm{manu}}(g)$.
$Z_{\mathrm{in}}$ and $Z_{\mathrm{proc}}$ average normalised scores, because $D_{\mathrm{in}}$ and $C_{\mathrm{proc}}$ are unbounded ratios, whereas $Z_{\mathrm{sup}}$ and $Z_{\mathrm{manu}}$ average the raw exposure values, which are already bounded.
All four summaries therefore lie within $[0,1]$.
A location whose portfolio contains no evaluable product, that is, with $P_S(g)$ or $P_M(g)$ empty, contributes zero to $Z_{\mathrm{sup}}$ or $Z_{\mathrm{manu}}$ respectively.

Geographic concentration $G$ is retained in its original Herfindahl form in \autoref{sec:geographic-concentration} so that geographic breadth remains part of the measure.
For system-level integration, however, it is mapped to the same $[0,1]$ scale as the other four structural dimensions.
For each node type $X\in\mathcal{X}$, let $G_X^{\min}$ denote the minimum attainable geographic concentration, corresponding to the most geographically dispersed feasible configuration in which the $n_X$ nodes are distributed as evenly as possible across the locations in the location layer.
The corresponding minimum for the overall geographic concentration measure is
\begin{equation}
G^{\min}
=
\frac{1}{|\mathcal{X}|}
\sum_{X\in\mathcal{X}}G_X^{\min}
\label{eq:overall-geographic-minimum}
\end{equation}
Geographic concentration is then rescaled for system-level integration as $Z_{\mathrm{geo}} = \frac{G-G^{\min}}{1-G^{\min}}$.
Here, $Z_{\mathrm{geo}}=0$ represents the most geographically dispersed configuration feasible for the observed numbers of suppliers, producers and facilities, whereas $Z_{\mathrm{geo}}=1$ represents complete geographic concentration.
This rescaling is used only for system-level integration while $G$ remains the geographic concentration measure used in the scenario-specific analysis.

The composite structural vulnerability index is defined as
\begin{equation}
F
=
w_1Z_{\mathrm{in}}
+
w_2Z_{\mathrm{proc}}
+
w_3Z_{\mathrm{sup}}
+
w_4Z_{\mathrm{manu}}
+
w_5Z_{\mathrm{geo}},
\qquad
\sum_{k=1}^{5}w_k=1,
\quad
w_k\geq0
\label{eq:system-level-integration}
\end{equation}
In the baseline specification, equal weights are assigned, $w_1=w_2=w_3=w_4=w_5=\frac{1}{5}$, giving each structural-vulnerability scenario the same contribution to the composite index.
Alternative weights may be introduced where theoretical, empirical, or decision-specific considerations justify different priorities.
Upstream supplier redundancy enters $F$ twice, through $D_{\mathrm{in}}$ in $Z_{\mathrm{in}}$ and through $1/|S(i)|$ in $Z_{\mathrm{sup}}$.
We retain both terms because they answer different questions, one scored on inputs and the other on locations, but equal weights therefore give supplier scarcity more influence on $F$ than the other dimensions.

The resulting index lies within $[0,1]$ and summarises the five structural dimensions identified through decomposition.
Higher values indicate greater combined structural vulnerability associated with input criticality, procurement concentration, supplier-concentration exposure, manufacturer-concentration exposure, and geographic concentration.
$F$ is therefore interpreted as a composite indicator of structural conditions in the observed multilayer network, rather than as a probability of disruption or a measure of expected loss.
Several of its components are rescaled between the lowest and highest values in the network, so $F$ is a relative summary of that network. Comparing $F$ across networks, sectors, or periods would require reference bounds fixed in advance.

\subsection{Illustrative case}
\label{sec:toy}

\begin{figure}[htbp]
    \centering
    \resizebox{\textwidth}{!}{%
\begin{tikzpicture}[
    every node/.style={font=\footnotesize},
    firm/.style={draw, rectangle, rounded corners=2pt, minimum width=7mm, minimum height=5mm, inner sep=1pt},
    prod/.style={draw, circle, minimum size=6mm, inner sep=0pt},
    inp/.style={draw, circle, minimum size=6mm, inner sep=0pt},
    hot/.style={fill=red!25, draw=red!70!black, thick},
    rel/.style={gray!70},
    hrel/.style={red!70!black, thick},
    ctry/.style={draw=gray!60, dashed, rounded corners=3pt},
    title/.style={font=\small\bfseries}]

  \node[anchor=east, gray] at (-0.6,3.0) {Manufacturers};
  \node[anchor=east, gray] at (-0.6,1.9) {Products};
  \node[anchor=east, gray] at (-0.6,0.8) {Inputs};
  \node[anchor=east, gray] at (-0.6,-0.4) {Suppliers};

  \begin{scope}
    \node[title] at (1.6,4.7) {Network A};
    \node[firm] (Am1) at (0.6,3.0) {$m_1$};
    \node[firm] (Am2) at (2.6,3.0) {$m_2$};
    \node[prod] (Av1) at (0.0,1.9) {$p_1$};
    \node[prod] (Av2) at (1.6,1.9) {$p_2$};
    \node[prod] (Av3) at (3.2,1.9) {$p_3$};
    \node[inp] (Ai1) at (0.0,0.8) {$i_1$};
    \node[inp] (Ai2) at (1.07,0.8) {$i_2$};
    \node[inp] (Ai3) at (2.13,0.8) {$i_3$};
    \node[inp] (Ai4) at (3.2,0.8) {$i_4$};
    \node[firm] (As1) at (0.0,-0.4) {$s_1$};
    \node[firm] (As2) at (1.07,-0.4) {$s_2$};
    \node[firm] (As3) at (2.13,-0.4) {$s_3$};
    \node[firm] (As4) at (3.2,-0.4) {$s_4$};
    \draw[ctry] (-0.5,-0.78) rectangle (1.57,-0.02);  \node[gray] at (0.53,-1.0) {$g_1$};
    \draw[ctry] (1.70,-0.78) rectangle (2.56,-0.02);  \node[gray] at (2.13,-1.0) {$g_2$};
    \draw[ctry] (2.77,-0.78) rectangle (3.63,-0.02);  \node[gray] at (3.2,-1.0) {$g_3$};
    \foreach \m/\v in {m1/v1, m1/v3, m2/v2, m2/v3} \draw[rel] (A\m) -- (A\v);
    \foreach \v/\i in {v1/i1, v1/i2, v2/i1, v2/i3, v3/i1, v3/i4} \draw[rel] (A\v) -- (A\i);
    \foreach \i/\s in {i1/s1, i1/s3, i2/s2, i2/s3, i3/s2, i3/s4, i4/s1, i4/s2} \draw[rel] (A\i) -- (A\s);
  \end{scope}

  \begin{scope}[xshift=6.0cm]
    \node[title] at (1.6,4.7) {Network B};
    \node[firm] (Bm1) at (0.6,3.0) {$m_1$};
    \node[firm] (Bm2) at (2.6,3.0) {$m_2$};
    \node[prod] (Bv1) at (0.0,1.9) {$p_1$};
    \node[prod] (Bv2) at (1.6,1.9) {$p_2$};
    \node[prod] (Bv3) at (3.2,1.9) {$p_3$};
    \node[inp, hot] (Bi1) at (0.0,0.8) {$i_1$};
    \node[inp, hot] (Bi2) at (1.07,0.8) {$i_2$};
    \node[inp] (Bi3) at (2.13,0.8) {$i_3$};
    \node[inp] (Bi4) at (3.2,0.8) {$i_4$};
    \node[firm] (Bs1) at (0.0,-0.4) {$s_1$};
    \node[firm] (Bs2) at (1.07,-0.4) {$s_2$};
    \node[firm] (Bs3) at (2.13,-0.4) {$s_3$};
    \node[firm] (Bs4) at (3.2,-0.4) {$s_4$};
    \draw[ctry] (-0.5,-0.78) rectangle (1.57,-0.02);  \node[gray] at (0.53,-1.0) {$g_1$};
    \draw[ctry] (1.70,-0.78) rectangle (2.56,-0.02);  \node[gray] at (2.13,-1.0) {$g_2$};
    \draw[ctry] (2.77,-0.78) rectangle (3.63,-0.02);  \node[gray] at (3.2,-1.0) {$g_3$};
    \foreach \m/\v in {m1/v1, m1/v3, m2/v2, m2/v3} \draw[rel] (B\m) -- (B\v);
    \foreach \v/\i in {v3/i3, v2/i4} \draw[rel] (B\v) -- (B\i);
    \foreach \v/\i in {v1/i1, v2/i1, v1/i2, v3/i2} \draw[hrel] (B\v) -- (B\i);
    \foreach \i/\s in {i3/s2, i3/s3, i4/s2, i4/s4} \draw[rel] (B\i) -- (B\s);
    \foreach \i/\s in {i1/s1, i2/s1, i2/s2} \draw[hrel] (B\i) -- (B\s);
  \end{scope}

  \draw[-{Stealth[length=2.5mm]}, gray!80!black, thick] (9.85,1.3) -- (10.85,1.3)
      node[midway, above, gray!80!black] {project};

  \begin{scope}[xshift=11.6cm]
    \node[title] at (1.6,4.7) {Firm-level view (A and B)};
    \node[firm] (Fc1) at (1.0,4.0) {$c_1$};
    \node[firm] (Fc2) at (2.6,4.0) {$c_2$};
    \node[firm] (Fm1) at (0.6,3.0) {$m_1$};
    \node[firm] (Fm2) at (2.6,3.0) {$m_2$};
    \node[firm] (Fs1) at (0.0,-0.4) {$s_1$};
    \node[firm] (Fs2) at (1.07,-0.4) {$s_2$};
    \node[firm] (Fs3) at (2.13,-0.4) {$s_3$};
    \node[firm] (Fs4) at (3.2,-0.4) {$s_4$};
    \draw[ctry] (-0.5,-0.78) rectangle (1.57,-0.02);  \node[gray] at (0.53,-1.0) {$g_1$};
    \draw[ctry] (1.70,-0.78) rectangle (2.56,-0.02);  \node[gray] at (2.13,-1.0) {$g_2$};
    \draw[ctry] (2.77,-0.78) rectangle (3.63,-0.02);  \node[gray] at (3.2,-1.0) {$g_3$};
    \foreach \s/\m in {s1/m1, s1/m2, s2/m1, s2/m2, s3/m1, s3/m2, s4/m2} \draw[rel] (F\s) -- (F\m);
    \foreach \m/\c in {m1/c1, m2/c1, m2/c2} \draw[rel] (F\m) -- (F\c);
  \end{scope}
\end{tikzpicture}%
}
    \vspace{-15pt}
     \caption{Two networks identical at the firm layer. Left and centre are networks A and B, which have the same manufacturers, products, suppliers and supplier countries (dashed boxes). 
     In network B (highlighted), input $i_1$ is sole-sourced and shared by the products of both manufacturers, and input $i_2$ is supplied only from country $g_1$. Right is the firm-to-firm projection of both networks, including the procurement organisations $c_1$ and $c_2$, which a firm-level analysis would use and which is the same for A and B.}
    \label{fig:toy-firm-equivalence}
\end{figure}
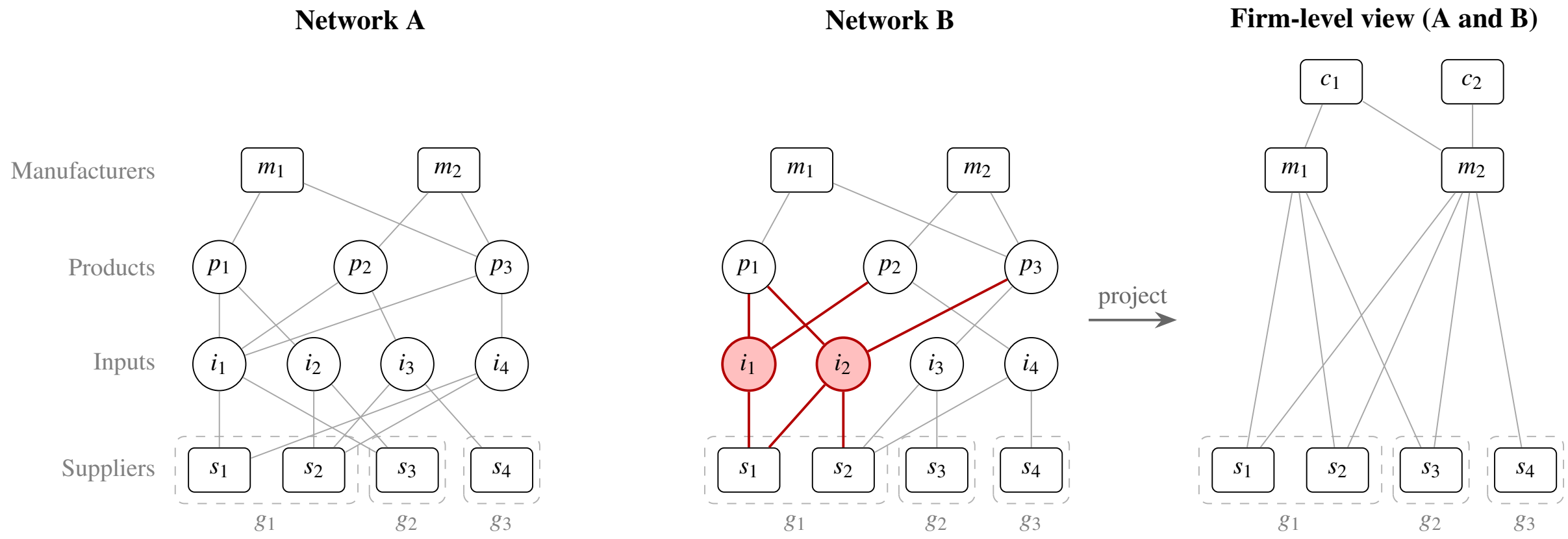

We construct two small networks, A and B, that a firm-level analysis cannot tell apart (\autoref{fig:toy-firm-equivalence}), in order to illustrate the additional value product and location layers bring.
Both representations contain the same four suppliers, two manufacturers and two procurement organisations, located in the same three countries.
Each manufacturer makes the same products, each country uses two products with both manufacturers behind its portfolio, and the procurement organisations buy from and supply the same firms and countries.
Their firm-to-firm projections therefore coincide the same 10 links, the same degree for every firm, and the same number of manufacturers behind every country's portfolio (right panel of \autoref{fig:toy-firm-equivalence}).

The two networks differ only in which inputs connect the suppliers to the products.
In network A, every input has two suppliers, and the most widely used input, $i_1$, is supplied from two countries.
In network B, $i_1$ is the only input with a single supplier and enters the products of both manufacturers, while $i_2$ is supplied by two firms located in the same country.
Here, a manufacturer that appears to buy from several suppliers in fact depends on one of them for an input it shares with the other manufacturer.

\autoref{tab:toy-firm-equivalence} reports the resulting measures.
Manufacturer-concentration exposure depends only on which manufacturers stand behind each country's products, and it is identical in the two networks, as are procurement concentration and geographic concentration.
The measures that follow the product layer distinguish results.
The supplier geographic concentration of $i_1$ and $i_2$ rises from 0.500 to 1.000, and supplier-concentration exposure rises in every country, from 0.500 to between 0.625 and 0.750.
A firm-level analysis would therefore rate the two networks as equally vulnerable, although B is more exposed to the failure of a single supplier and to a disruption in one country.
The table reports raw values because the normalised scores, and hence the composite index $F$, are rescaled within each network and rank entities only within the network for which they are computed.

\begin{table}[htbp]
\centering
\small
\caption{Firm-level indicators and raw structural measures for the two networks of \autoref{fig:toy-firm-equivalence}. The firm layer is identical, and measures that follow the product and location layers differ.}
\label{tab:toy-firm-equivalence}
\begin{tabular}{@{}lcc@{}}
\toprule
& \textbf{Network A} & \textbf{Network B} \\
\midrule
\multicolumn{3}{@{}l}{\textit{Firm layer}} \\
Firm-to-firm links & \multicolumn{2}{c}{10 (identical)} \\
Manufacturers behind each country's portfolio & \multicolumn{2}{c}{2 (identical)} \\
$E_{\mathrm{manu}}(g_1)$ & 0.500 & 0.500 \\
$E_{\mathrm{manu}}(g_2)$ & 0.625 & 0.625 \\
$E_{\mathrm{manu}}(g_3)$ & 0.625 & 0.625 \\
\midrule
\multicolumn{3}{@{}l}{\textit{Product and location layers}} \\
Inputs with a single supplier & 0 & 1 \\
$G_{\mathrm{sup}}(i_1)$ & 0.500 & 1.000 \\
$G_{\mathrm{sup}}(i_2)$ & 0.500 & 1.000 \\
$E_{\mathrm{sup}}(g_1)$ & 0.500 & 0.750 \\
$E_{\mathrm{sup}}(g_2)$ & 0.500 & 0.625 \\
$E_{\mathrm{sup}}(g_3)$ & 0.500 & 0.625 \\
\bottomrule
\end{tabular}
\end{table}

\section{Use Case Example: Covid-19 Vaccine Supply Chains}
\label{sec:case}

In this section, we apply the framework to the global COVID-19 vaccine supply chain. 
Vaccine supply chains offer a demanding test case for the framework.
Their inputs are tightly regulated, many are available from only a few qualified suppliers, procurement is partly pooled across countries, and products reach almost every country in the world.
Each of these features creates dependencies that a firm-to-firm view leaves out.
These dependencies also provide pathways through which disruptions can propagate: an upstream supply failure may affect vaccine manufacturing, subsequently disrupt procurement and distribution, and ultimately constrain vaccine availability across multiple countries \citep{golan2021vaccine}.

Vaccine manufacturing relies on specialised biological inputs, including active substances, adjuvants, lipid-nanoparticle components and single-use bioprocessing materials, many of which are available from only a limited number of qualified suppliers worldwide \citep{bown2022covid}.
These inputs, their suppliers and the associated production processes must comply with Good Manufacturing Practice, a regulatory framework that requires pharmaceutical products to be consistently produced and controlled according to predefined quality and safety standards \citep{covarrubias2022current}.
Once suppliers and production processes have been qualified, substitution can be costly and time-consuming and may require additional regulatory approval \citep{duijzer2018literature}.
A disruption affecting a supplier of a critical lipid, adjuvant or bioprocessing component can therefore affect several vaccine production processes that share the same input \citep{golan2021vaccine}.
Similar dependencies exist downstream, where a limited number of qualified manufacturers can constrain the alternatives available to procurement organisations and countries.

The COVID-19 pandemic showed how these characteristics translate into vulnerability.
Although vaccine development progressed at unprecedented speed and manufacturing capacity expanded rapidly, production remained constrained by shortages of critical upstream inputs \citep{McDonnellShafira2025}.
The Pfizer--BioNTech and Moderna mRNA vaccines depended on specialised lipid nanoparticle components, while the Novavax vaccine relied on a proprietary adjuvant, concentrating demand for critical inputs among a limited number of qualified suppliers \citep{bown2022covid}.
Shortages of lipids, filtration units and other single-use bioprocessing materials affected manufacturers more widely, and some adopted exceptional strategies, such as the reuse of filtration equipment, to sustain production \citep{bown2022covid, nae2023criticalcomponents}.

These vulnerabilities are not specific to the pandemic.
The loss of one of only two major influenza vaccine suppliers in 2004 reduced U.S. vaccine availability by approximately half for an entire influenza season \citep{duijzer2018literature}.
The consequences of such dependencies may grow as vaccine technologies diversify, production processes become more specialised, and geopolitical disruptions introduce additional constraints on sourcing, trade and manufacturing coordination.

Research on vaccine supply chains has examined these characteristics function by function, including inventory management, cold-chain operations, capacity planning, distribution under uncertainty, manufacturing scale-up and global access, and pooled procurement through organisations such as Gavi and UNICEF \citep{ga2019gavi}.
Vaccine supply chains are better understood as interdependent systems in which sourcing, production, procurement and distribution are connected through multiple forms of dependency \citep{duijzer2018literature}.
Examined separately, these functions give only a partial view: an upstream sourcing disruption can constrain manufacturing, change the options available to procurement organisations and ultimately affect vaccine availability across countries, yet these relationships are rarely examined as an integrated structure.
Resilience is frequently characterised using indicators such as the number of manufacturers or countries associated with a vaccine \citep{ga2019gavi, bown2022covid}.
Such indicators cannot reveal whether apparently diversified manufacturers or production locations share dependencies on the same upstream suppliers, ingredients or technologies \citep{bown2022covid}.
This is the gap that the product and location layers address, and the case allows us to test whether the framework identifies dependencies that firm-level counts miss (\autoref{sec:indicator-comparison}).

\subsection{Layer Configuration}
\label{sec:case-layers}

\begin{figure}[htbp]
    \centering\includegraphics[width=0.9\textwidth]{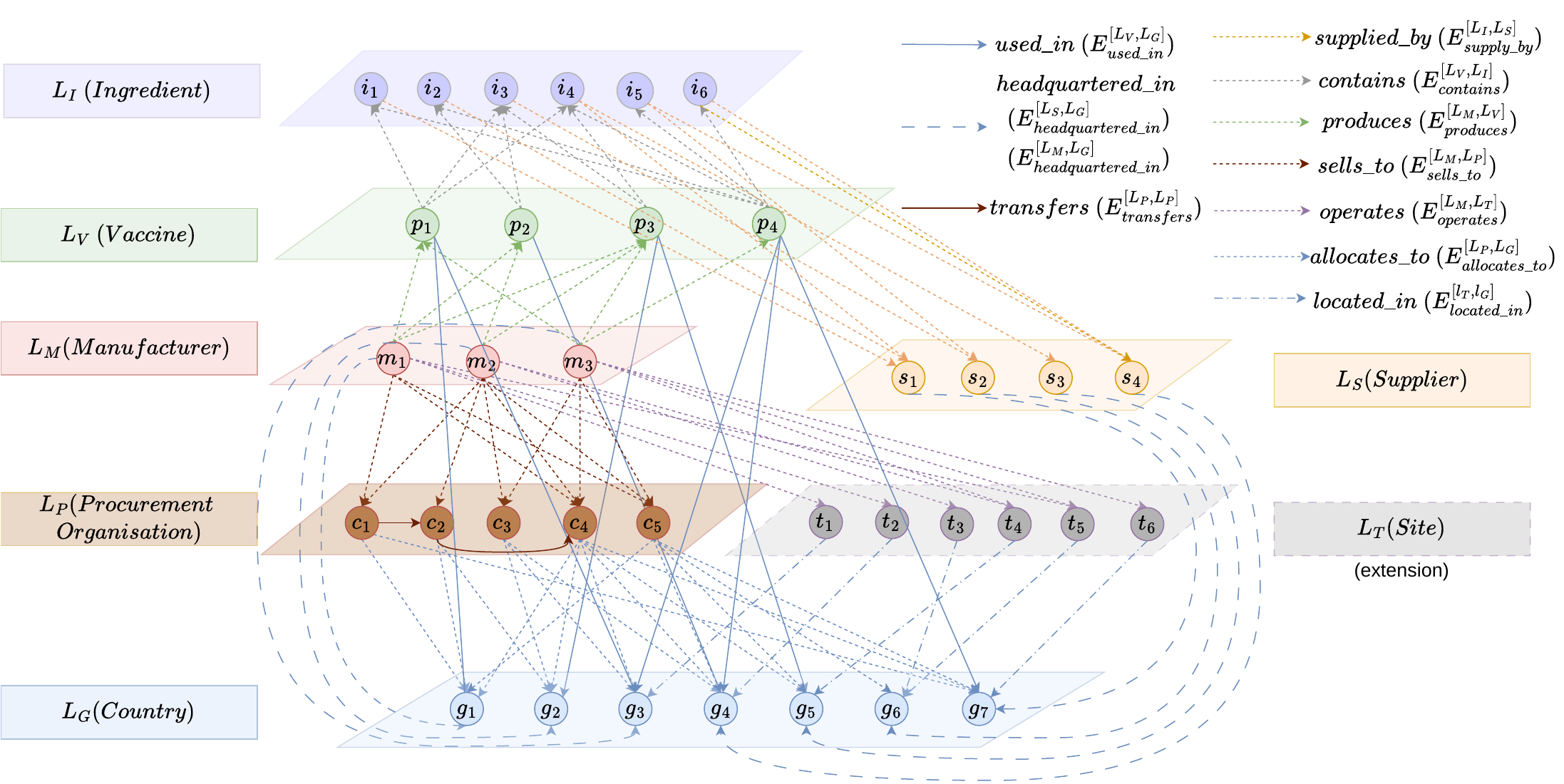}
    \caption{Multilayer representation of the global vaccine supply chain. Each box represents a layer and each arrow a typed relation, drawn in the direction in which it is recorded. The manufacturing-site layer (dashed) is the facility extension layer.}
    \label{fig:vaccine-layers}
\end{figure}

\autoref{tab:vaccine-layer-mapping} shows how the vaccine application refines the core layer types of \autoref{sec:core-layers}.
The layer design rule of \autoref{sec:layer-rule} produces seven layers, shown in \autoref{fig:vaccine-layers}.
Suppliers, manufacturers and procurement organisations form separate firm layers because each enters relations of its own. 
Suppliers provide ingredients, manufacturers produce vaccines and operate manufacturing sites, and procurement organisations buy from manufacturers and allocate vaccines to countries.
Procurement organisation type (pooled or national public) and ingredient category remain node attributes, since they do not change the relations an entity enters.
Manufacturing sites form a facility extension layer because they bring the operation and facility-location relations, which separate the location of manufacturers' headquarters from the location of production capacity.

\begin{table}[htbp]
\centering
\small
\caption{Vaccine instance of the framework: the layer types of \autoref{sec:representation} and the vaccine layers that refine them.}
\label{tab:vaccine-layer-mapping}
\begin{tabular}{@{}ll@{}}
\toprule
\textbf{Layer type} & \textbf{Vaccine layers} \\
\midrule
Product & Vaccine ($L_V$), ingredient ($L_I$) \\
Firm & Supplier ($L_S$), manufacturer ($L_M$), procurement organisation ($L_P$) \\
Location & Country ($L_G$) \\
Extension (facility) & Manufacturing site ($L_T$) \\
\bottomrule
\end{tabular}
\end{table}

The network consists of seven functional layers representing vaccines, ingredients, suppliers, manufacturers, manufacturing sites, procurement organisations, and countries. 
These layers capture distinct roles within the supply chain rather than sequential stages of material flow. 
Relationships between their entities describe vaccine composition, ingredient supply, vaccine production, manufacturing infrastructure, procurement and allocation, vaccine use, and geographic location. 
Together, the layers and their relationships provide an integrated representation of the supply-chain structure from upstream inputs to downstream vaccine use.

\paragraph{Layers and Nodes}
Let
\[
L=\{L_V,L_I,L_S,L_M,L_T,L_P,L_G\}
\] 
denote the set of layers corresponding to vaccines, ingredients, suppliers, manufacturers, manufacturing sites, procurement organisations, and geography, respectively. 

The layer-specific node sets are
\[
V^{[L_V]}=\{p_1,\ldots,p_{n_V}\},\quad
V^{[L_I]}=\{i_1,\ldots,i_{n_I}\},\quad
V^{[L_S]}=\{s_1,\ldots,s_{n_S}\},\quad
V^{[L_M]}=\{m_1,\ldots,m_{n_M}\},
\]
\[
V^{[L_T]}=\{t_1,\ldots,t_{n_T}\},\quad
V^{[L_P]}=\{c_1,\ldots,c_{n_P}\},\quad
V^{[L_G]}=\{g_1,\ldots,g_{n_G}\}
\]
Vaccine nodes represent vaccine products, while ingredient nodes represent active ingredients and other critical material inputs. 
Supplier and manufacturer nodes represent organisations performing the corresponding supply-chain roles. 
Manufacturing-site nodes represent production facilities, procurement nodes represent organisations involved in purchasing or allocating vaccines, and geography nodes represent countries appearing in the network through organisational location, manufacturing-site location, procurement and allocation, or vaccine use.

\paragraph{Node Attributes}
Additional heterogeneity within a functional layer is represented through node attributes rather than additional layers.
Each procurement node \(c\in V^{[L_P]}\) is assigned a procurement organisation type, 
\(\lambda_P(c)\in \{\text{pooled},\text{national public}\}\),
distinguishing pooled from national public procurement organisations. 
These actors remain within the same layer because they perform a common procurement or allocation function.
Similarly, each ingredient node \(i\in V^{[L_I]}\) is assigned a functional category, \(\lambda_I(i)\in \{\text{lipid},\text{adjuvant},\text{preservative},\text{stabiliser},\text{buffer},\ldots\}\).
These categories describe characteristics of ingredients rather than distinct supply-chain roles and are therefore represented as node attributes.

\paragraph{Relations}
The layers are connected through a set of typed relations that describe the functional structure of the vaccine supply chain. 
The interpretation of these relations as dependency pathways is introduced separately in \autoref{sec:measures}.

Vaccine composition and ingredient sourcing are represented by
\(
E^{[L_V,L_I]}_{\mathrm{contains}}
=
\{(p,i): p \text{ contains ingredient } i\}
\)
and
\(
E^{[L_I,L_S]}_{\mathrm{supplied\_by}}
=
\{(i,s): i \text{ is supplied by } s\}
\).
The first relation identifies the ingredients required in individual vaccine formulations, while the second links those ingredients to their identified suppliers.

Vaccine production and manufacturing infrastructure are represented by
\(
E^{[L_M,L_V]}_{\mathrm{produces}}
=
\{(m,p): m \text{ produces vaccine } p\}
\)
and
\(
E^{[L_M,L_T]}_{\mathrm{operates}}
=
\{(m,t): m \text{ owns or operates manufacturing site } t\}
\).
These relations distinguish the organisational role of vaccine manufacturers from the physical facilities associated with production. A direct relation between vaccines and manufacturing sites is not included because vaccine-specific production-site information is not consistently available in the observed data.

Procurement and allocation are represented by
\(
E^{[L_M,L_P]}_{\mathrm{sells\_to}}
=
\{(m,c): m \text{ supplies or sells vaccine to } c\}
\)
and
\(
E^{[L_P,L_G]}_{\mathrm{allocates\_to}}
=
\{(c,g): c \text{ allocates or supplies vaccine to country } g\}
\),
and where redistribution occurs between procurement organisations,
\(
E^{[L_P,L_P]}_{\mathrm{transfers}}
=
\{(c_a,c_b): c_a \text{ transfers or allocates vaccine supply to } c_b\}
\).
These relations represent the organisational structure through which vaccine supply moves from manufacturers to procurement organisations and subsequently to destination countries.

Country-level vaccine use is represented separately by
\(
E^{[L_V,L_G]}_{\mathrm{used\_in}}
=
\{(p,g): p \text{ is authorised for use or administered in country } g\}
\).
This relation records the association between vaccine products and the countries in which they are used, independently of the procurement route through which those vaccines are supplied.

Finally, the geographic locations of suppliers, manufacturers, and manufacturing sites are represented through
\(
E^{[L_S,L_G]}_{\mathrm{headquartered\_in}}
=
\{(s,g): s \text{ is headquartered in country } g\},
\)
\(
E^{[L_M,L_G]}_{\mathrm{headquartered\_in}}
=
\{(m,g): m \text{ is headquartered in country } g\},
\)
and
\(
E^{[L_T,L_G]}_{\mathrm{located\_in}}
=
\{(t,g): t \text{ is located in country } g\}.
\)
Using a common geography layer allows the locations associated with different supply-chain functions to be represented consistently within the same multilayer structure.

\paragraph{Multiple Organisation Roles}
An organisation that both manufactures vaccines and supplies ingredients appears once in each of the two layers, as described in \autoref{sec:layer-rule}.

\paragraph{Scope of the Representation}
The resulting multilayer network captures the principal relationships linking upstream sourcing, vaccine production, manufacturing infrastructure, procurement and allocation, vaccine use, and geography. 
However, the representation is limited by the availability of supply-chain data and does not capture every transaction between individual organisations. 
In particular, ingredient-specific transactions between suppliers and manufacturers are not consistently observable and are therefore not represented directly. 
The network consequently represents the observed structure of the global vaccine supply chain rather than a complete record of all supply-chain transactions. 
The next subsection explains how the measures of \autoref{sec:measures} apply to this representation.

\subsubsection{Pathway Measures in the Vaccine Case}
\label{sec:case-measures}

\begin{figure}[htbp]
    \centering
    \includegraphics[width=1.05\textwidth]{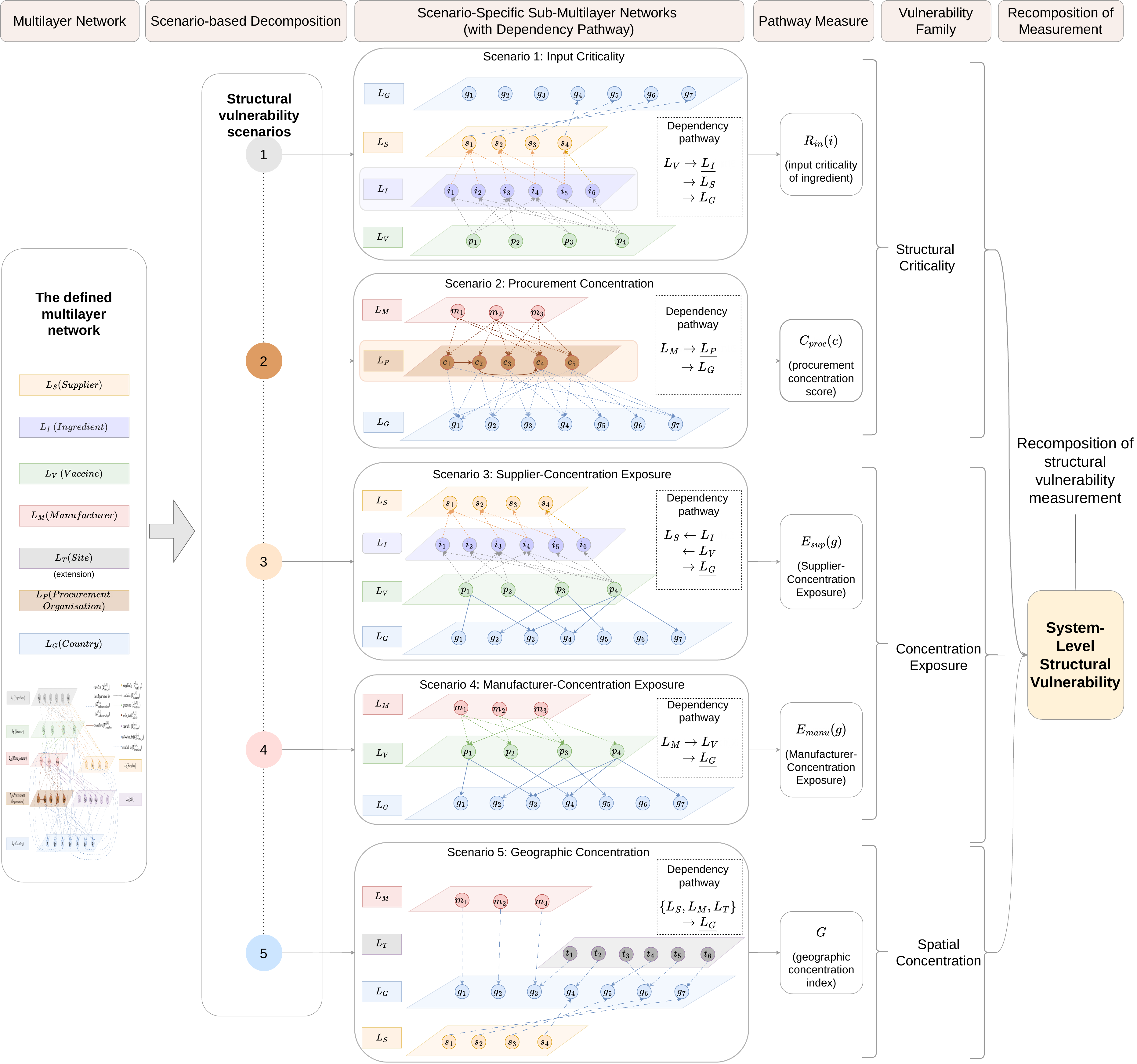}
    \caption{Structural vulnerability analysis framework in the vaccine case. Pathways use the notation of \autoref{sec:pathways}, and arrows show the recorded direction of each relation and the scored layer is underlined.
    The full multilayer network is decomposed into five scenario-specific sub-multilayer networks, within which dependency pathways and corresponding structural measures are defined.
    The resulting measurements are subsequently recomposed to characterise structural vulnerability at the system level.}
    \label{fig:analysis framework}
\end{figure}

The generic layers of \autoref{sec:measures} take the following form in the vaccine case. 
Products are vaccines ($L_{\mathrm{prod}}=L_V$), inputs are ingredients ($L_{\mathrm{input}}=L_I$), suppliers and producers are ingredient suppliers ($L_S$) and vaccine manufacturers ($L_M$), channels are procurement organisations ($L_{\mathrm{chan}}=L_P$), facilities are manufacturing sites ($L_T$) and locations are countries ($L_G$).
The sets used by the measures are defined through the vaccine relations as follows.
Let $P(i)= \{p\in V^{[L_V]}:(p,i)\in E^{[L_V,L_I]}_{\mathrm{contains}}\}$ denote the set of vaccines containing ingredient $i$, and let $S(i)= \{s\in V^{[L_S]}:(i,s)\in E^{[L_I,L_S]}_{\mathrm{supplied\_by}}\}$ denote its observed supplier base.
For each supplier $s\in S(i)$, $G(s)$ denotes its headquarters country.
Let $M(p) = \{m\in V^{[L_M]}:(m,p)\in E^{[L_M,L_V]}_{\mathrm{produces}}\}$ denote the set of observed manufacturers associated with vaccine $p$, and let $P(g)$ denote the set of vaccines used in country $g$, defined through $E^{[L_V,L_G]}_{\mathrm{used\_in}}$.
Let $G(c) = \{g\in V^{[L_G]}:(c,g)\in E^{[L_P,L_G]}_{\mathrm{allocates\_to}}\}$ denote the set of countries served by procurement organisation $c$, and let $M(c) = \{m\in V^{[L_M]}:(m,c)\in E^{[L_M,L_P]}_{\mathrm{sells\_to}}\}$ denote the set of manufacturers supplying it.
The provision relation is recorded in both directions in the vaccine data. 
Manufacturers \textit{produce} vaccines, while ingredients are \textit{supplied\_by} suppliers.
\autoref{tab:vaccine-scenarios} gives the resulting vaccine pathways, the questions they answer in the vaccine case, and the practical decisions each measure informs.
\autoref{fig:analysis framework} illustrates the decomposition of the vaccine network into the five scenarios and their recomposition at the system level.

\begin{table}[htbp]
\centering
\small
\setlength{\tabcolsep}{4pt}
\begin{tabular}{m{1.9cm}|m{3.5cm}|m{3.3cm}|m{1.5cm}|m{1.0cm}|m{2.6cm}}
\hline
\textbf{Scenario} &
\textbf{Pathway} &
\textbf{Question} &
\textbf{Entity Scored} &
\textbf{Metric} &
\textbf{Practical Decision} \\
\hline

\multicolumn{6}{c}{Structural Criticality} \\
\hline

\thead{Input\\Criticality} &
$L_V \xrightarrow{\text{\tiny contains}} \underline{L_I} \xrightarrow{\text{\tiny supplied\_by}} L_S \xrightarrow{\text{\tiny headquartered\_in}} L_G$ &
\textit{Which ingredients represent critical points in the vaccine supply chain due to their extensive use across vaccine products and reliance on a concentrated and geographically clustered supplier base?} &
Ingredient &
$R_{in}(i)$ &
\thead{\parbox{2.6cm}{
Strategic buffer stock positioning; \\
Second-source qualification for critical inputs
}} \\
\hline

\thead{Procurement\\Concentration} &
$L_M \xrightarrow{\text{\tiny sells\_to}} \underline{L_P} \xrightarrow{\text{\tiny allocates\_to}} L_G$ &
\textit{Which procurement organisations represent points of downstream concentration because of their broad allocation reach and reliance on a limited manufacturer base?} &
Procurement Organisation &
$C_{proc}(c)$ &
\thead{\parbox{2.6cm}{
Supply-base diversification within pooled channels; \\
Multi-channel procurement redundancy
}} \\
\hline

\multicolumn{6}{c}{Concentration Exposure} \\
\hline

\thead{Supplier-\\Concentration\\Exposure} &
$\underline{L_G} \xleftarrow{\text{\tiny used\_in}} L_V \xrightarrow{\text{\tiny contains}} L_I \xrightarrow{\text{\tiny supplied\_by}} L_S$ &
\textit{To what extent are countries structurally exposed to upstream supplier concentration through the inputs required by the vaccines in their portfolios?} &
Country &
$E_{sup}(g)$ &
\thead{\parbox{2.6cm}{
National preparedness planning; \\
Upstream supply-base diversification
}} \\
\hline

\thead{Manufacturer-\\Concentration\\Exposure} &
$\underline{L_G} \xleftarrow{\text{\tiny used\_in}} L_V \xleftarrow{\text{\tiny produces}} L_M$ &
\textit{To what extent are countries structurally exposed to manufacturer concentration through the vaccines in their portfolios?} &
Country &
$E_{manu}(g)$ &
\thead{\parbox{2.6cm}{
Second-source licensing and technology transfer; \\
Portfolio-level manufacturer diversification
}} \\
\hline

\multicolumn{6}{c}{Spatial Concentration} \\
\hline

\thead{Geographic\\Concentration} &
$\{L_S, L_M \xrightarrow{\text{\tiny headquartered\_in}} L_G;\ L_T \xrightarrow{\text{\tiny located\_in}} L_G\}$ &
\textit{To what extent are supplier, manufacturing, and production-site capabilities concentrated within a limited number of countries?} &
System (spatial) &
$G$ &
\thead{\parbox{2.6cm}{
Regional capacity development; \\
Exposure assessment for geographically correlated disruptions
}} \\
\hline

\end{tabular}
\caption{Structural vulnerability analysis scenarios in the vaccine case. Pathways follow the notation of \autoref{sec:pathways}, and the scored layer is underlined.}
\label{tab:vaccine-scenarios}
\end{table}

\subsection{Data and Network Construction}
\label{sec:data}

This subsection describes the empirical construction of the global COVID-19 vaccine supply-chain network based on the layer configuration of \autoref{sec:case-layers}. 
Since no single data source provides comprehensive coverage of both upstream and downstream vaccine supply-chain relationships, we integrate official vaccine and procurement datasets with publicly available evidence on upstream sourcing and production.
The resulting data are mapped to the layers, node attributes, and typed relationships defined in the multilayer schema, providing the empirical network on which the structural vulnerability analysis in 
\autoref{sec:analysis} is conducted.

\subsubsection{Upstream Data on Vaccine Supply Chains}
\label{sec:data-visibility}

In immunisation supply chains, data collection has concentrated on downstream information, such as stock levels and distribution performance \citep{altaf2021visibility}.
Official datasets maintained by international organisations provide extensive information on vaccine products, manufacturers, procurement, deliveries, and country-level distribution\footnote{World Health Organization, 2025 MI4A Public Vaccine Purchase Dataset, \url{https://www.who.int/publications/m/item/2025-mi4a-public-vaccine-purchase-dataset}.\label{fn: who mi4a dataset}}\footnote{World Health Organization, Full Vaccine Product List (2025), \url{https://www.who.int/publications/m/item/full-vaccine-product-list}. \label{fn: who full vaccine list}}. 
These resources have supported research on vaccine markets, pricing, access, and distribution, particularly during the COVID-19 pandemic \citep{ghaznavi2023estimating, wouters2021challenges}. 
However, information resources on upstream remain limited. 
For example, WHO market reports\footnote{World Health Organization, Global Vaccine Market Report 2024, \url{https://www.who.int/publications/m/item/global-vaccine-market-report-2024}.\label{fn: who report}} and UNICEF supply databases\footnote{UNICEF Supply Division, UNICEF Supply Annual Report 2024, \url{https://www.unicef.org/supply/reports/unicef-supply-annual-report-2024}. \label{fn: unicef report}}, provide information on vaccine manufacturers and supply volumes but generally do not identify the ingredients, specialised technologies, or supplier relationships involved in vaccine production. 
As a result, the dependencies connecting vaccine manufacturing to upstream inputs and suppliers remain only partially observable in established datasets.

Available upstream information is instead dispersed across heterogeneous and largely unstructured sources. 
Regulatory filings, corporate disclosures, annual reports, and investigative reports can provide information on production sites, contract manufacturing arrangements, and ingredient suppliers \citep{nae2023criticalcomponents, gao2023does}. 
However, this information varies across firms and jurisdictions, and is also rarely reported because sourcing and supplier relationships are often commercially sensitive \citep{hay2025resilience}. 
The empirical analysis, particularly for the analysis involving in both upstream and downstream, is therefore limited by the availability of upstream information.

Recent research works \citep{paulheim2016knowledge, almahri2025enhancing} on knowledge graphs and large language models offer new opportunities to address this limitation. 
Knowledge graphs provide a means of integrating heterogeneous information into structured representations of entities and their relationships \citep{paulheim2016knowledge}, while large language models can support the extraction of entities and relationships from unstructured public sources \citep{almahri2025enhancing}. 
These approaches are promising to assemble the upstream part of the network from public sources. 

\subsubsection{Data Sources}
\label{sec:data-sources}

The multilayer network is constructed from three complementary sources of evidence. 
First, the WHO Full Vaccine Product List\textsuperscript{\ref{fn: who full vaccine list}} provides standardised information on vaccine products and their manufacturers. 
Records relating to COVID-19 vaccines are used to identify vaccine products, manufacturers, and the corresponding production relationships represented in the vaccine and manufacturer layers.

Second, the 2025 MI4A Public Vaccine Purchase Dataset\textsuperscript{\ref{fn: who mi4a dataset}} provides country-reported procurement records covering 174 countries over the period 2005--2024. 
COVID-19 vaccine records are used to identify procurement organisations, destination countries, and downstream relationships connecting vaccine production, procurement, and country-level access.

Third, publicly available sources are used to recover upstream and production information not systematically recorded in the institutional datasets. 
These sources include regulatory documents, corporate disclosures, manufacturer websites, product documentation, and other publicly accessible reports. 
An LLM-assisted multi-agent framework extracts candidate entities and relationships from these materials, followed by entity normalisation, deduplication, and evidence validation. 
Only relationships supported by traceable source evidence are retained. 
The extraction architecture, validation procedure, and performance evaluation are reported in Appendix A\footnote{The appendix is provided as a separate supplementary document.
\label{fn:appendix}}.

\subsubsection{Network Construction}
\label{sec:data-integration}

Entities and relationships identified across the three data sources are standardised and mapped to the layer configuration of \autoref{sec:case-layers}. 
Records referring to the same vaccine, organisation, production site, or country are reconciled before integration to avoid duplicate representation across sources. 
Each retained entity is then assigned to its corresponding functional layer, and each relationship is mapped to one of the typed relations defined by the schema. 
Ingredient categories and procurement types are retained as node attributes rather than represented as additional layers.
A small number of suppliers, manufacturers and sites are linked to more than one country, either because sources disagree or because the entity operates in several.
For geographic concentration, each is assigned the country supported by the most records. 
Where several countries are equally supported, as for a joint manufacturer formed by firms headquartered in different countries, the entity is divided equally among them, so that every supplier, manufacturer and site carries a total weight of one.

The provenance of each relationship is recorded according to how it enters the network. 
\textit{Reported} relationships are obtained directly from structured institutional datasets. 
\textit{Extracted} relationships are identified from publicly available documents through the LLM-assisted extraction framework and retained with supporting evidence. 
\textit{Derived} relationships are created through deterministic mapping rules from observed information, such as linking a manufacturing site to its reported country. 
Maintaining this distinction provides traceability between the constructed network and the evidence from which its relationships are obtained.

\autoref{tab:network-stats} summarises the resulting multilayer network that consists of seven functional layers spanning vaccine products, ingredients, suppliers, manufacturers, manufacturing sites, procurement organisations, and geographies. 
Ingredient categories and procurement organisation types are represented as node attributes rather than as separate node types.
In total, it contains 1,095 nodes and 4,172 distinct typed relationships connecting upstream sourcing, vaccine production, manufacturing infrastructure, procurement, geographic location, and country-level vaccine use.

\begin{table}[t]
\centering
\caption{Basic statistics of the mapped multilayer vaccine supply-chain network.}
\label{tab:network-stats}
\begin{tabular}{l c | l c}
\hline
\textbf{Node Type} & \textbf{Count} & \textbf{Relationship Type} & \textbf{Count} \\
\hline
Vaccine                   & 74  & contains               & 477   \\
Ingredient                & 207 & supplied\_by           & 343   \\
Supplier                  & 162 & produces               & 77   \\
Manufacturer              & 52  & operates               & 154   \\
Manufacturing Site        & 314 & sells\_to              & 393 \\
Procurement Organisation  & 63  & allocates\_to          & 223 \\
Country                   & 223 & located\_in            & 316   \\
                          &     & used\_in               & 1977 \\
                          &     & headquartered\_in      & 212 \\                          
\hline
\textbf{Total Nodes} & \textbf{1,095} & \textbf{Total Relationships} & \textbf{4,172} \\
\hline
\end{tabular}
\begin{tablenotes}
\footnotesize
\leftskip=0em
\rightskip=0em
\item[Note:] Ingredient nodes represent formulation-level components identified from vaccine product information, including active substances, adjuvants, excipients, stabilisers, and buffers. 
Functional classifications (87) of these ingredients are represented as node attributes rather than as a separate layer. 
The procurement layer contains 63 procurement organisations, comprising 59 national public and 4 pooled procurement organisations, and procurement organisation type is likewise represented as a node attribute. 
The geography layer contains all countries represented in the constructed network and is therefore broader than the subset $G_P$ used for country-level portfolio exposure analysis.
Relationship counts are distinct node pairs for each relation type. 
The source data record \textit{sells\_to} and \textit{allocates\_to} once per vaccine (619 and 1,977 records) and repeat some records of other relation types, and each node pair is counted once.
\end{tablenotes}
\end{table}

In addition, this constructed multilayer network represents observable structural relationships rather than a complete record of commercial transactions. 
Supplier contracts, transaction volumes, production capacities, inventories, and other commercially sensitive or time-varying operational information are not consistently observable and are therefore outside the scope of the constructed network.

\subsubsection{Coverage of Upstream Relations}
\label{sec:data-gap}

These sources determine which dependencies the network can represent.
Institutional datasets record vaccine products, manufacturers, procurement and allocation, and public documents reveal which suppliers provide which ingredients, but no source records which supplier delivers which ingredient to which manufacturer.
Such ingredient-specific transactions are commercially sensitive and are rarely disclosed \citep{hay2025resilience}.
An upstream firm-to-firm network could only be built from these sources by inferring supplier–manufacturer links from shared products, so we do not include such links as relations. 
The dependency of vaccines on suppliers is therefore recorded only through the product layer. 
A vaccine contains an ingredient, and the ingredient has suppliers. 
Since firm-to-firm transactions are confidential, the product layer is the only route by which upstream dependency can be traced, and an analysis restricted to the firm layer would have no upstream structure to work with.

Supplier relations are also incomplete for some ingredients.
Of the 207 ingredients in the network, 54 have no identified supplier.
They are not treated as sole-sourced.
We excluded them from supplier-concentration exposure, which is computed over ingredients with at least one observed supplier (\autoref{sec:supply-failure-dependency}), and give them an input-criticality score of zero (\autoref{sec:input-dependency}).
Treating them as sole-sourced would raise the exposure of portfolios with incomplete supplier data.
Excluding them keeps the measures tied to observed relations, at the cost that exposure partly reflects data coverage, as \autoref{sec:indicator-comparison} shows.

\section{Structural Vulnerability Analysis}
\label{sec:analysis}

\subsection{Input Criticality}
\label{sec:results-input-criticality}

\begin{figure}[htbp]
    \centering
    \includegraphics[width=0.85\textwidth]{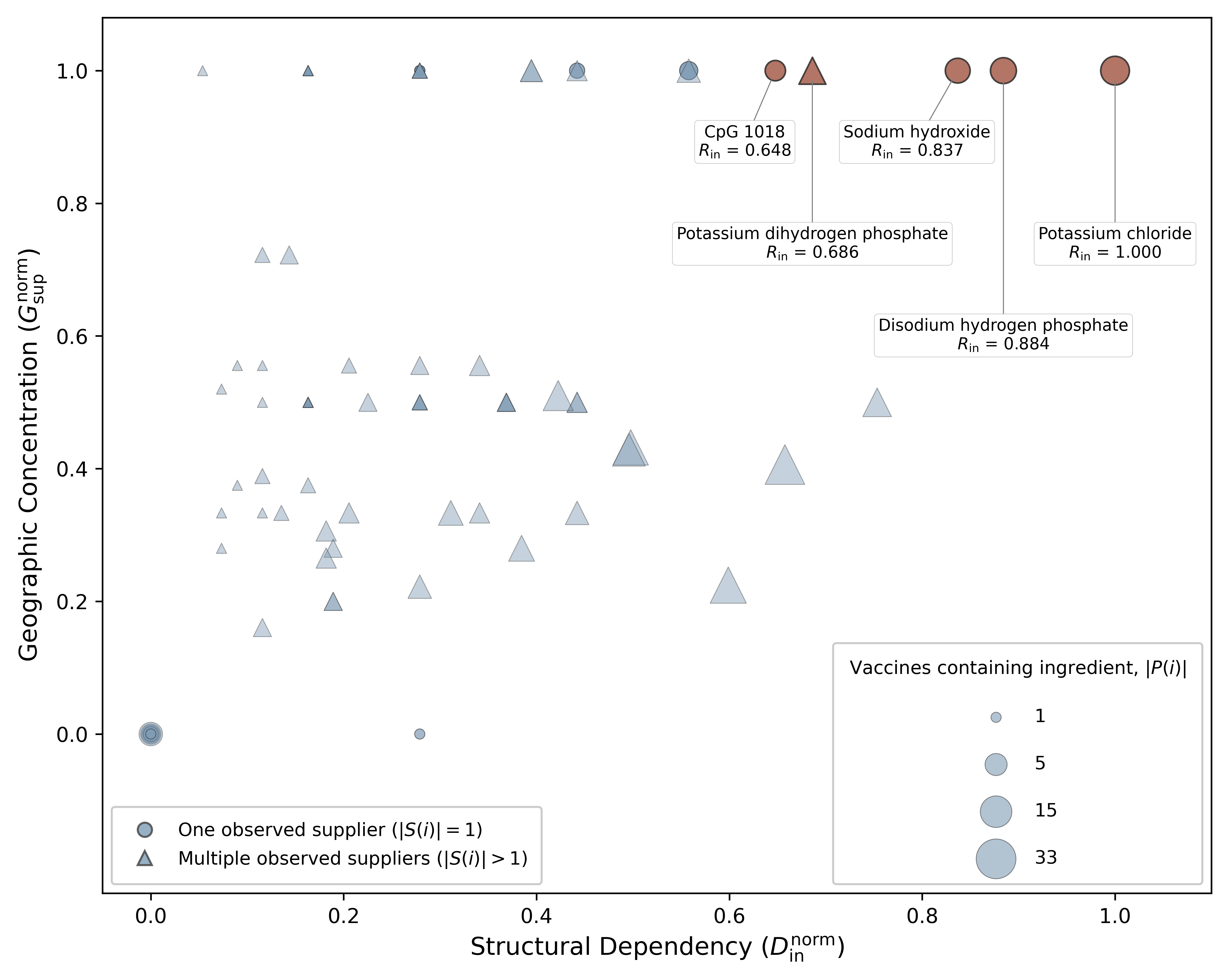}
    \caption{Input criticality across vaccine ingredients. 
    Structural dependency ($D_{\mathrm{in}}^{\mathrm{norm}}$) captures vaccine dependence relative to the observed supplier base, while geographic concentration ($G_{\mathrm{sup}}^{\mathrm{norm}}$) captures the spatial concentration of observed suppliers. 
    Marker size represents the number of vaccines containing each ingredient, and marker shape distinguishes ingredients with one observed supplier from those with multiple observed suppliers. 
    Highlighted markers identify the five ingredients with the highest input-criticality scores ($R_{\mathrm{in}}$).}
    \label{fig:input-criticality}
\end{figure}

The first scenario evaluates input criticality along the pathway $L_V \rightarrow \underline{L_I} \rightarrow L_S \rightarrow L_G$, identifying ingredients for which broad use across vaccine products coincides with a limited and geographically concentrated observed supplier base.
\autoref{fig:input-criticality} shows the two dimensions of this measure: normalised structural dependency, $D_{\mathrm{in}}^{\mathrm{norm}}(i)$, and normalised supplier geographic concentration, $G_{\mathrm{sup}}^{\mathrm{norm}}(i)$. 
Marker size represents the number of vaccines containing each ingredient, while marker shape distinguishes ingredients with one observed supplier from those with multiple observed suppliers.

The results show substantial variation across both dimensions. 
Most ingredients have relatively low structural dependency, whereas a distinct group reaches complete observed geographic concentration ($G_{\mathrm{sup}}^{\mathrm{norm}}=1$). 
This group includes both ingredients with a single observed supplier and ingredients with multiple suppliers located in the same country, showing that supplier redundancy does not necessarily provide geographic diversification. 
Geographic concentration alone, however, is insufficient to produce high input criticality. 
Several ingredients along the upper boundary remain low on structural dependency.
The highest scores occur towards the upper-right of the distribution, where geographic concentration coincides with broad vaccine dependence relative to the observed supplier base.

Potassium chloride records the highest input-criticality score ($R_{\mathrm{in}}=1.000$), followed by disodium hydrogen phosphate ($0.884$), sodium hydroxide ($0.837$), potassium dihydrogen phosphate ($0.686$), and CpG~1018 ($0.648$). 
Their supplier structures are not identical. 
Potassium dihydrogen phosphate has multiple observed suppliers that remain geographically concentrated, whereas the other four have a single supplier identified in the constructed network. 
The measure therefore captures criticality arising both from limited observed supplier redundancy and from geographic concentration that persists despite multiple suppliers.

The composition of this group needs careful reading.
CpG~1018 is a specialised adjuvant associated with Dynavax\footnote{Valneva and Dynavax announce commercial supply agreement for inactivated, adjuvanted COVID-19 vaccine candidate, press release, September 2020, \url{https://valneva.com/press-release/valneva-and-dynavax-announce-commercial-supply-agreement-for-inactivated-adjuvanted-covid-19-vaccine/}.} and used in vaccine products including Valneva's VLA2001 and Biological~E's Corbevax \citep{zhao2023vaccine, castrodeza2023adjuvants}, so a narrow observed supplier base is plausible for it.
By contrast, the other highly ranked inputs are common formulation components, such as buffer salts, for which commercial supply is likely to extend well beyond the suppliers named in vaccine-specific sources.
Their high scores reflect broad use across vaccines combined with the few suppliers that these sources disclose, and so indicate where supplier data are thinnest as well as where supply is concentrated (\autoref{sec:discussion-limitations}).

These results identify potential upstream bottlenecks within the observed network rather than establishing the absence of alternative suppliers.
They are consistent with the view that structural criticality emerges where broad use across vaccine products coincides with limited supplier redundancy and geographic concentration \citep{feddema2023upscaling}.

\subsection{Procurement concentration}
\label{sec:purchaser-results}

The second scenario evaluates procurement concentration along the pathway $L_M \rightarrow \underline{L_P} \rightarrow L_G$, identifying procurement organisations whose downstream reach is large relative to the breadth of their observed manufacturer base. 
While the first scenario locates structural criticality upstream among vaccine ingredients, this scenario examines concentration at the downstream interface through which manufacturers are connected to countries.

\begin{figure}[htbp]
    \centering
    \includegraphics[width=0.85\textwidth]{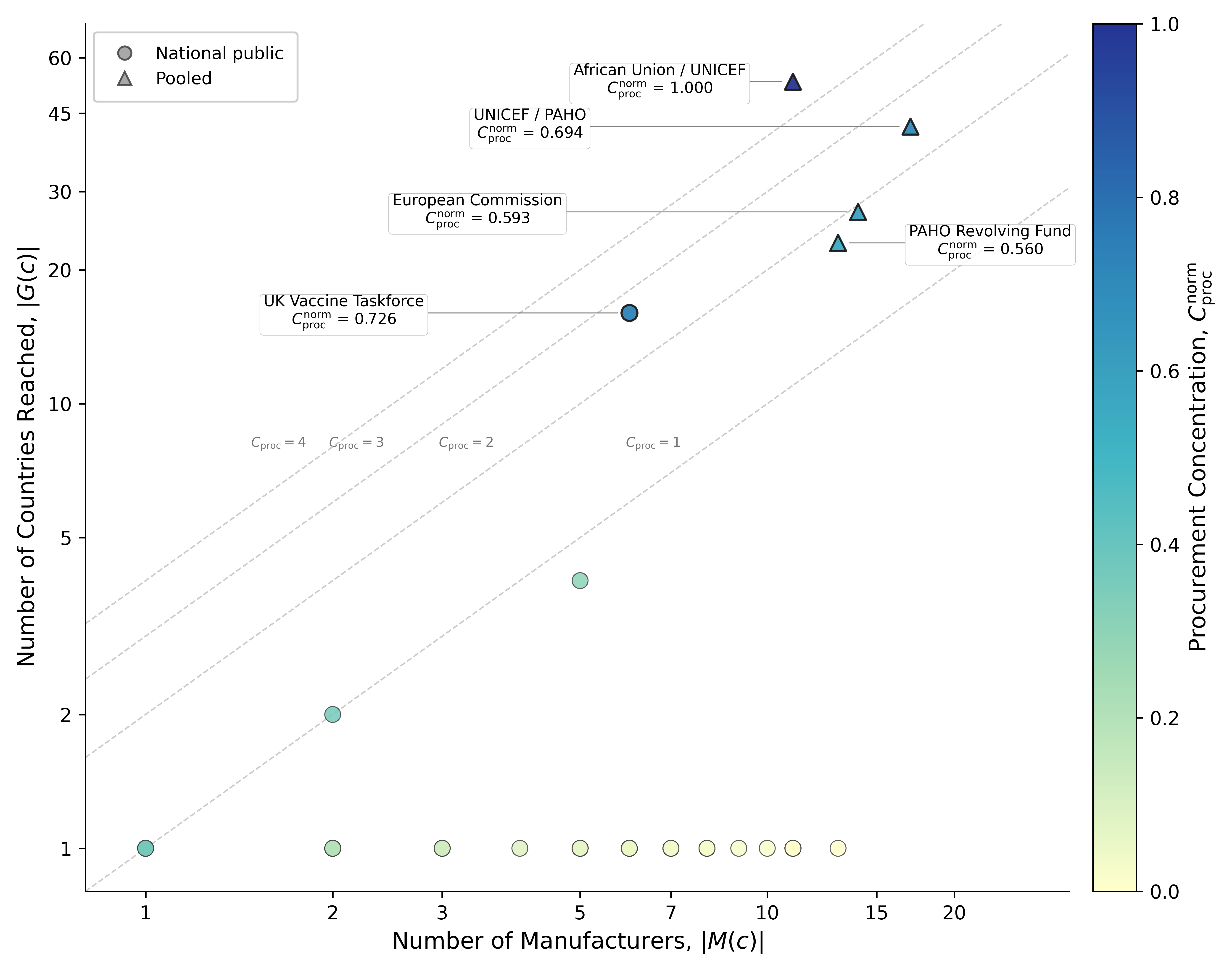}
    \caption{Procurement concentration across procurement organisations. 
    Each organisation is positioned according to the number of observed manufacturers, $|M(c)|$, and countries reached, $|G(c)|$. 
    Colour represents $C_{\mathrm{proc}}^{\mathrm{norm}}(c)$, and marker shape distinguishes national public from pooled procurement organisations.
    Dashed lines indicate equal values of $C_{\mathrm{proc}}(c)=|G(c)|/|M(c)|$. 
    Both axes are shown on logarithmic scales.}
    \label{fig:procurement-concentration}
\end{figure}

\autoref{fig:procurement-concentration} shows each procurement organisation according to its number of observed manufacturers, $|M(c)|$, and countries reached, $|G(c)|$. 
Marker shape distinguishes national public from pooled procurement organisations, while colour represents the normalised procurement concentration, $C_{\mathrm{proc}}^{\mathrm{norm}}(c)$.
The dashed lines indicate equal values of the unnormalised ratio $C_{\mathrm{proc}}(c)=|G(c)|/|M(c)|$.

A clear distinction emerges between national and pooled procurement structures.
National public procurement organisations are concentrated in the lower part of the figure because their downstream reach is largely confined to individual countries.
Pooled organisations, by contrast, connect manufacturer portfolios to substantially larger groups of countries. 
Procurement concentration therefore reflects the balance between manufacturer breadth and downstream reach rather than either dimension alone.

The African Union / UNICEF organisation\footnote{UNICEF signs first COVID-19 vaccine agreement to supply African Union, July 2021, \url{https://www.unicefusa.org/press/unicef-signs-first-covid-19-vaccine-agreement-supply-african-union}.} records the highest normalised procurement concentration ($C_{\mathrm{proc}}^{\mathrm{norm}}=1.000$), reaching 53 countries through 11 observed manufacturers. 
The UNICEF / PAHO arrangement\footnote{UNICEF and PAHO launch joint COVID-19 vaccine tender on behalf of COVAX Facility, November 2020, \url{https://www.paho.org/en/news/12-11-2020-unicef-and-paho-launch-joint-covid-19-vaccine-tender-behalf-covax-facility}.} reaches 42 countries through a broader base of 17 manufacturers and consequently records a lower score ($0.694$). 
This comparison illustrates the role of manufacturer diversification.
Broad downstream reach creates greater concentration when it is supported by a comparatively narrower manufacturer base. 
The UK Vaccine Taskforce\footnote{UK Government, Vaccine Taskforce: objectives and membership of the steering group, November 2020, \url{https://www.gov.uk/government/publications/the-vaccine-taskforce-objectives-and-membership-of-steering-group/vtf-objectives-and-membership-of-the-steering-group}.} ranks second ($0.726$), above UNICEF / PAHO, reaching 16 countries and territories through 6 manufacturers.
It is the only national public organisation whose reach extends beyond four countries, because its allocations in the data cover the four nations of the United Kingdom together with the Crown Dependencies and overseas territories.
The European Commission\footnote{European Court of Auditors, Special report 19/2022: EU COVID-19 vaccine procurement, \url{https://op.europa.eu/webpub/eca/special-reports/covid19-vaccines-19-2022/en/}.} ($0.593$) and PAHO Revolving Fund\footnote{Pan American Health Organization, PAHO Revolving Fund for Access to Vaccines, \url{https://www.paho.org/en/revolving-fund}.} ($0.560$) represent intermediate configurations of the same relationship.

Overall, the results show that cross-country procurement concentration is associated mainly with a small number of pooled organisations and with the UK Vaccine Taskforce, whose national remit spans several jurisdictions.
Other national procurement organisations may also rely on relatively few manufacturers, but their downstream reach remains geographically limited.
The second scenario therefore identifies where broad access across multiple countries is connected to a comparatively concentrated observed manufacturer base, revealing potential downstream concentration points that are not apparent from manufacturer or country counts considered separately.

\subsection{Supplier-Concentration Exposure}
\label{sec:supply-results}

The third scenario evaluates supplier-concentration exposure along the pathway $L_S \leftarrow L_I \leftarrow L_V \rightarrow \underline{L_G}$, examining the extent to which countries inherit concentration in the upstream ingredient supply base through their vaccine portfolios. 
While the first scenario identifies critical ingredients, this scenario shifts the analysis downstream to determine how strongly each country's observed vaccine portfolio is connected to ingredients with concentrated supplier structures.

\begin{figure}[t]
    \centering
    \includegraphics[width=\textwidth]{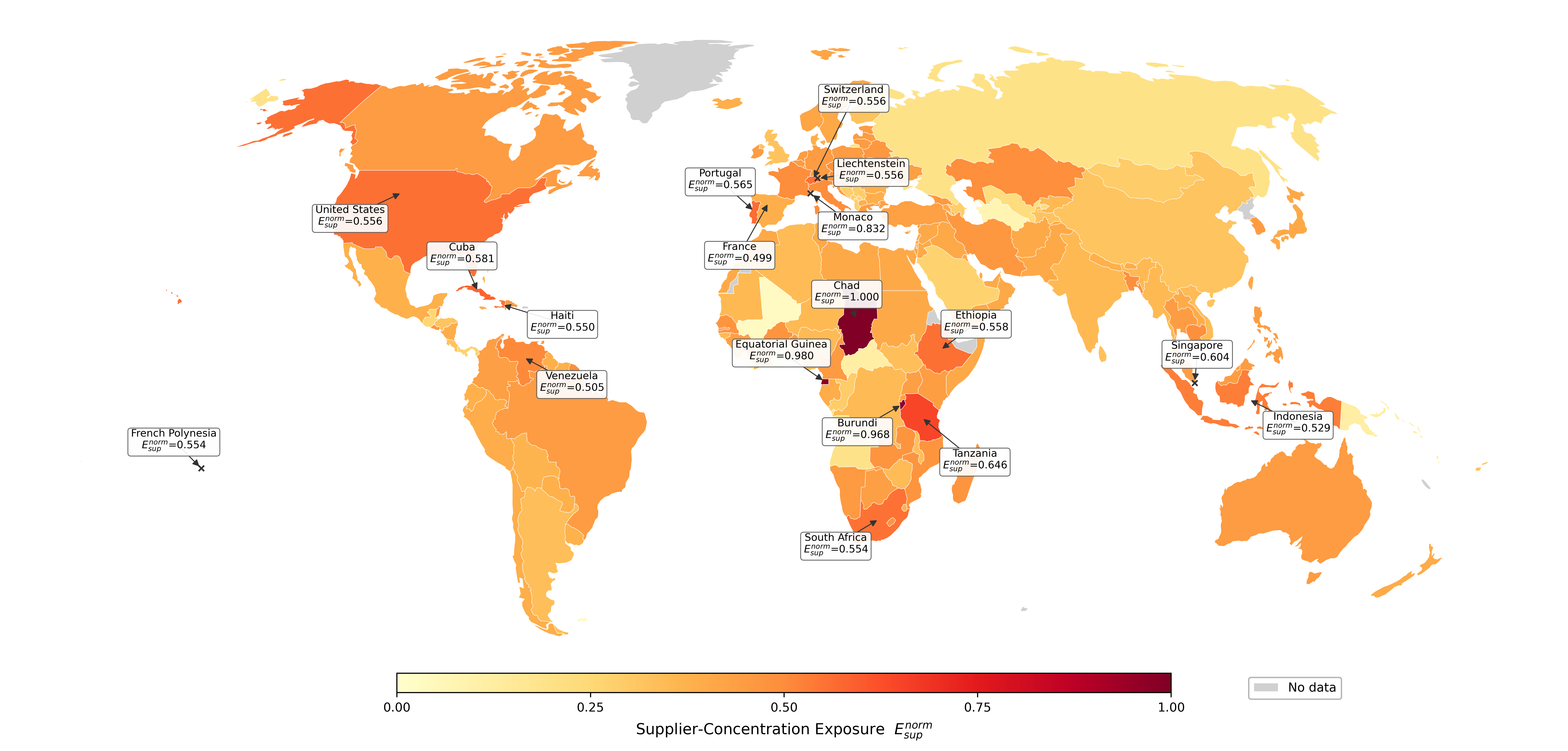}
    \caption{Global distribution of supplier-concentration exposure, shown as the normalised score $E^{\mathrm{norm}}_{\mathrm{sup}}(g)$. 
    Country shading represents the extent to which each country's observed vaccine portfolio is connected to concentrated upstream ingredient suppliers, with darker shading indicating greater exposure. 
    Grey denotes countries for which exposure cannot be evaluated from the observed network. 
    Labels identify selected countries and territories across the distribution.}
    \label{fig:supplier-exposure}
\end{figure}

\autoref{fig:supplier-exposure} presents the resulting supplier-concentration exposure across countries, reported as the normalised score $E^{\mathrm{norm}}_{\mathrm{sup}}(g)$ of \autoref{sec:supply-failure-dependency}, which ranks countries within the network. 
The results show substantial variation. 
Most countries exhibit moderate levels of exposure, while a smaller group occupies the upper end of the distribution. 
Chad records the highest exposure ($E^{\mathrm{norm}}_{\mathrm{sup}}=1.000$), followed by Equatorial Guinea ($0.980$) and Burundi ($0.968$), while Singapore ($0.604$), the United States ($0.556$), South Africa ($0.554$) and France ($0.499$) lie closer to the middle of the observed distribution.

The differences across countries reflect the composition of the vaccine portfolios represented in the network. 
Countries with higher scores are more strongly connected to vaccines whose ingredients have concentrated observed supplier bases, whereas portfolios containing vaccines supported by more diversified ingredient-supplier structures produce lower exposure. 
The high scores observed for Chad, Equatorial Guinea, and Burundi indicate the concentration inherited through the upstream structures associated with the vaccines represented in their portfolios.

The results also show that upstream concentration does not propagate uniformly across countries. 
A critical ingredient identified in the first scenario contributes to country-level exposure only through vaccines containing that ingredient and represented in the country's portfolio. 
The composition and breadth of the portfolio therefore shape how upstream supplier concentration is carried downstream. 
This explains why countries participating in the same global vaccine supply system can exhibit markedly different exposure profiles and why broad vaccine access does not, by itself, determine the level of supplier-concentration exposure.

\subsection{Manufacturer-Concentration Exposure}
\label{sec:production-results}

The fourth scenario evaluates manufacturer-concentration exposure along the pathway $L_M \rightarrow L_V \rightarrow \underline{L_G}$, examining the extent to which countries depend on a concentrated manufacturer base through the vaccines in their portfolios. 
A high score indicates that a country's observed vaccine portfolio is concentrated among a smaller set of manufacturers, whereas a lower score indicates that the portfolio is distributed more broadly across manufacturers.

\begin{figure}[t]
    \centering
    \includegraphics[width=\textwidth]{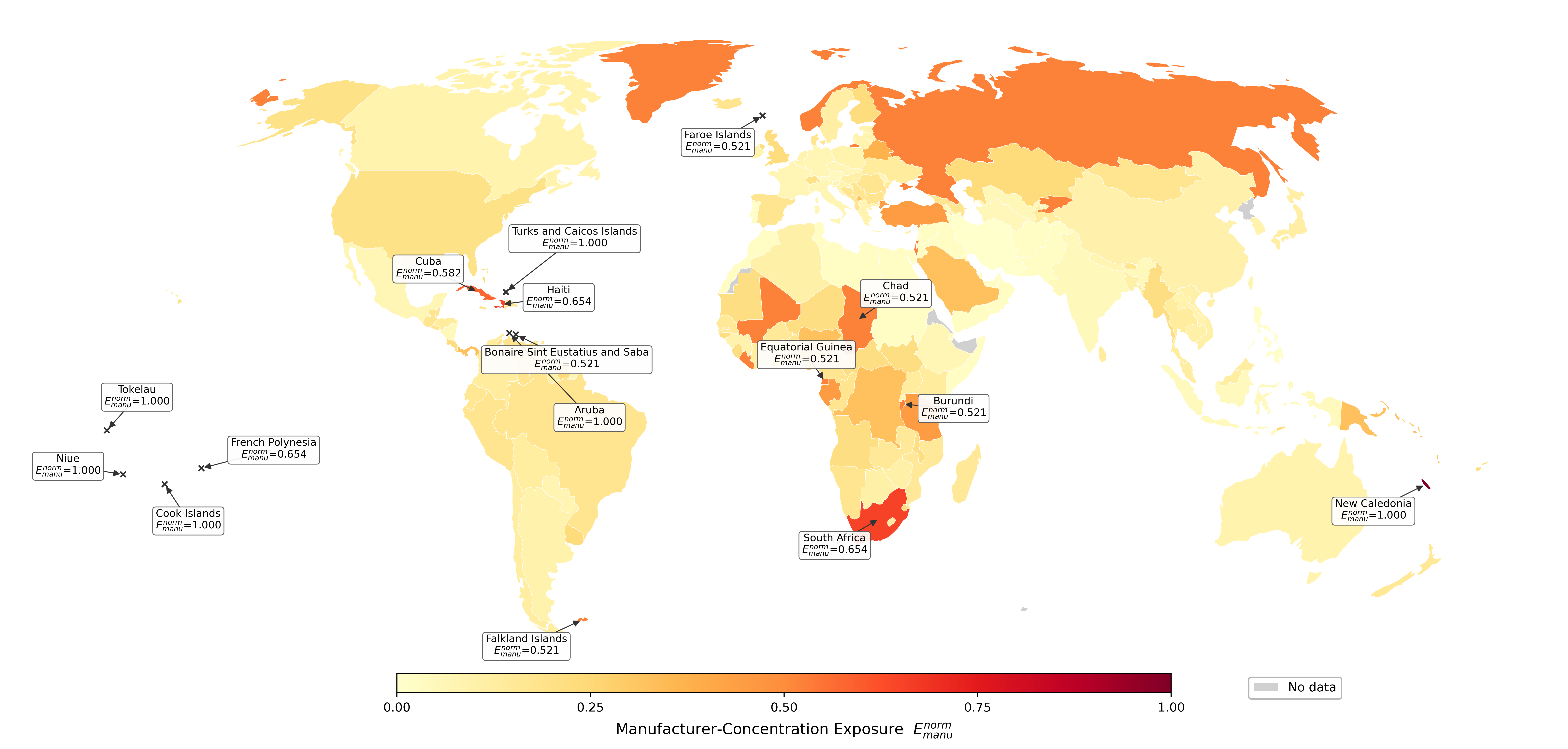}
    \caption{Global distribution of manufacturer-concentration exposure, shown as the normalised score $E^{\mathrm{norm}}_{\mathrm{manu}}(g)$. 
    Country shading represents the concentration of the observed manufacturer base underlying each country's vaccine portfolio, ranging from $0$ (light) to $1$ (dark red). 
    Grey denotes countries for which the measure cannot be calculated from the available data.
    Selected countries and territories with relatively high exposure are labelled.}
    \label{fig:manufacturer-exposure}
\end{figure}

\autoref{fig:manufacturer-exposure} shows the resulting country-level exposure, reported as the normalised score $E^{\mathrm{norm}}_{\mathrm{manu}}(g)$ of \autoref{sec:production-failure-dependency}. 
The distribution is relatively uneven, with low manufacturer-concentration exposure across much of North America, Europe, and Asia, but higher values for a smaller group of countries and territories.
This pattern indicates that dependence on a concentrated manufacturer base is not uniformly distributed across national vaccine portfolios.

The highest exposure ($E^{\mathrm{norm}}_{\mathrm{manu}}=1.000$) is observed for several small island states and territories, including Aruba, the Cook Islands, Niue, Tokelau, the Turks and Caicos Islands, and New Caledonia.
Relatively high exposure is also observed for French Polynesia, Haiti, and South Africa ($0.654$), while a further group, including Cuba ($0.582$) and Chad, Equatorial Guinea, Burundi, the Faroe Islands, Bonaire Sint Eustatius and Saba, and the Falkland Islands ($0.521$), exhibits moderate exposure. 
The geographic distribution therefore suggests that elevated manufacturer concentration is particularly associated with portfolios in which vaccine access is distributed across a comparatively narrow observed manufacturer base.

The pattern differs substantially from the supplier-concentration exposure identified in the preceding scenario. 
Supplier exposure is relatively widespread across countries, whereas high manufacturer exposure is more localised.
Countries with diversified manufacturer portfolios can therefore remain exposed to concentrated upstream ingredient supply, while countries with lower supplier exposure may still depend on a comparatively narrow manufacturer base. 
The two measures consequently reveal distinct pathways through which structural concentration reaches national vaccine portfolios.

Overall, this scenario shows that diversification at one stage of the vaccine supply chain does not necessarily imply diversification at another. 
By separating manufacturer-concentration exposure from supplier-concentration exposure, the multilayer analysis identifies where national vaccine portfolios depend on concentration at different positions within the supply structure.

\subsection{Geographic Concentration}
\label{sec:results-geographic-concentration}

The fifth scenario evaluates geographic concentration across the supplier ($L_S$), manufacturer ($L_M$), and manufacturing-site ($L_T$) layers, examining how the physical capability represented in the observed vaccine supply network is distributed across countries and regions. 
Unlike the preceding scenarios, which trace structural concentration through particular dependency pathways, this scenario focuses directly on the spatial distribution of the three production-related layers. 
Geographic concentration is measured using $G_X$ for each layer and summarised by the aggregate index $G$.

\subsubsection{Layer-Specific Concentration}
\label{sec:layer-geographic-concentration}

\begin{figure}[H]
    \centering
    \includegraphics[width=\textwidth]{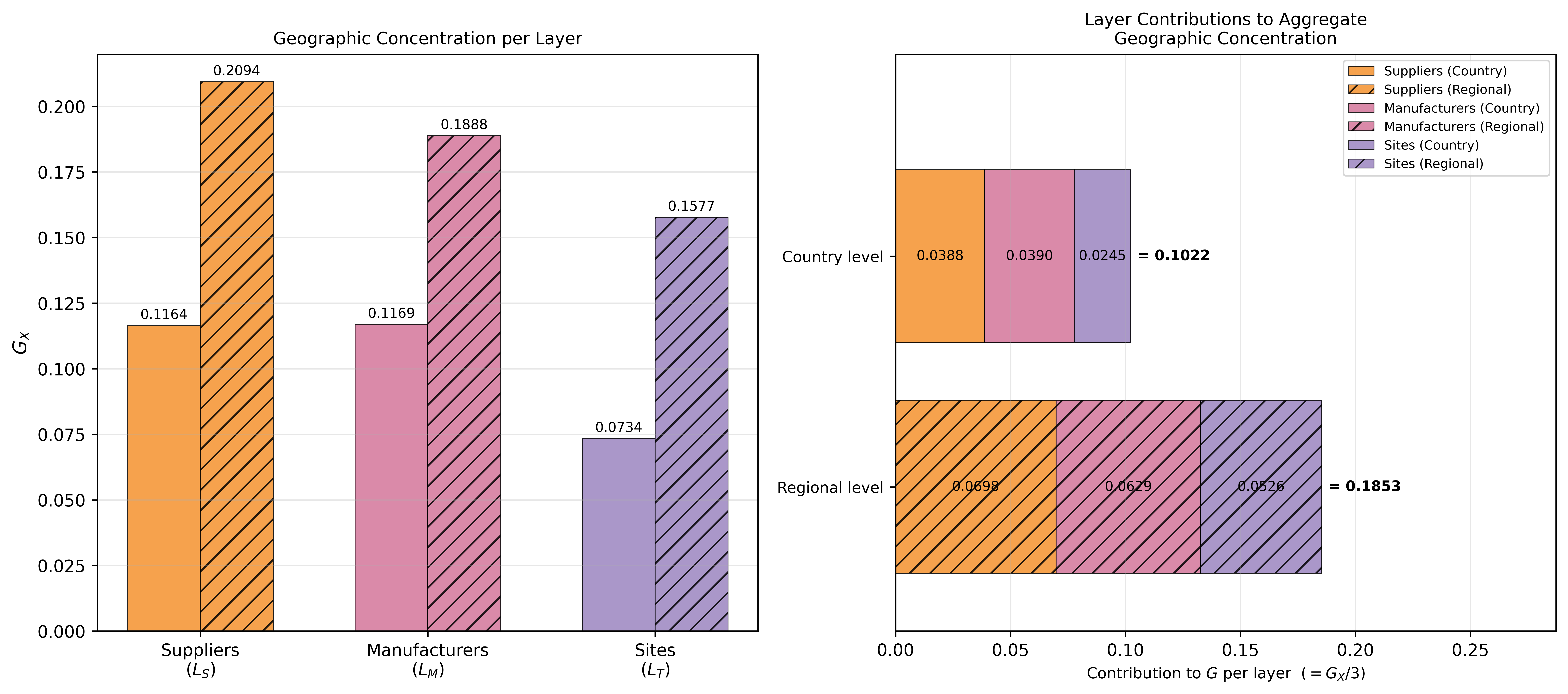}
    \caption{Geographic concentration across the supplier ($L_S$), manufacturer ($L_M$), and manufacturing-site ($L_T$) layers. 
    \textit{Left}: geographic concentration, $G_X$, at country and regional levels. 
    \textit{Right}: contribution of each layer to aggregate geographic concentration at the two spatial scales.}
    \label{fig:geographic-concentration-summary}
\end{figure}

\autoref{fig:geographic-concentration-summary} compares geographic concentration across the three layers and at two spatial scales: country level and regional level. 
At the country level, the manufacturer layer has the highest concentration ($G_M=0.1169$), followed by suppliers ($G_S=0.1164$), while manufacturing sites are more dispersed ($G_T=0.0734$).

Concentration is higher when the analysis moves from countries to regions.
Because merging countries into regions can only raise a Herfindahl index, the increase itself is expected, and its size and the regions involved are the informative part.
Regional concentration reaches $0.2094$ for suppliers, $0.1888$ for manufacturers, and $0.1577$ for manufacturing sites. 
The corresponding aggregate concentration increases from $G=0.1022$ at the country level to $0.1853$ at the regional level. 
Thus, entities that appear distributed across individual countries remain clustered within a smaller number of world regions, and \autoref{sec:regional-distribution} shows which regions these are.

\subsubsection{Regional Distribution}
\label{sec:regional-distribution}

\begin{figure}[H]
    \centering
    \includegraphics[width=0.85\textwidth]{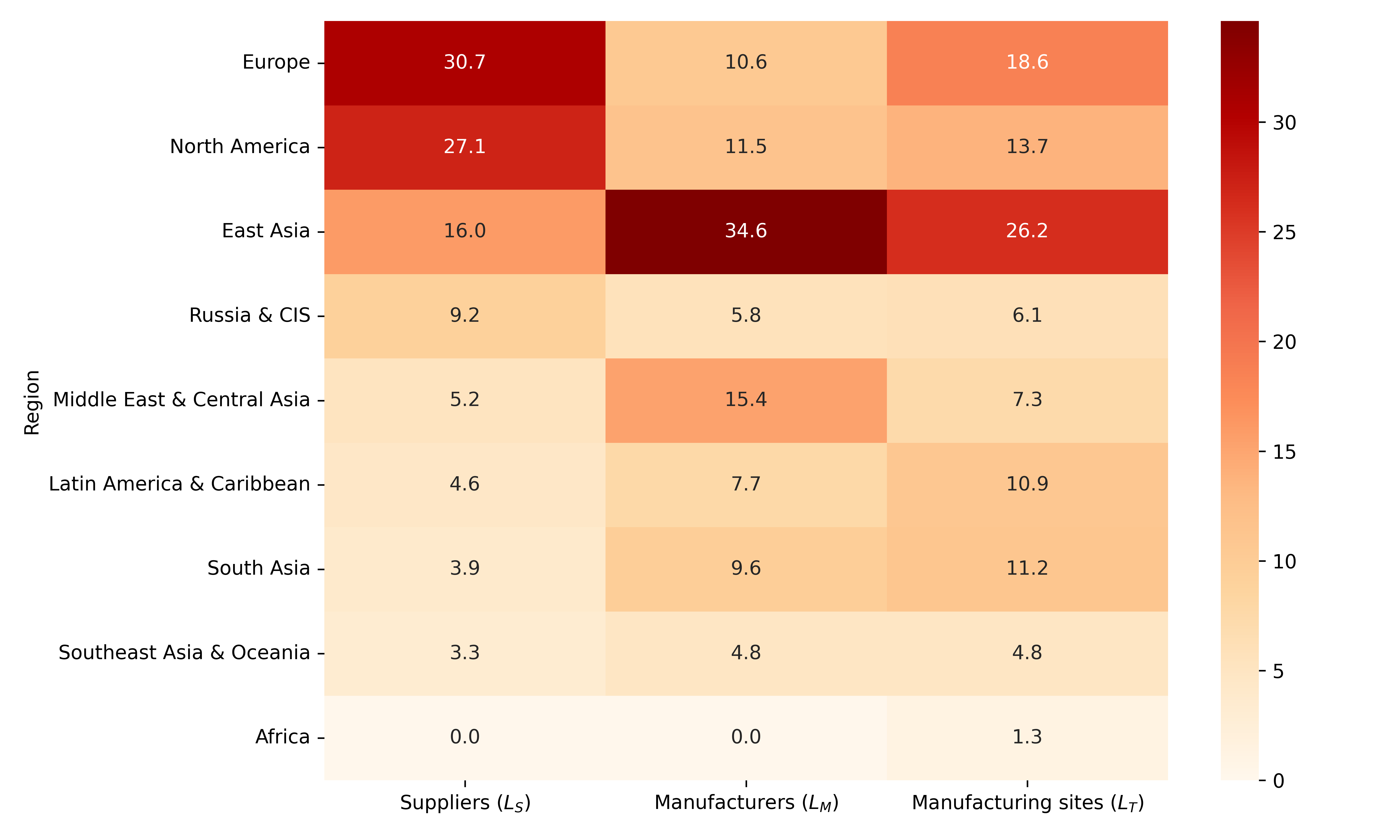}
    \caption{Regional distribution of observed node shares (\%) across the supplier ($L_S$), manufacturer ($L_M$), and manufacturing-site ($L_T$) layers. 
    Values represent each region's percentage share of the corresponding layer.}
    \label{fig:regional-distribution}
\end{figure}

The regional distribution in \autoref{fig:regional-distribution} shows that this concentration is organised differently across the three layers. 
Europe and North America contain the largest shares of observed suppliers, accounting for $30.7\%$ and $27.1\%$, respectively. 
Manufacturing is instead concentrated most strongly in East Asia, which contains $34.6\%$ of manufacturers and $26.2\%$ of manufacturing sites. 
Europe remains important for manufacturing sites ($18.6\%$), while North America accounts for $11.5\%$ of manufacturers and $13.7\%$ of sites.

The pattern indicates a degree of geographic specialisation across supply-chain functions. 
The observed supplier base is weighted towards Europe and North America, whereas vaccine manufacturing is more strongly concentrated in East Asia. 
Other regions hold smaller shares, with two qualifications.
The Middle East and Central Asia holds the second-largest share of manufacturers ($15.4\%$), mostly in Iran, and South Asia and Latin America \& the Caribbean each hold more than a tenth of manufacturing sites ($11.2\%$ and $10.9\%$). 
Africa, in particular, contains no suppliers or manufacturers identified in the constructed network and $1.3\%$ of manufacturing sites. 
Given the limitations of the underlying data, these values should be interpreted as the geographic structure captured by the observed network rather than as evidence of the complete absence of vaccine-related capacity in these regions.

\subsubsection{Country-Level Concentration}
\label{sec:country-distribution}

\begin{figure}[H]
    \centering
    \includegraphics[width=0.85\textwidth]{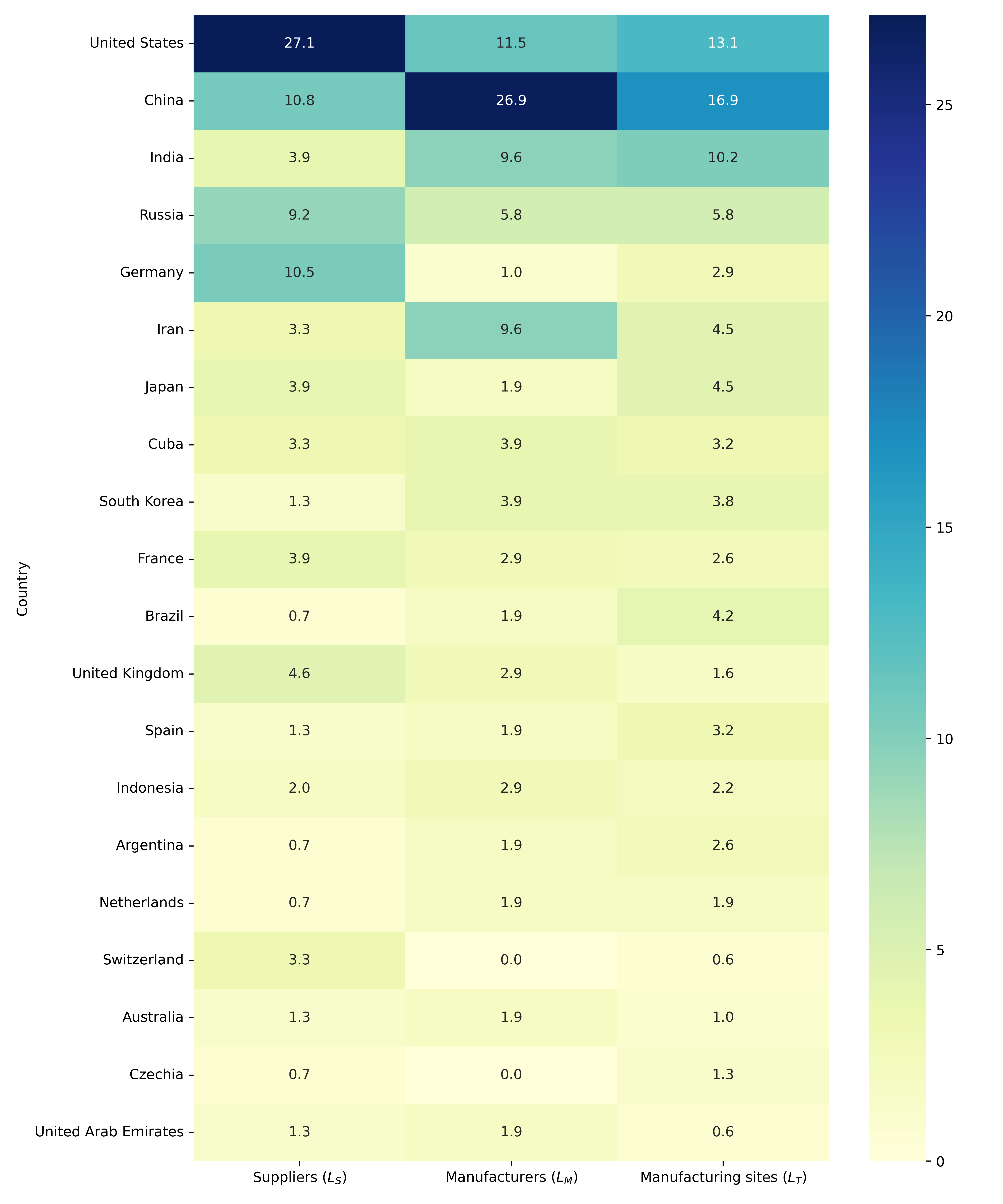}
    \caption{Country-level distribution of observed node shares (\%) across the supplier ($L_S$), manufacturer ($L_M$), and manufacturing-site ($L_T$) layers.
    Countries with the largest observed shares across the three layers are shown.}
    \label{fig:country-distribution}
\end{figure}

Country-level distributions further reveal that different countries dominate different layers (\autoref{fig:country-distribution}). 
The United States has the largest observed supplier share ($27.1\%$), while China has the largest manufacturer share ($26.9\%$) and manufacturing-site share ($16.9\%$).
India also has a substantial manufacturing presence, accounting for $9.6\%$ of manufacturers and $10.2\%$ of sites. 
Russia contributes $9.2\%$ of suppliers, while Germany accounts for $10.5\%$ of the observed supplier base and, through BioNTech's half of the joint Pfizer-BioNTech manufacturer, 1.0\% of manufacturers. 

Taken together, the three levels of analysis reveal a geographically uneven supply structure that is not captured by a single concentration value.
Production-related entities are distributed across many countries, but they remain concentrated within a smaller set of regions, with particular countries occupying dominant positions in different layers. 
Geographic concentration is therefore layer-specific as well as scale-dependent. 
Diversification observed within one layer or across countries does not necessarily extend to other layers or to the regional level.

\subsection{System-Level Integration}
\label{sec:system-results}

The preceding subsections examined five scenarios that capture different forms of structural vulnerability within the multilayer vaccine supply chain. We now bring these results together at the system level. 
Two complementary measures are considered: interlayer connectivity, which characterises how strongly the different layers are connected, and the composite structural vulnerability index, which integrates the five scenario-specific measures into a single system-level
assessment.

\begin{figure}[t]
    \centering
    \includegraphics[width=0.90\textwidth]{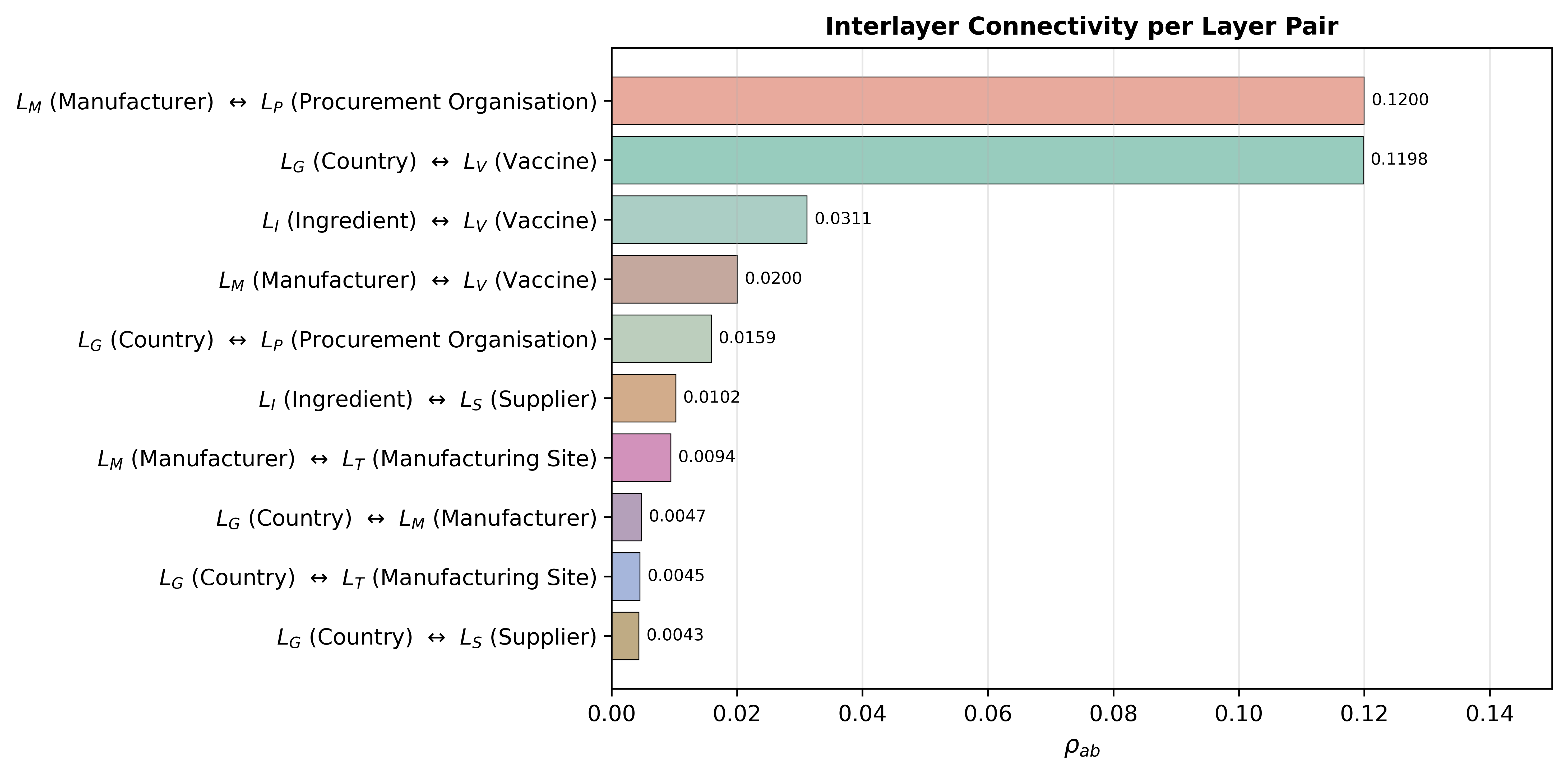}
    \caption{Interlayer connectivity $\rho_{ab}$ between connected layer pairs.
    Connectivity is measured as the density of observed interlayer relationships relative to the maximum possible number of relationships between the corresponding layers.}
    \label{fig:interlayer-connectivity}
\end{figure}

\paragraph{Interlayer Connectivity}
\autoref{fig:interlayer-connectivity} shows the interlayer connectivity $\rho_{ab}$ between each pair of connected layers. 
The results reveal a highly uneven connectivity structure. 
The manufacturer--procurement organisation interface has the highest connectivity ($\rho_{MP}=0.1200$), closely followed by the country--vaccine interface ($\rho_{GV}=0.1198$). 
These two interfaces are more densely connected than the remainder of the network.

Connectivity falls sharply beyond these two interfaces. 
The ingredient--vaccine interface has the next highest value ($0.0311$), followed by manufacturer--vaccine ($0.0200$), country--procurement organisation ($0.0159$), ingredient--supplier ($0.0102$), and manufacturer--manufacturing site ($0.0094$). 
Direct geographic relationships linking countries to manufacturers, manufacturing sites, and suppliers are the sparsest, with connectivity values below $0.005$.

The resulting pattern shows that connectivity is not distributed uniformly across the multilayer structure. 
In particular, dense connectivity occurs at the manufacturer--procurement interface and between vaccines and destination countries, whereas the upstream ingredient--supplier interface is relatively sparse.

\begin{figure}[t]
    \centering
    \includegraphics[width=0.90\textwidth]{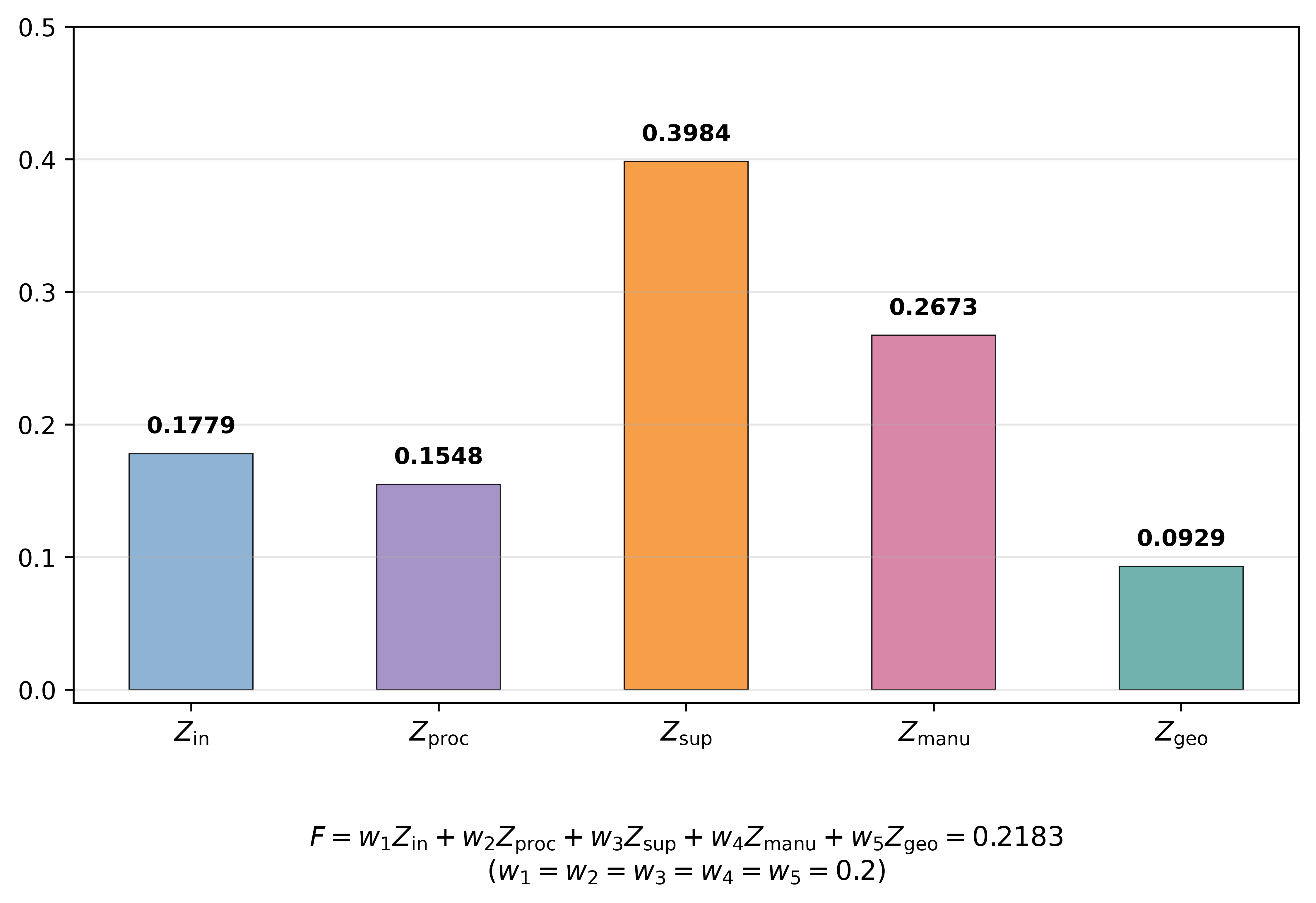}
    \caption{Composite structural vulnerability index $F$ and its five components under equal weighting: input criticality ($Z_{\mathrm{in}}$), procurement concentration ($Z_{\mathrm{proc}}$), supplier-concentration exposure ($Z_{\mathrm{sup}}$), manufacturer-concentration exposure ($Z_{\mathrm{manu}}$), and geographic concentration ($Z_{\mathrm{geo}}$).}
    \label{fig:structural-vulnerability-index}
\end{figure}

\paragraph{Composite Structural Vulnerability Index}
The five scenarios are subsequently integrated through the composite structural vulnerability index. 
\autoref{fig:structural-vulnerability-index} shows the five system-level components under equal weighting ($w_1=w_2=w_3=w_4=w_5=0.2$). 
The resulting index is \(F = 0.2183\).

The decomposition shows substantial variation across the five scenarios.
Supplier-concentration exposure is the largest component ($Z_{\mathrm{sup}}=0.3984$), followed by manufacturer-concentration exposure ($Z_{\mathrm{manu}}=0.2673$). 
Input criticality ($Z_{\mathrm{in}}=0.1779$) and procurement concentration ($Z_{\mathrm{proc}}=0.1548$) make smaller but still substantial contributions, while geographic concentration is the lowest component ($Z_{\mathrm{geo}}=0.0929$).

The components are not on identical scales, however.
$Z_{\mathrm{in}}$ and $Z_{\mathrm{proc}}$ average min--max normalised scores, $Z_{\mathrm{sup}}$ and $Z_{\mathrm{manu}}$ average raw exposures, and $Z_{\mathrm{geo}}$ is rescaled against its feasible minimum (\autoref{sec:system-level}).
Their order therefore partly reflects these choices and should not be read as a ranking of the underlying vulnerabilities.
To see how far $F$ depends on any one component, we recompute it with each component left out in turn and equal weights over the remaining four.
$F$ then ranges from 0.1732, when supplier-concentration exposure is left out, to 0.2496, when geographic concentration is left out.
No single component determines the composite, although supplier-concentration exposure has the largest influence on it, consistent with supplier scarcity entering $F$ through both $Z_{\mathrm{in}}$ and $Z_{\mathrm{sup}}$ (\autoref{sec:system-level}).

\paragraph{System-Level Interpretation}
Considering the two measures together, the most densely connected interfaces are manufacturer--procurement organisation and vaccine--country, whereas the ingredient--supplier interface, which carries the supplier-concentration pathway, is relatively sparse ($\rho_{IS}=0.0102$).
This contrast should be read with care.
Interlayer connectivity depends on the sizes of the layers it connects, and a sparse ingredient--supplier interface means, almost by definition, that inputs have few suppliers each.

What it shows is that density alone is not a guide to structural vulnerability.
Dense connectivity may reflect extensive interaction or diversification between two layers, whereas a sparse interface can still pass on substantial exposure when many portfolios depend on a concentrated set of upstream relationships.

\subsection{Comparison with Conventional Indicators}
\label{sec:indicator-comparison}

The preceding results rest on pathway measures.
We now ask whether a conventional firm-level indicator would have given the same picture of national exposure.
Diversification in vaccine supply is commonly measured by the number of manufacturers behind a country's vaccines \citep{ga2019gavi, bown2022covid, mukherjee2023expanding}.
If this count captured upstream exposure, countries with more manufacturers would have lower supplier-concentration exposure, and the two would be strongly negatively correlated.
We test this across the 219 countries for which both exposure measures can be evaluated, comparing $E_{\mathrm{sup}}$ with three counts: the manufacturers behind a country's portfolio, the suppliers linked to those manufacturers in the firm-to-firm projection, and the vaccines in the portfolio.
Many countries use identical portfolios and therefore have identical values on every measure.
Because these are not independent observations, we repeat the comparison over the 93 distinct portfolios, counting each once, and treat this as the main result.

We measure agreement with Spearman's rank correlation, $\rho$, which compares the order in which two measures rank countries rather than their values.
It requires only that the relationship be monotonic, not linear, which suits a comparison between integer counts and exposure scores on a different scale, and tied values receive their average rank.
Each correlation is tested with a two-sided permutation test.
The values of one measure are shuffled 10,000 times, and the $p$-value is the share of shuffles that give a correlation at least as strong as the one observed.
To read the correlations, we use the bands commonly applied to correlation coefficients, in which a magnitude of 0.7 or more indicates a strong relationship and one between 0.4 and 0.7 a moderate one \citep{schober2018correlation}.
Because the counts measure diversification and $E_{\mathrm{sup}}$ measures exposure, agreement appears as a negative correlation.
A value of $-0.7$ or below indicates high agreement, and one between $-0.7$ and $-0.4$ partial agreement.
At $|\rho|=0.7$ the two rankings share about half of their variation ($\rho^2\approx0.49$), so a count at this level would largely reproduce the ranking by exposure.
Below $|\rho|=0.4$, they share less than a sixth, and the count would say little about exposure.
We fixed these thresholds before computing the correlations, so that the reading could not be chosen to suit the results.

\autoref{tab:indicator-comparison} reports the results.
Each row pairs one firm-level count with one pathway measure, and the columns give $\rho$ and its $p$-value, first across all countries and then across distinct portfolios.
The first three rows compare the counts with supplier-concentration exposure.
The last row compares manufacturer count with manufacturer-concentration exposure and serves as a reference where the two are built on the same relation between manufacturers and vaccines and should agree.

None of the counts reproduces supplier-concentration exposure.
Across distinct portfolios, the correlation with $E_{\mathrm{sup}}$ is 0.011 for manufacturer count, $-0.172$ for supplier count and 0.066 for portfolio size, and none is distinguishable from zero ($p\geq0.096$).
Across all countries the correlations are 0.278, 0.089 and 0.302.
Those for manufacturer count and portfolio size are distinguishable from zero ($p<0.001$) but positive, and they fall to near zero once each portfolio is counted once, which suggests that they arise from the many countries that share the same portfolios.
No correlation reaches even partial agreement, and in neither sample do more manufacturers coincide with lower exposure.
The reference row, by contrast, shows high agreement ($-0.969$ and $-0.975$, both $p<0.001$).
The manufacturer count is therefore a good measure of concentration among manufacturers, but not of concentration further upstream, which is reached only through the product layer.

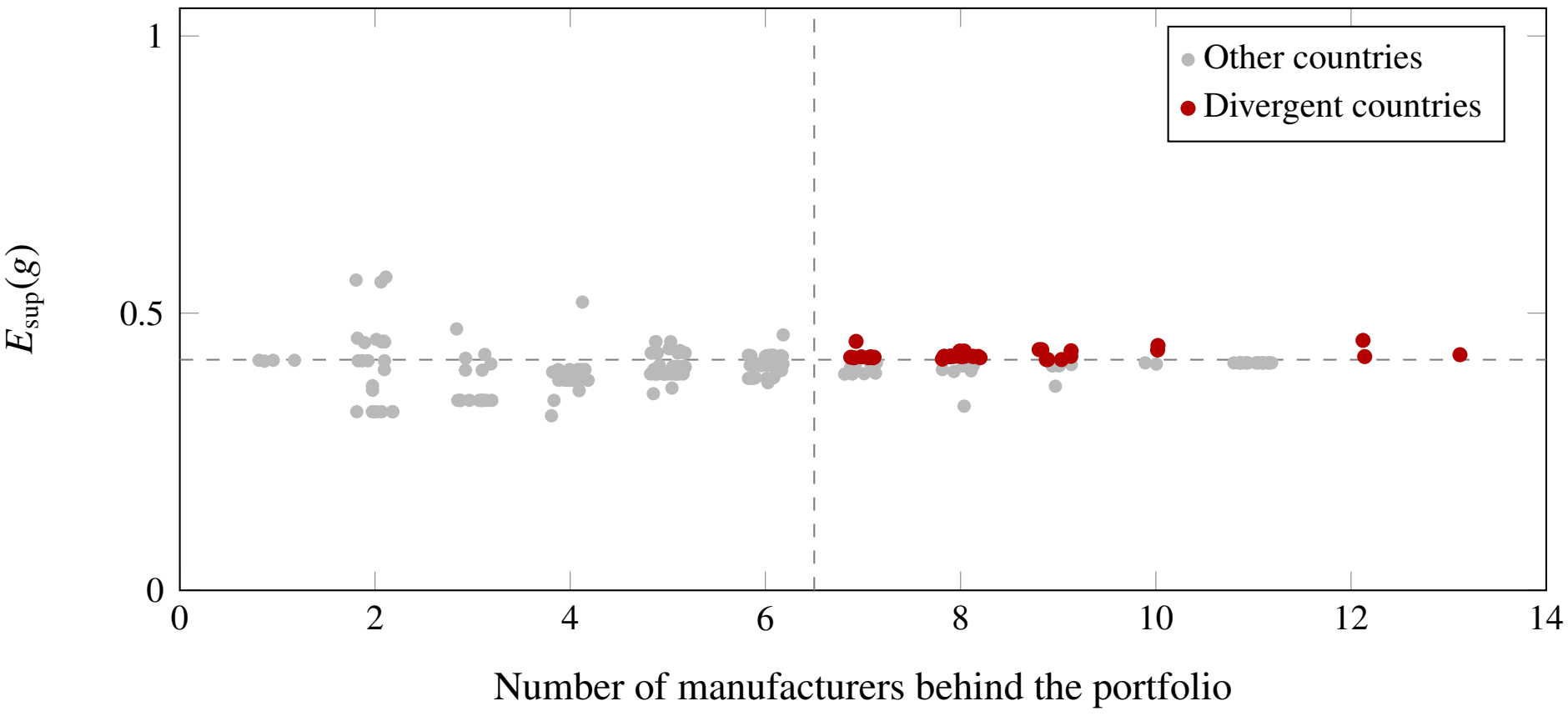
\begin{figure}[htbp]
    \centering
    \begin{tikzpicture}
\begin{axis}[width=0.78\textwidth, height=6.2cm,
  xlabel={Number of manufacturers behind the portfolio}, ylabel={$E_{\mathrm{sup}}(g)$},
  xmin=0, xmax=14, ymin=0, ymax=1.05, legend pos=north east, legend cell align=left,
  legend style={font=\footnotesize}, tick label style={font=\footnotesize}, label style={font=\small}]
\addplot[only marks, mark=*, mark size=1.3pt, gray!55] coordinates {
    (10.920,0.4103) (5.870,0.3823) (6.136,0.3965) (5.090,0.3904) (4.091,0.3602) (3.949,0.3789)
    (6.872,0.4019) (7.931,0.3947) (9.891,0.4103) (6.013,0.3823) (5.179,0.4029) (10.941,0.4103)
    (6.092,0.4232) (3.125,0.4256) (6.026,0.4232) (5.999,0.4219) (3.882,0.3789) (6.180,0.4079)
    (6.883,0.4019) (2.097,0.4142) (5.826,0.3823) (6.174,0.4219) (3.820,0.3939) (6.101,0.4061)
    (5.177,0.4281) (2.061,0.5562) (6.160,0.4232) (6.018,0.4079) (3.987,0.3789) (3.834,0.3427)
    (2.111,0.5650) (7.121,0.4074) (6.812,0.3901) (4.858,0.3983) (5.887,0.3831) (5.122,0.3904)
    (6.922,0.4019) (1.820,0.4548) (5.157,0.3904) (2.926,0.3972) (6.151,0.4061) (10.879,0.4103)
    (5.900,0.4079) (6.054,0.4241) (5.954,0.4054) (10.868,0.4103) (6.077,0.4241) (4.877,0.3904)
    (1.806,0.5597) (5.119,0.4029) (1.874,0.4142) (2.011,0.3222) (5.056,0.3904) (4.823,0.3904)
    (2.070,0.4481) (3.187,0.4083) (4.834,0.4281) (5.825,0.4241) (3.808,0.3149) (4.183,0.3789)
    (5.862,0.4061) (6.026,0.3745) (4.962,0.3904) (4.151,0.3983) (8.023,0.4048) (1.893,0.4469)
    (6.891,0.3902) (2.087,0.4498) (8.127,0.4048) (5.978,0.4061) (7.813,0.3982) (11.101,0.4103)
    (4.897,0.3904) (1.929,0.4142) (6.039,0.4061) (7.074,0.4106) (4.969,0.3904) (11.033,0.4103)
    (5.124,0.4326) (2.183,0.3222) (4.073,0.3789) (11.169,0.4103) (2.096,0.3981) (8.043,0.4095)
    (11.028,0.4103) (4.893,0.4281) (1.973,0.3222) (11.152,0.4103) (4.875,0.4485) (2.014,0.4525)
    (4.830,0.4281) (3.926,0.3939) (2.177,0.3222) (6.062,0.4061) (4.112,0.3983) (4.901,0.3983)
    (9.010,0.4048) (4.125,0.5200) (6.085,0.3837) (5.889,0.3837) (1.813,0.3222) (10.925,0.4103)
    (5.104,0.4281) (4.077,0.3983) (5.851,0.4232) (2.067,0.3222) (8.938,0.4048) (5.955,0.4096)
    (10.005,0.4081) (3.994,0.3983) (3.098,0.3972) (0.957,0.4150) (9.001,0.4053) (5.151,0.4039)
    (4.983,0.3904) (1.828,0.4142) (10.800,0.4103) (11.108,0.4103) (11.099,0.4103) (4.111,0.3789)
    (3.104,0.3427) (8.948,0.4053) (6.093,0.4079) (3.097,0.3427) (10.855,0.4103) (6.045,0.4061)
    (1.975,0.3610) (2.967,0.3427) (4.016,0.3789) (5.844,0.4061) (4.852,0.3547) (3.143,0.3427)
    (1.974,0.3691) (3.068,0.3427) (4.102,0.3789) (4.864,0.3904) (5.175,0.4281) (5.896,0.3837)
    (5.042,0.3649) (3.877,0.3983) (6.182,0.4608) (4.957,0.3904) (9.135,0.4073) (2.848,0.3427)
    (11.159,0.4103) (2.099,0.4481) (3.846,0.3939) (5.995,0.4061) (7.127,0.3918) (11.090,0.4103)
    (4.913,0.4055) (7.138,0.4106) (4.879,0.4485) (10.864,0.4103) (8.142,0.4106) (7.011,0.3908)
    (2.836,0.4715) (5.090,0.4039) (3.197,0.3427) (0.812,0.4150) (3.095,0.3427) (6.014,0.4232)
    (11.186,0.4103) (2.928,0.4187) (8.036,0.3322) (1.175,0.4150) (2.876,0.3427) (11.055,0.4103)
    (5.083,0.3904) (5.029,0.4485) (5.052,0.4039) (8.971,0.3682) (2.872,0.3427) (5.013,0.4357)
    (8.107,0.3960) (5.026,0.3904) (0.869,0.4135) (10.938,0.4103) (4.869,0.4281) (6.164,0.3965)
};
\addplot[only marks, mark=*, mark size=1.5pt, red!70!black] coordinates {
    (7.931,0.4220) (10.018,0.4335) (8.037,0.4317) (7.889,0.4220) (8.199,0.4196) (6.874,0.4205)
    (7.991,0.4317) (7.835,0.4220) (6.909,0.4196) (7.829,0.4220) (8.037,0.4220) (9.132,0.4322)
    (7.911,0.4220) (6.929,0.4491) (8.804,0.4342) (9.129,0.4222) (8.009,0.4220) (7.813,0.4171)
    (10.022,0.4417) (13.116,0.4250) (7.889,0.4220) (8.831,0.4342) (7.113,0.4205) (8.013,0.4220)
    (8.000,0.4220) (7.893,0.4220) (7.075,0.4213) (9.034,0.4163) (8.893,0.4163) (7.896,0.4220)
    (12.140,0.4217) (8.123,0.4220) (12.123,0.4509) (8.878,0.4163) (8.181,0.4220) (8.133,0.4220)
    (6.984,0.4212) (7.102,0.4196) (7.056,0.4196)
};
\addplot[dashed, gray, forget plot] coordinates {(6.5,0) (6.5,1.05)};
\addplot[dashed, gray, forget plot, domain=0:14] {0.416};
\legend{Other countries, Divergent countries}
\end{axis}
\end{tikzpicture}
    \caption{Manufacturer count and supplier-concentration exposure, $E_{\mathrm{sup}}(g)$, across countries. Dashed lines mark the top-third cut-offs, and divergent countries (red) lie in the top third on both. Manufacturer counts are jittered horizontally by up to $\pm0.2$ so that tied countries remain visible.}
    \label{fig:indicator-comparison}
\end{figure}

\autoref{fig:indicator-comparison} shows where manufacturer count and supplier-concentration exposure disagree.
We call a country divergent if it is in the top third by manufacturer count, and so looks diversified, and also in the top third by supplier-concentration exposure.
Of the countries in the top third by manufacturer count, those with seven or more manufacturers, 39 (45.9\%) are divergent.
If the two rankings were unrelated, we would expect 34.2\%, the share of all countries in the top third by exposure, which ties make slightly larger than one third.
Portugal, for example, draws on 12 manufacturers but has $E_{\mathrm{sup}}=0.451$, and Indonesia draws on 10 with $E_{\mathrm{sup}}=0.442$.
By the firm-level count these portfolios are among the most diversified, yet their vaccines rely, on average, on ingredients with few observed suppliers.
The divergence is confined to moderately high exposure, however.
The divergent countries have $E_{\mathrm{sup}}$ between 0.416, the top-third cut-off, and 0.451, whereas the five most exposed countries, with values up to 0.565, draw on only 2 to 4 manufacturers, so the count would also mark them as poorly diversified.
The count therefore does not miss the most exposed portfolios.
What it cannot do is separate, among portfolios that look diversified, those whose upstream supply is diversified from those whose upstream supply is concentrated.

A possible alternative explanation is incomplete data.
Supplier-concentration exposure correlates at $-0.582$ with the share of a portfolio's ingredients that have an identified supplier, so countries with less complete supplier data tend to score higher.
If the observed divergence were primarily driven by missing data, it would be expected to diminish among countries with more complete supplier information. 
However, the divergence persists among the 80 countries with supplier data covering at least 90\% of their ingredients, where the correlation between manufacturer count and $E_{\mathrm{sup}}$ is 0.551 ($p<0.001$).
Where the data are good, countries with more manufacturers are more exposed upstream, not less.
The manufacturer count is therefore an unreliable proxy for upstream exposure. 
Countries that look more diversified by this count are no less exposed upstream.

\begin{table}[htbp]
\centering
\small
\caption{Spearman rank correlations between firm-level diversification counts and the pathway measures across countries. Permutation $p$-values from 10,000 permutations. All countries: $n=219$; distinct portfolios: $n=93$.}
\label{tab:indicator-comparison}
\begin{tabular}{@{}lcccc@{}}
\toprule
& \multicolumn{2}{c}{All countries} & \multicolumn{2}{c}{Distinct portfolios} \\
\cmidrule(lr){2-3}\cmidrule(l){4-5}
& $\rho$ & $p$ & $\rho$ & $p$ \\
\midrule
Manufacturer count vs $E_{\mathrm{sup}}$ & $0.278$ & $<0.001$ & $0.011$ & 0.912 \\
Supplier count vs $E_{\mathrm{sup}}$ & $0.089$ & 0.194 & $-0.172$ & 0.096 \\
Portfolio size vs $E_{\mathrm{sup}}$ & $0.302$ & $<0.001$ & $0.066$ & 0.527 \\
Manufacturer count vs $E_{\mathrm{manu}}$ & $-0.969$ & $<0.001$ & $-0.975$ & $<0.001$ \\
\bottomrule
\end{tabular}
\end{table}

\section{Discussion}
\label{sec:discussion}

In this section, we return to the research question, consider how the framework transfers to other supply networks, and explain the implications and limitations of the study.

\subsection{Main Findings}
Our main finding is that firm-centric analysis is incomplete as a basis for this assessment and can be misleading.
Three main results support this. 

First, the networks of \autoref{sec:toy} show by construction that the firm layer alone does not fully determine structural vulnerability.
Networks A and B have the same firm-to-firm projection, so any measure computed on firms alone gives them the same score.
In network B, however, a sole-sourced input enters the products of both manufacturers and the suppliers of another input share a country, and supplier-concentration exposure rises in every country.
The construction does not show how often such cases occur, but shows that they can occur without leaving any trace in the firm layer.

Second, the number of manufacturers behind a country's vaccines, a common indicator of diversification, is unrelated to supplier-concentration exposure across distinct portfolios, and countries that draw on more manufacturers are not less exposed upstream.
Countries in the top third by manufacturer count fall in the top third by exposure somewhat more often than chance would suggest, although most of them lie just above the cut-off.
Because exposure partly reflects how completely supplier relations are observed, we repeated the comparison for countries with high supplier coverage, where more manufacturers coincided with greater exposure.
The count is therefore an unreliable proxy for upstream exposure, and an assessment based on it would not show where upstream concentration lies.

Third, in the vaccine case, no source records which supplier delivers which ingredient to which manufacturer (\autoref{sec:data-gap}). 
An analysis restricted to firms would have no upstream structure to work with, whereas the product layer links vaccines to ingredients and ingredients to their suppliers, so upstream dependency can still be traced.

The case also shows that the layers reveal different forms of vulnerability.
Input criticality is highest where broad use across vaccines coincides with few, geographically concentrated suppliers, which singles out the specialised adjuvant CpG~1018 alongside common formulation ingredients whose few observed suppliers partly reflect data coverage.
Supplier- and manufacturer-concentration exposure produce different geographic patterns, so a country can draw on many manufacturers while depending on a narrow supplier base upstream.
At the regional level, observed suppliers are weighted towards Europe and North America and manufacturers towards East Asia.
At the system level, connectivity is densest at the downstream interfaces ($\rho_{MP}=0.1200$ and $\rho_{GV}=0.1198$), whereas the sparse ingredient--supplier interface ($\rho_{IS}=0.0102$) carries the component with the largest influence on the composite index, so the most densely connected parts of the network are not where structural vulnerability is greatest. 

\subsection{Application to Other Sectors}

Whilst the vaccine case represents one configuration of the framework, in other sectors the core layer types would likely stay the same, while the layer design rule of \autoref{sec:layer-rule} could help determine extension layers.
\autoref{tab:sector-configurations} presents two illustrative configurations for the semiconductor and lithium-ion battery sectors alongside the vaccine supply chain case.
We have not built or analysed these networks, and the table shows how the rule would be applied rather than the result of applying it to data.

\begin{table}[htbp]
\centering
\small
\caption{Illustrative layer configurations obtained by applying the layer design rule of \autoref{sec:layer-rule}. The vaccine column is the configuration used in this study, and the other two are conceptual and have not been built from data.}
\label{tab:sector-configurations}
\begin{tabularx}{\textwidth}{@{}>{\raggedright\arraybackslash}p{2.3cm}>{\raggedright\arraybackslash}X>{\raggedright\arraybackslash}X>{\raggedright\arraybackslash}X@{}}
\toprule
\textbf{Layer type} & \textbf{Vaccines (this study)} & \textbf{Semiconductors (illustrative)} & \textbf{Lithium-ion batteries (illustrative)} \\
\midrule
Product & Vaccine; ingredient & Chip; wafer; speciality chemical and gas & Battery cell; electrode material; refined mineral \\
Firm & Supplier; manufacturer; procurement organisation & Materials supplier; chip designer; foundry; equipment supplier & Mining company; refiner; cell manufacturer; vehicle manufacturer \\
Location & Country & Country or region & Country or region \\
Extension & Manufacturing site (facility) & Fabrication plant; assembly and test facility (facility) & Mine; refinery (facility) \\
Attribute, not layer & Procurement organisation type; ingredient category & Process technology & Cell chemistry \\
\bottomrule
\end{tabularx}
\end{table}

In semiconductors, the rule splits the firm type into more roles than in vaccines.
A chip designer without its own production and a foundry both belong to the firm type, but the designer contracts manufacturing from the foundry while the foundry operates fabrication plants, so each forms a layer.
Equipment suppliers enter a relation that no other firm enters, since they provide tools to fabrication plants rather than inputs to products, and they would also form a layer.
Fabrication plants and assembly and test facilities form facility extension layers for the same reason as manufacturing sites in the vaccine case.
A firm headquartered in one country may rely on plants located in another.
Process technology, in contrast, changes which products a plant can make but not the relations it enters, so it is recorded as an attribute.
In lithium-ion batteries, the product layers would hold cells, electrode materials and refined minerals, the firm layers would separate mining companies, refiners, cell manufacturers and vehicle manufacturers, and mines and refineries would form facility layers.
Cell chemistry would be an attribute of the cell.

The measures transfer through their pathway templates.
Supplier-concentration exposure, for instance, follows the pathway from a location through the products used there to their inputs and the suppliers of those inputs.
In the battery case it would score how far the cells used in a country rely on refined materials with few suppliers.
Some measures require layers beyond the core.
For example, procurement concentration requires a channel layer, and the facility component of geographic concentration requires a facility layer.
An application without these layers computes the remaining measures, as \autoref{sec:geographic-concentration} notes for geographic concentration.

Each core layer also has its own data requirements.
The product layer needs composition data, that is, which inputs each product contains.
In the vaccine case these came from regulatory and product documents, and in other sectors they may come from bills of materials, technical specifications or regulatory filings.
The firm layer needs the identity and role of each organisation, the provision relations between firms and products, and any trade relations that can be observed.
The location layer needs the country or region of each firm and facility and the places in which products are used.
Of these, composition and provision relations are the ones most often missing from firm-centric datasets, and they are also the relations on which the upstream measures depend.

\subsection{Managerial Implications}
\label{sec:discussion-implications}

For operations managers and supply chain planners, the first implication of our work concerns the assessment of redundancy and diversification in supply networks in relation to vulnerability.
Indicators that count suppliers, manufacturers or producing countries indicate diversification within one layer but can miss concentration in another important layer.
A manufacturer that dual-sources a component should therefore ask whether the two suppliers share an input or a region, which requires mapping the products beneath the suppliers as well as the suppliers themselves.
Where sub-tier transactions are confidential, this mapping can start from composition and provision data, which are more often documented than the transactions themselves.

Second, the measures point to different responses because they trace different pathways.
High input criticality calls for examining alternative or geographically diversified sources for widely shared inputs.
High supplier- or manufacturer-concentration exposure identifies the markets, in the vaccine case national portfolios, whose supply rests on a narrow supplier or manufacturer base.
Procurement concentration identifies channels whose downstream reach is large relative to their manufacturer base, such as the pooled procurement arrangements in the vaccine case.
These mitigation options and interventions should be considered separately, since reducing concentration along one pathway does not necessarily reduce vulnerability arising through another.

Third, the geographic scale of diversification is an important to consider. 
For example, in the vaccine case, observed suppliers are weighted towards Europe and North America and manufacturers towards East Asia. 
Adding production locations within an already dominant region may therefore improve diversification by country without improving it by region.
For planners deciding where to add capacity or qualify a second source, the relevant question is not only how many locations are involved but where they are.

For policy makers, the framework offers a way to assess the structural exposure of national or regional supply, for instance when designing pooled procurement or regional manufacturing programmes.
However, these findings do not imply that concentration should always be minimised.
Pooled procurement, specialised production and concentrated supplier relationships can bring benefits in scale, quality assurance, coordination and cost.
The purpose of the framework is instead to identify where such arrangements create dependencies that may warrant further assessment and mitigation planning against concentration risk.
Decisions about supplier qualification, capacity investment, procurement design or regional manufacturing would require additional information on costs, capacity, inventories, substitution, lead times and disruption probabilities, and the structural analysis indicates where that more detailed assessment may be most valuable.

\subsection{Limitations and Future Research}
\label{sec:discussion-limitations}

We note a number of limitations, each of which suggests a direction for future research.

First, the framework measures structural vulnerability rather than  disruption risk.
The proposed measures identify combinations of dependence, concentration and limited redundancy in the network structure, however do not readily incorporate production volumes, capacity utilisation, inventories, lead times, contractual arrangements, substitution costs or disruption probabilities.
A structurally concentrated relationship may therefore be operationally well protected, while a seemingly diversified relationship may still be vulnerable if alternative capacity cannot be mobilised when required.
Combining the structural framework with operational data would allow future research to move from identifying potential vulnerability towards estimating the consequences of specific disruptions.

Second, the results describe the observed multilayer network.
In particular, upstream supplier relationships are assembled from publicly available evidence and should not be interpreted as a complete representation of all qualified or commercially available suppliers.
A high concentration score therefore indicates concentration within the relationships captured by the dataset, rather than establishing that no alternative suppliers exist.
This distinction is particularly important for common formulation ingredients, for which commercial supply options may extend beyond those documented in vaccine-specific sources.
The measures are consequently most useful for identifying relationships that may require further assessment rather than for making definitive claims about supplier availability.

Third, the network represents dependency architecture rather than a fully transaction-resolved supply chain.
Product--ingredient, vaccine--manufacturer, procurement and country-use relationships can be represented directly, but ingredient-specific transactions between suppliers and individual vaccine manufacturers are not observable.
Some pathways therefore represent feasible structural dependencies inferred from the multilayer architecture rather than confirmed material flows between every pair of entities.
Where firm-to-firm transactions are missing, the product layer still carries the dependency. 
A manufacturer depends on the suppliers of an input through the input it uses, even when no transaction between them is recorded.
Access to transaction-level industrial data would allow these pathways to be resolved more precisely and would support the analysis of quantities, capacities and disruption propagation.
The construction of the use case under study involved data extraction from heterogeneous public sources (\autoref{sec:data-sources}).
Although the extracted network was validated, disclosure is uneven across organisations and jurisdictions, and commercially sensitive relationships may remain unreported.
Future versions of the dataset can be strengthened through additional regulatory sources, industry validation and confidential supply chain data where available.

Fourth, the framework is demonstrated on a single empirical case.
We chose vaccines as a demanding test, but features such as regulated inputs and pooled procurement are not shared by every sector, and the configurations in \autoref{tab:sector-configurations} remain conceptual.
Applying the framework to a variety of sectors with different layers would test whether the layer design rule and the pathway templates transfer as we expect.

Finally, the composite index $F$ is a relative measure. 
Several of its components are rescaled between the lowest and highest values found in the vaccine network itself (\autoref{sec:system-level}). 
This is appropriate for comparing ingredients, procurement organisations or countries within the network, but it means that a value such as $F=0.2183$ cannot be used against the $F$ of another sector, or of the vaccine network in a later year, because each network would be rescaled against its own extremes. 
Fixing the reference bounds in advance, independently of any one network, would allow such comparisons and is a direction for future work.

These limitations define the scope of the conclusions.
The results therefore do not establish the probability that a particular supplier, manufacturer or country will experience disruption.
They identify where dependencies are concentrated within the observed system and show that these dependencies take different forms across the five scenarios.
Extending the framework with further operational and temporal data would be a natural next step towards modelling how these structural vulnerabilities translate into disruption propagation and recovery.

\section{Conclusion}
\label{sec:conclusion}

This study asked how extending supply network analysis beyond the firm layer, using a multilayer representation in which products, firms and locations form the core layers, changes the assessment of structural vulnerability.
We have argued, and shown in three ways, that firm-centric analysis is incomplete as a basis for this assessment and can be misleading, because firms that appear diversified may share inputs or locations that a firm-to-firm network does not represent.

The study makes three contributions.
The first is a representation.
We represent a supply network as a multilayer network in which product, firm and location form the core layer types, together with a layer design rule under which a role or type becomes a layer when it brings its own relation types.
In the vaccine case, the rule separates suppliers, manufacturers and procurement organisations into layers of their own and makes manufacturing sites a facility extension layer, and it can be applied in the same way in other sectors.

The second is a measurement approach.
We define structural vulnerability measures as templates over dependency pathways that cross layers, covering input criticality, procurement concentration, supplier- and manufacturer-concentration exposure and geographic concentration, and recompose them through interlayer connectivity and a composite index.
Because the templates are stated over generic layer types, the same measures can be instantiated wherever the corresponding layers exist.

The third is a demonstration.
Two networks identical at the firm layer score differently on the measures that follow the product layer.
In an integrated dataset of the global COVID-19 vaccine supply chain, built from institutional sources and LLM-assisted extraction from public documents, critical inputs arise where broad use coincides with a small and concentrated supplier base, and supplier- and manufacturer-concentration exposure follow different patterns.
Supplier-concentration exposure has the largest influence on the composite measure, although the supplier interface is sparse, and the number of manufacturers behind a country's vaccines is an unreliable proxy for its upstream exposure.
Because supplier--manufacturer transactions are not observable, upstream dependency in the case can be traced only through the product layer.

The measures describe structural conditions in the observed network rather than the probability or consequences of disruption, and the framework has so far been applied to one sector.
Combining it with operational data, applying it to a second sector and developing a common normalisation for the composite index would show how far its conclusions extend.
For the assessment of structural vulnerability, the layers through which dependency runs need to be represented explicitly, and the firm layer alone is not enough.

\section*{Data Availability Statement}

The vaccine supply chain dataset generated in this study is openly available. 
The dataset, along with documentation and source code for its construction and analysis, can be accessed at {\color{blue} [https://github.com/gzheng0826/vaccine-multilayer-network]}. 
All data were collected from publicly accessible sources, and no proprietary or confidential information was used. 
This resource is released to support transparency, reproducibility, and further research on vaccine supply chain governance, risk management, and equitable access.

\section*{Acknowledgements}
The authors acknowledge funding provided through the UK–Southeast Asia Vaccine Manufacturing Research Hub.
The Hub is funded by the Department of Health and Social Care using UK International Development funding and is managed by EPSRC. 
The views expressed in this publication are those of the author(s) and not necessarily those of the Department of Health and Social Care.
{\small
	\bibliographystyle{chicago}
	\bibliography{reference.bib}
}


\onecolumn
\appendix
\section{The LLM-assisted multi-agent framework for Data Supplementation and Validation} \label{app:framework}

\subsection{LLM-Assisted Multi-Agent Data Extraction Framework}
\label{app:llm agent}

While the WHO Full Vaccine Product List\footnote{World Health Organization, Full Vaccine Product List (2025), \url{https://www.who.int/publications/m/item/full-vaccine-product-list}. \label{fn: who full vaccine list}} and the 2025 MI4A Public Vaccine Purchase Dataset\footnote{World Health Organization, 2025 MI4A Public Vaccine Purchase Dataset, \url{https://www.who.int/publications/m/item/2025-mi4a-public-vaccine-purchase-dataset}.\label{fn: who mi4a dataset}} provide authoritative information on vaccine products and procurement, they contain limited information on the upstream and midstream relationships required to construct the multilayer vaccine supply chain network. 
In particular, ingredient--supplier relationships, manufacturing sites, and procurement information are fragmented across heterogeneous public sources, including regulatory filings, corporate disclosures, and official announcements. 
Constructing the integrated multilayer network, therefore, requires these complementary data to be systematically collected, extracted, and harmonised.

Rather than relying on a single extraction process, we decompose the overall data construction task into three specialised subtasks:
\begin{enumerate}
    \item[1)] \textit{Manufacturing site identification}: identifying manufacturers' production facilities, their geographic locations, and the relationships between manufacturers and manufacturing sites.
    
    \item[2)] \textit{Ingredient and supplier extraction}: identifying vaccine ingredients, their associated suppliers, suppliers' headquarters locations, and the relationships linking these upstream entities.
    
    \item[3)] \textit{Procurement mapping}: identifying vaccine procurement organisations, their organisational types, headquarters locations, and their relationships with manufacturers.
\end{enumerate}
This task decomposition improves scalability and allows each component to focus on a well-defined information extraction problem while collectively supporting the construction of the integrated multilayer network.

\autoref{fig:llm-system} illustrates the proposed LLM-assisted multi-agent data extraction framework. 
The framework comprises four specialised agents: \texttt{SiteAgent}, \texttt{IngreAgent}, \texttt{ProcureAgent}, and \texttt{DedupAgent}, implemented with OpenAI large language models\footnote{OpenAI. ChatGPT: Large language model.\url{https://developers.openai.com/api/docs}. Used to assist with language editing and data extraction.\label{fn:chatgpt}}.
\texttt{IngreAgent} and \texttt{ProcureAgent}, whose extraction tasks are the most demanding, use \texttt{gpt-5-mini}, while \texttt{SiteAgent} and \texttt{DedupAgent} use \texttt{gpt-4o-mini}. 
The first three agents operate independently on the specialised subtasks described above, while the \texttt{DedupAgent} integrates and harmonises their outputs before the final network is constructed.

\renewcommand{\thefigure}{A\arabic{figure}}
\setcounter{figure}{0}
\begin{figure}[H]
    \centering
    \includegraphics[width=0.8\textwidth]{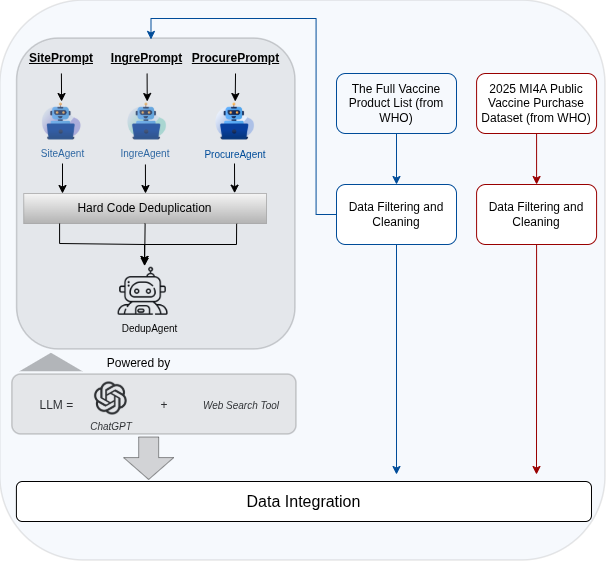}
    \caption{LLM-assisted multi-agent data extraction framework for constructing the integrated multilayer vaccine supply chain network.}
    \label{fig:llm-system}
\end{figure}

\texttt{SiteAgent} implements the manufacturing site identification task by extracting manufacturers' production facilities, their geographic locations, and the relationships linking manufacturers, vaccines, and manufacturing sites. 
Given the vaccine name and manufacturer as inputs through the \textit{SitePrompt}, the agent retrieves and structures the information required to populate the manufacturing-site layer of the multilayer network. 
An example of the \textit{SitePrompt} is provided in~\ref{appendix:prompt}.

\texttt{IngreAgent} implements the ingredient and supplier extraction task. 
Using the vaccine name and manufacturer as inputs through the \textit{IngrePrompt}, it identifies vaccine ingredients, their corresponding suppliers, suppliers' headquarters locations, and the relationships connecting these upstream entities. 
The extracted information populates the ingredient and supplier layers of the network.

\texttt{ProcureAgent} implements the procurement mapping task by identifying vaccine procurement organisations, classifying them by organisation type, from which each is recorded as a pooled or a national public procurement organisation, and extracting their headquarters locations. 
The resulting information establishes the downstream procurement relationships between manufacturers and procurement organisations within the multilayer network.

Following the execution of the three extraction agents, an initial hard-code deduplication stage removes syntactically identical entities and relationships generated from multiple information sources. 
This deterministic procedure applies exact string matching together with predefined normalisation rules to eliminate obvious duplicates. 
Although effective for standardising identical records, rule-based approaches cannot fully resolve semantic variation arising from inconsistent naming conventions, abbreviations, or alternative textual descriptions.

To address these limitations, the framework incorporates a dedicated \texttt{DedupAgent} responsible for semantic entity and relationship resolution. 
Unlike deterministic matching, semantic resolution exploits the contextual understanding of large language models to identify entities and relationships that describe the same underlying object despite lexical variation. 
For example, manufacturer names such as ``\texttt{Pfizer}'', ``\texttt{Pfizer Inc.}'', and ``\texttt{Pfizer-BioNTech}'' may refer to the same organisation in different contexts, while relationships expressed as ``\textit{manufactures}'', ``\textit{produces}'', or ``\textit{develops}'' may describe equivalent interactions within the supply chain.

Building on this capability, the \texttt{DedupAgent} performs semantic entity resolution and relationship consolidation across nodes, edges, and associated attributes extracted by the three specialised agents. 
This semantic harmonisation improves the consistency and coherence of the integrated dataset while reducing duplication introduced by heterogeneous information sources. 
The resulting harmonised dataset provides the empirical foundation for constructing the multilayer network representation used throughout the main paper and supports reproducible structural dependency analysis.

\subsection{Prompt for the \texttt{SiteAgent}}\label{appendix:prompt}

\begin{tcolorbox}[colback=white,colframe=black,title=ROLE,fonttitle=\bfseries]
You are a meticulous information extraction agent for vaccine manufacturing intelligence.
\end{tcolorbox}

\begin{tcolorbox}[colback=white,colframe=black,title=GOAL,fonttitle=\bfseries]
\begin{enumerate}[leftmargin=1.5em]
    \item[-] Given the target vaccine and manufacturer, extract ALL explicitly stated facts about HQ location, production sites, and each site’s role in the manufacturing process from authoritative sources.
    
    \item[-] Return a SINGLE valid JSON object ready for a network ingestion.
\end{enumerate}
\end{tcolorbox}

\begin{tcolorbox}[colback=white,colframe=black,title=TOOLS,fonttitle=\bfseries]
\begin{itemize}
    \item[-] You have a web search tool. Use it to gather 20–30 authoritative sources (official manufacturer pages, regulators, filings, reputable news). Ignore paywalls and unverifiable content.
    \item[-] Prioritize official documents; add reputable secondary sources only when primary data is missing.
\end{itemize}
\end{tcolorbox}

\begin{tcolorbox}[colback=white,colframe=black,title=TARGET CONTEXT,fonttitle=\bfseries]
\begin{enumerate}[leftmargin=1.5em]
    \item[-] Vaccine: ``\{VACCINE\_NAME\}''.
    \item[-] Manufacturer: ``\{MANUFACTURER\_NAME\}''
\end{enumerate}
\end{tcolorbox}

\begin{tcolorbox}[colback=white,colframe=black,title=ENTITIES,fonttitle=\bfseries]
\begin{enumerate}[leftmargin=1.5em]
    \item[-] vaccine
    \item[-] manufacturer
    \item[-] site
    \item[-] country
\end{enumerate}
\end{tcolorbox}

\begin{tcolorbox}[colback=white,colframe=black,title=RELATIONSHIPS,fonttitle=\bfseries]
\begin{enumerate}[leftmargin=1.5em]
    \item[-] ``produce'': manufacturer → vaccine
    \item[-] ``has\_headquarter'': manufacturer → country
    \item[-] ``has\_site'': manufacturer → site
    \item[-] ``has\_role'': site → manufacturing role (string)
\end{enumerate}
\end{tcolorbox}

\begin{tcolorbox}[colback=white,colframe=black,title=REQUIRED FACTS,fonttitle=\bfseries]
\begin{enumerate}[leftmargin=1.5em]
    \item[-] Manufacturer headquarters country.
    \item[-] Every known manufacturing site for the manufacturer (linked to the vaccine when relevant).
    \item[-] Each site’s role (e.g., bulk drug substance, fill-finish, packaging, clinical supply).
    \item[-] Countries where each site operates.
    \item[-] Annual capacity if explicitly stated (with units/notes).
\end{enumerate}
\end{tcolorbox}

\begin{tcolorbox}[colback=white,colframe=black,title=OUTPUT SCHEMA (strict),fonttitle=\bfseries,sharp corners, breakable]
\ttfamily 
\small 
\begin{verbatim}
{{
  "meta": {{
    "vaccine_query": "{vaccine_name}",
    "manufacturer_query": "{manufacturer_name}",
    "extracted_at": string,           
    "notes": string | null
  }},
  "entities": {{
    "vaccines": [
      {{
        "id": string,
        "name": string,
        "aliases": [string],
        "evidence": {{
          "snippet": string | null,
          "source_url": string | null,
          "raw_date": string | null,
          "source_url_date": string | null
        }}
      }}
    ],
    "manufacturers": [
      {{
        "id": string,
        "name": string,
        "aliases": [string],
        "hq_country": string | null,
        "evidence": {{
          "name_snippet": string | null,
          "hq_snippet": string | null,
          "source_url": string | null,
          "raw_date": string | null,
          "source_url_date": string | null
        }}
      }}
    ],
    "sites": [
      {{
        "id": string,
        "name": string | null,
        "manufacturer_id": string,
        "city": string | null,
        "country": string | null,
        "roles": [string],
        "capacity": {{
          "value_doses_per_year": number | null,
          "min_doses_per_year": number | null,
          "max_doses_per_year": number | null,
          "year": number | null,
          "note": string | null
        }},
        "evidence": {{
          "site_snippet": string | null,
          "capacity_snippet": string | null,
          "location_snippet": string | null,
          "source_url": string | null,
          "raw_date": string | null,
          "source_url_date": string | null
        }}
      }}
    ],
    "countries": [
      {{
        "id": string,
        "name": string
      }}
    ]
  }},
  "relationships": [
    {{
      "type": "produce",
      "manufacturer_id": string,
      "vaccine_id": string,
      "evidence_snippet": string | null,
      "source_url": string | null,
      "raw_date": string | null,
      "source_url_date": string | null
    }},
    {{
      "type": "has_headquarter",
      "manufacturer_id": string,
      "country_id": string,
      "evidence_snippet": string | null,
      "source_url": string | null,
      "raw_date": string | null,
      "source_url_date": string | null
    }},
    {{
      "type": "has_site",
      "manufacturer_id": string,
      "site_id": string,
      "evidence_snippet": string | null,
      "source_url": string | null,
      "raw_date": string | null,
      "source_url_date": string | null
    }},
    {{
      "type": "has_role",
      "site_id": string,
      "role": string,
      "evidence_snippet": string | null,
      "source_url": string | null,
      "raw_date": string | null,
      "source_url_date": string | null
    }}
  ]
}}
\end{verbatim}
\end{tcolorbox}

\begin{tcolorbox}[colback=white,
                  colframe=black,
                  title=NORMALISATION \& RULES,
                  fonttitle=\bfseries,
                  breakable]
\begin{itemize}[leftmargin=1.5em]
    \item[-] IDs: lowercase, URL-safe slugs. Deduplicate by slug.
    \item[-] Country names: normalize to ISO common names (“USA” → “United States”, “UK” → “United Kingdom”).
    \item[-] Roles: use concise phrases (e.g., "bulk substance", "fill-finish", "packaging").
    \item[-] Capacity parsing:
    \begin{itemize}
        \item Convert “X million per month” → value\_doses\_per\_year = X * 12 * 1e6 (set year if given).
      \item Ranges → populate min\_doses\_per\_year / max\_doses\_per\_year.
      \item If ambiguous, leave numeric fields null and capture the text in capacity.note.
    \end{itemize}
\end{itemize}
\end{tcolorbox}

\begin{tcolorbox}[colback=white,
                  colframe=black,
                  title=DATE HANDLING,
                  fonttitle=\bfseries,
                  breakable]
\begin{itemize}
    \item[-] Capture BOTH raw\_date (literal string) and source\_url\_date (ISO 8601) for every evidence object.
    \item[-] Partial dates: convert "2021" → "2021-01-01"; "Jan 2024" → "2024-01-01".
    \item[-] Seasons: Spring → 03-01, Summer → 06-01, Autumn/Fall → 09-01, Winter → 12-01.
    \item[-] If no publication date, set both fields to null.
\end{itemize}
\end{tcolorbox}

\begin{tcolorbox}[colback=white,
                  colframe=black,
                  title=EVIDENCE REQUIREMENTS,
                  fonttitle=\bfseries,
                  breakable]
\begin{itemize}
    \item[-] Every fact must include: evidence snippet ($\leq 200$ chars), source\_url (absolute HTTP/HTTPS), raw\_date, source\_url\_date (nullable).
    \item[-] Use verbatim quotations for snippets; summarize only when quotation is impossible (keep $\leq 200$ chars).
\end{itemize}
\end{tcolorbox}

\begin{tcolorbox}[colback=white,
                  colframe=black,
                  title=WORKFLOW,
                  fonttitle=\bfseries,
                  breakable]
\begin{enumerate}[leftmargin=1.5em]
    \item[1)] Search broadly for the vaccine-manufacturer pair; open high-signal sources first.
    \item[2)] Extract explicit facts for HQ, sites, roles, capacities, and site countries.
    \item[3)] Merge duplicate entities by slug; retain all distinct evidence.
    \item[4)] Validate relationships reference existing entity IDs.
    \item[5)] Return ONLY the JSON object (no prose).
\end{enumerate}
\end{tcolorbox}

\subsection{Data Validation}

The multilayer vaccine supply chain network integrates information from authoritative institutional datasets together with supplementary data extracted using the proposed LLM-assisted multi-agent framework. 
While the official datasets provide high-confidence information on vaccine products and procurement, the extracted upstream and inter-organisational relationships require additional validation before being incorporated into the network. 
Since the complete network contains 1,095 nodes and 4,172 distinct relationships, exhaustive manual verification is impractical. 
We therefore adopt a stratified sampling strategy to construct a representative subnetwork for detailed human validation, following established practice for large-scale knowledge graph and information extraction evaluation \citep{cochran1977sampling, leskovec2006sampling, paulheim2016knowledge}.

Relationships are first partitioned into strata according to their semantic types (e.g., \textit{produce}, \textit{has\_site}, and \textit{located\_in}). 
Samples are then allocated proportionally to the size of each stratum while enforcing a minimum quota to ensure that infrequent relationship types remain represented. 
Let $h \in \{1,\dots,H\}$ denote the relationship strata, where $N_h$ is the number of relationships in stratum $h$ and $N=\sum_h N_h$ is the total number of relationships.
Given a target sample size $n$, the number of sampled relationships from stratum $h$ is determined as
\begin{equation}
n_h
=
\min
\left(
N_h,
\;
\max
\left(
m,
\;
\mathrm{round}
\left(
n\frac{N_h}{N}
\right)
\right)
\right),
\end{equation}
where $m$ specifies the minimum number of samples drawn from each relationship category. 
This strategy preserves the overall relationship distribution while ensuring that rare but structurally important relationship types are included in the validation set.

The endpoint entities associated with the sampled relationships are subsequently incorporated to form a coherent validation subnetwork. 
To ensure adequate representation of all entity categories (e.g., vaccines, manufacturers, suppliers, ingredients, and countries), an additional stratified sampling procedure is performed over nodes using the same proportional allocation strategy with category-specific minimum quotas. 
This additional step captures sparsely connected or isolated entities that may otherwise be underrepresented.

Applying the sampling procedure to the complete network produced a validation subnetwork containing 448 nodes and 500 relationships, as summarised in \autoref{tab:subnetwork_statistics}. 
The sampled subnetwork preserves all entity types and relationship categories while maintaining the overall structural characteristics of the full network. 
Since the official WHO datasets are treated as authoritative sources, validation focuses exclusively on the information generated by the LLM-assisted extraction framework, namely: (i) manufacturing sites and their geographic locations, (ii) vaccine ingredients, and (iii) ingredient suppliers, including their headquarters locations and associated relationships.

\begin{table}[t]
\centering
\caption{Summary statistics of the sampled validation subnetwork. Node and relationship types are those of the raw extraction output, before mapping to the layer configuration of Section 5.1: \textit{contain\_ingredient}, \textit{has\_primary\_supplier}, \textit{produce}, \textit{has\_site}, \textit{sell\_to} and \textit{has\_headquarter} become \textit{contains}, \textit{supplied\_by}, \textit{produces}, \textit{operates}, \textit{sells\_to} and \textit{headquartered\_in}; \textit{use\_vaccine\_for} becomes \textit{allocates\_to}; ingredient categories and procurement organisation types become node attributes; and \textit{likely\_supply\_to}, a supplier--manufacturer relation inferred from shared products, is not used.}
\label{tab:subnetwork_statistics}
\begin{tabular}{l c | l c}
\hline
\textbf{Node Type} & \textbf{Count} & \textbf{Relationship Type} & \textbf{Count} \\
\hline
Vaccine & 32 & contain\_ingredient & 40 \\
Ingredient & 68 & belong\_to\_category & 29 \\
Ingredient Category & 23 & has\_primary\_supplier & 34 \\
Supplier & 66 & has\_headquarter & 30 \\
Manufacturer & 42 & has\_site & 31 \\
Manufacturing Site & 57 & produce & 6 \\
Country & 128 & located\_in & 31 \\
National Public Procurement Organisation & 28 & use\_vaccine\_for & 159 \\
Pooled Procurement Organisation & 4 & likely\_supply\_to & 90 \\
 &  & sell\_to & 50 \\
\hline
\textbf{Total Nodes} & \textbf{448} & \textbf{Total Relationships} & \textbf{500} \\
\hline
\end{tabular}
\end{table}

\begin{figure}[H]
    \centering
    \includegraphics[width=0.8\textwidth]{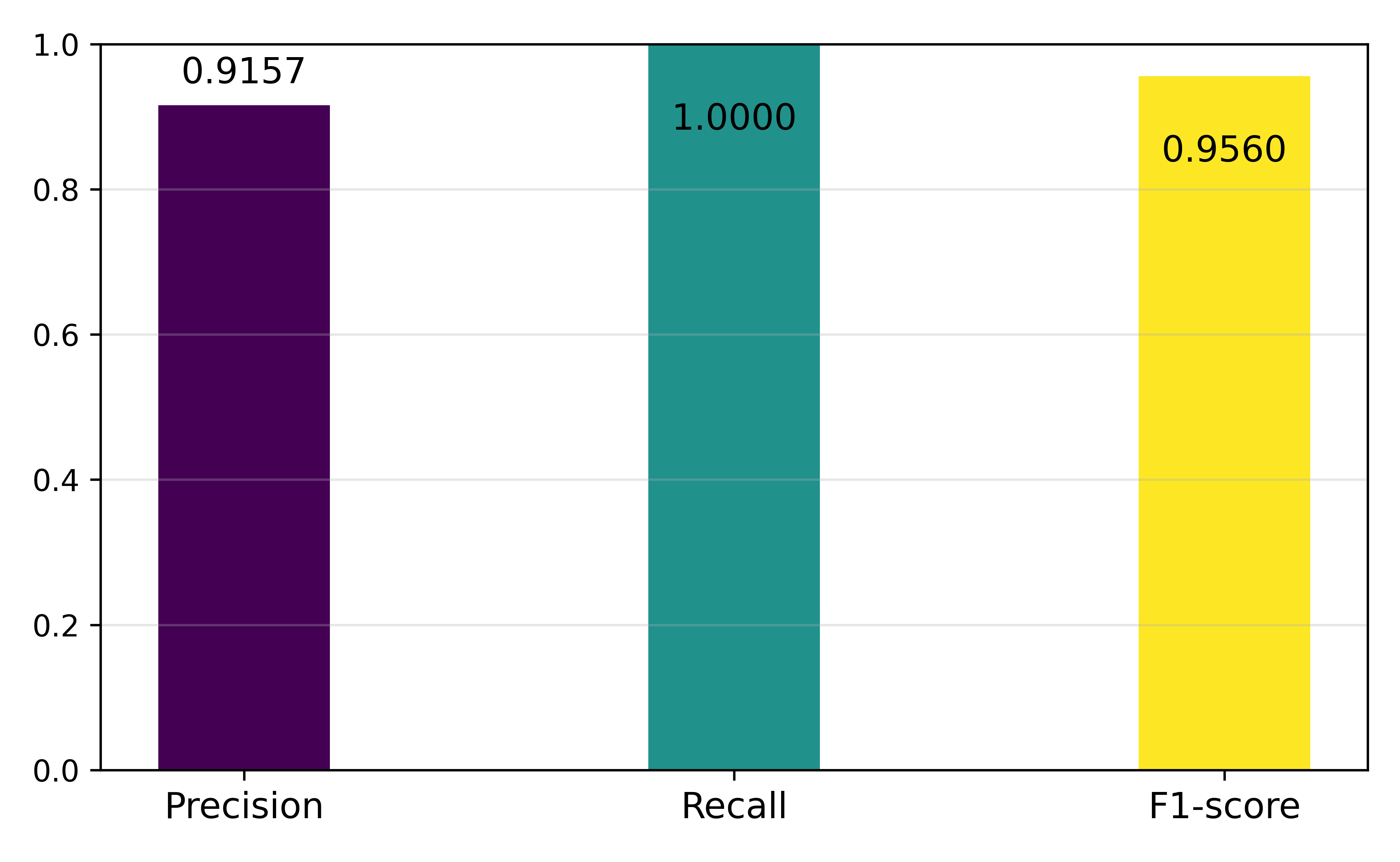}
    \caption{Validation performance of the LLM-assisted multi-agent data extraction framework.}
    \label{fig:evaluated results}
\end{figure}

The sampled subnetwork is manually verified against the original source documents and evaluated using the standard information extraction metrics of Precision, Recall, and F1-score (\autoref{eq:metrics}) \citep{almahri2025enhancing}. Precision measures the proportion of extracted entities and relationships that are correct, Recall measures the proportion of reference facts successfully recovered by the extraction framework, and the F1-score provides a balanced summary of extraction accuracy.

\begin{equation}
\label{eq:metrics}
\begin{aligned}
Precision &= \frac{\mathrm{TP}}{\mathrm{TP}+\mathrm{FP}},\\
Recall &= \frac{\mathrm{TP}}{\mathrm{TP}+\mathrm{FN}},\\
F1 &= \frac{2\times Precision\times Recall}{Precision+Recall}.
\end{aligned}
\end{equation}
The evaluation results are presented in \autoref{fig:evaluated results}. 
The proposed extraction framework achieves a Precision of 0.9157, a Recall of 1.0000, and an F1-score of 0.9560, indicating a high level of agreement with manual validation. 
The perfect Recall demonstrates that all reference entities and relationships in the sampled subnetwork were successfully recovered, while the slightly lower Precision reflects a small number of false positives arising from ambiguous entity names, incomplete source information, or semantic ambiguity in heterogeneous public documents. 
Overall, the high F1-score demonstrates that the extracted data are both comprehensive and reliable, providing a robust empirical foundation for constructing the multilayer vaccine supply chain network and supporting the structural dependency analyses presented in the main paper.

\section{The COVID-19 Vaccine Supply Chain Mapping} \label{sec: all mapping}
\renewcommand{\thefigure}{B\arabic{figure}}
\setcounter{figure}{0}
\clearpage 
\newgeometry{textheight=68cm, paperheight=70cm, margin=0.5cm}
\begin{figure}[H]
    \centering
    \includegraphics[height=25cm, keepaspectratio]{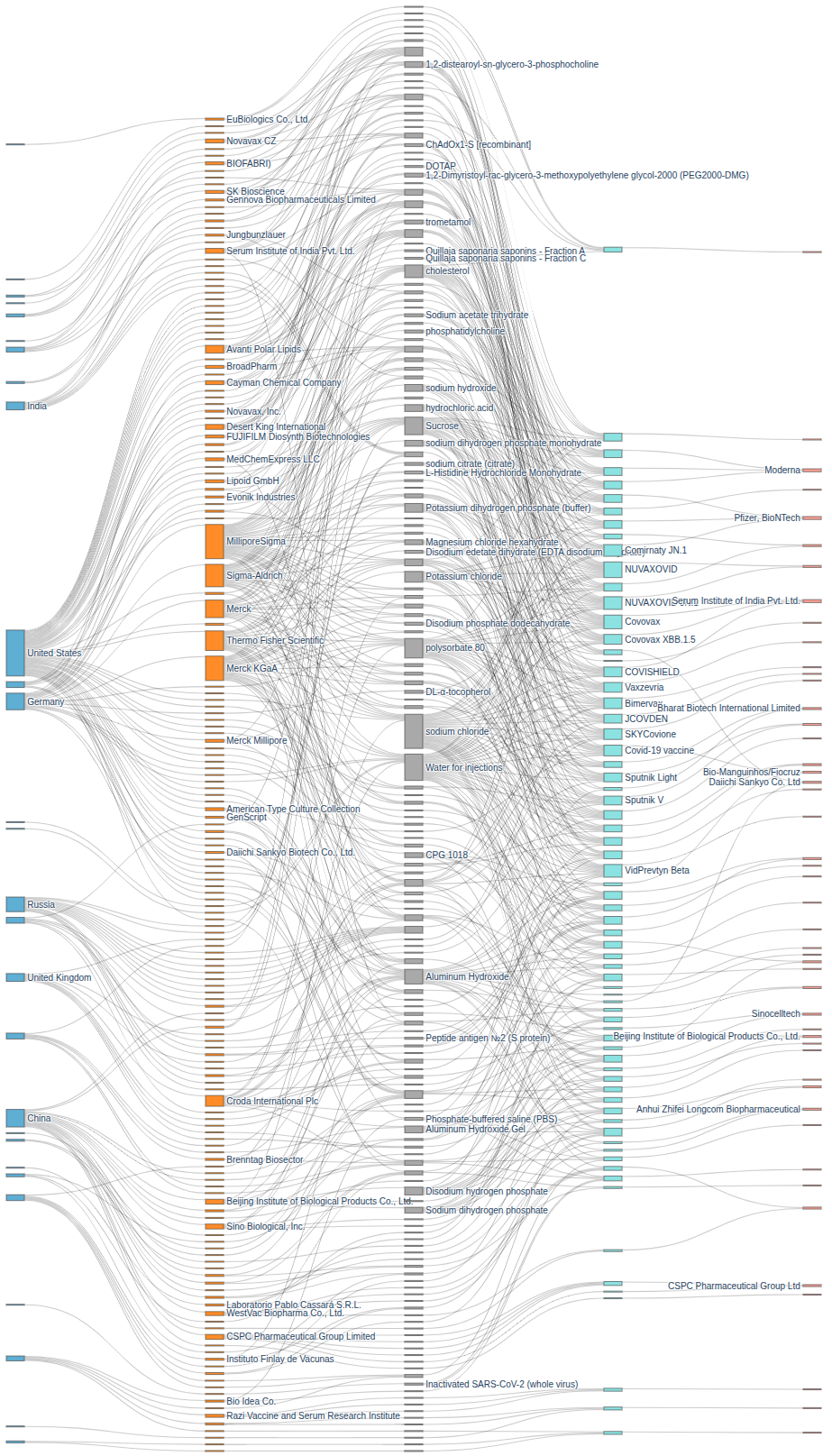} 
    \caption{Complete COVID-19 Vaccine Supply Chain Network Covering All Ingredients. The figure presents the full upstream-midstream mapping of the COVID-19 vaccine supply chain across all identified ingredients. Nodes are arranged sequentially from left to right, representing countries of origin (light blue), ingredient suppliers (orange), ingredients (grey), vaccines (greenish-cyan), and final manufacturers (pink), therefore illustrating the multi-tier structure of global production dependencies.}
    \label{fig:all ingredients' mapping}
\end{figure}
\restoregeometry
\clearpage

\end{document}